%% file: main-v3.tex
\providecommand{\compileoption}{3}

\newif\ifmaintext
\newif\ifsupplement
\ifcase\compileoption
  \errmessage{compileoption must be 1, 2, or 3}
\or
  \maintexttrue
\or
  \supplementtrue
\or
  \maintexttrue\supplementtrue
\else
  \errmessage{compileoption must be 1, 2, or 3}
\fi

\ifmaintext
  \documentclass[aps,prl,twocolumn,footinbib,floatfix,superscriptaddress]{revtex4-2}
\else
  \documentclass[prb,onecolumn,superscriptaddress,floatfix]{revtex4-2}
\fi
\input{preamble}
\ifmaintext\else
  \InputIfFileExists{main-text-v3.v3refs}{}{\typeout{No file main-text-v3.v3refs.}}
\fi

\begin{document}
\ifmaintext
  \begin{bibunit}[apsrev4-2]
    \draftcitationnamespace{main}
    \mainmathoperators
    \omitmaincontents
    \input{main-text-v3}
    \onecolumngrid 
    \clearpage
  \end{bibunit}
\fi
\ifsupplement
  \begin{bibunit}[apsrev4-2]
    \draftcitationnamespace{SM}
    \startsupplement
    \input{SM/MCI--SM-v3}
    \clearpage
  \end{bibunit}
\fi
\end{document}

%% file: preamble.tex
\usepackage{feynmp}

\usepackage{physics}
\let\SMTr\Tr
\let\SMtr\tr
\newcommand{\mainmathoperators}{%
  \let\sin\sine \let\cos\cosine \let\tan\tangent
  \let\csc\cosecant \let\sec\secant \let\cot\cotangent
  \let\arcsin\arcsine \let\arccos\arccosine \let\arctan\arctangent
  \let\sinh\hypsine \let\cosh\hypcosine \let\tanh\hyptangent
  \let\coth\hypcotangent \let\exp\exponential \let\log\logarithm
  \let\ln\naturallogarithm \let\det\determinant \let\Pr\Probability
  \let\div\divisionsymbol
}
\usepackage{accents}
\usepackage{empheq}
\usepackage{amsmath}
\usepackage{amssymb}
\usepackage{bbm}
\usepackage{braket}
\usepackage{xcolor}
\usepackage{pifont}
\usepackage{slashed}
\usepackage[mathscr]{euscript}
\usepackage[shortlabels]{enumitem}
\usepackage{bm}
\usepackage{dsfont}
\usepackage{subfigure}
\allowdisplaybreaks

\usepackage{graphicx}
\usepackage{booktabs}
\usepackage[colorlinks=true]{hyperref}
\usepackage{comment}

\renewcommand{\Re}{\text{Re}}
\renewcommand{\Im}{\text{Im}}

\definecolor{wrongultramarine}{rgb}{1,0.5,0}

\newcommand{\sgn}{{\rm sgn\,}}
\renewcommand{\Tr}{{\rm \, Tr\,}}

\newcommand{\be}{\begin{equation}}
\newcommand{\ee}{\end{equation}}
\newcommand{\beq}{\begin{eqnarray}}
\newcommand{\eeq}{\end{eqnarray}}
\newcommand{\ba}{\[\begin{aligned}}
\newcommand{\ea}{\end{aligned}\]}
\newcommand{\bal}{\begin{aligned}}
\newcommand{\eal}{\end{aligned}}

\newcommand{\s}{\sigma}

\renewcommand{\tr}{{\rm tr\,}}
\renewcommand{\Re}{{\rm Re\,}}
\renewcommand{\Im}{{\rm Im\,}}

\renewcommand{\epsilon}{\varepsilon}

\DeclareMathOperator{\arctanh}{arctanh}

\hypersetup{
    bookmarks=true,         
    unicode=false,          
    pdftoolbar=true,        
    pdfmenubar=true,        
    pdffitwindow=false,     
    pdfstartview={FitH},    
    pdfsubject={},   
    pdfcreator={},   
    pdfproducer={}, 
    pdfkeywords={} {} {}, 
    pdfnewwindow=true,      
    colorlinks=true,       
    linkcolor=blue, 
    citecolor=blue,        
    filecolor=magenta,      
    urlcolor=blue           
}

\newcommand{\hx}{\hat{X}}

\newcommand{\hy}{\hat{Y}}

\newcommand{\vex}[1]{\bm{\mathrm{#1}}}

\newcommand{\T}{\mathsf{T}}

\newcommand{\intl}[1]{\int\limits_{#1}}
\newcommand{\parr}{\partial}
\newcommand{\spp}{{\mathsf{sp}}}

\newcommand{\ord}[1]{\bm{\mathit{O}}\left(#1\right)}
\DeclareMathOperator{\diag}{diag}

\usepackage{color}

\newcommand{\aedge}{\mathcal{A}_{\mathrm{edge}}}

\definecolor{HGTeal}{HTML}{006B68}

\definecolor{DarkBlue}{rgb}{.3, 0, 0.85}

\definecolor{OliveGreen}{cmyk}{0.64, 0, 0.95, 0.40}

\definecolor{myblue}{rgb}{.93, .93, 1}
\newcommand*\mybluebox[1]{%
\colorbox{myblue}{\hspace{1em}#1\hspace{1em}}}
\newcommand*\myFbluebox[1]{%
\fcolorbox{black}{myblue}{\hspace{1em}#1\hspace{1em}}}
\definecolor{myyel}{rgb}{1, .95, .75}
\newcommand*\myyelbox[1]{%
\colorbox{myyel}{\hspace{1em}#1\hspace{1em}}}
\newcommand*\myFyelbox[1]{%
\fcolorbox{black}{myyel}{\hspace{1em}#1\hspace{1em}}}
\newcommand{\beqy}{\begin{empheq}[box=\myyelbox]{align}} 
\newcommand{\beqFy}{\begin{empheq}[box=\myFyelbox]{align}} 
\newcommand{\bsub}{\begin{subequations}}
\newcommand{\esub}{\end{subequations}}
\newcommand{\beqb}{\begin{empheq}[box=\mybluebox]{align}} 
\newcommand{\beqFb}{\begin{empheq}[box=\myFbluebox]{align}} 
\newcommand{\beqgb}{\begin{empheq}[box=\mybluebox]{gather}} 

\usepackage{bibunits}
\usepackage{etoolbox}
\makeatletter
\renewcommand{\@bibunitname}{\jobname-bu\the\@bibunitauxcnt}
\newcommand{\draftcitationnamespace}[1]{%
  \def\draftpartname{#1}%
  \def\@extra@b@citeb{#1}%
  \def\@extra@binfo{#1}%
  \@startbibunitorrelax
  \immediate\write\@bibunitaux{\string\citation{REVTEX42Control,apsrev42Control}}%
}
\patchcmd{\titleblock@produce}{\label{FirstPage}}
  {\label{\draftpartname-FirstPage}}{}{\errmessage{Cannot patch REVTeX title label}}
\def\@startpage{\pageref{\draftpartname-FirstPage}}
\patchcmd{\endthebibliography}{\label{LastBibItem}}
  {\label{\draftpartname-LastBibItem}}{}{\errmessage{Cannot patch REVTeX bibliography label}}
\patchcmd{\NAT@bibsetnum}{\ref{LastBibItem}}
  {\ref{\draftpartname-LastBibItem}}{}{\errmessage{Cannot patch REVTeX bibliography width}}
\patchcmd{\frontmatter@footnotemark}{frontmatter.#1}
  {frontmatter.\draftpartname.#1}{}{\errmessage{Cannot patch REVTeX author-note link}}
\patchcmd{\present@bibnote}{frontmatter.#1}
  {frontmatter.\draftpartname.#1}{}{\errmessage{Cannot patch REVTeX author-note target}}
\AtBeginDocument{\let\auto@bib\@empty\let\auto@bib@innerbib\@empty}
\newcommand{\startsupplement}{%
  \frontmatter@init
  \@booleanfalse\twocolumn@sw
  \ifmaintext
    \patchcmd{\title@column}{\twocolumngrid}{\onecolumngrid}
      {}{\errmessage{Cannot switch REVTeX title to one column}}%
  \fi
  \onecolumngrid
}
\newcommand{\omitmaincontents}{%
  \let\draftaddcontentsline\addcontentsline
  \renewcommand{\addcontentsline}[3]{%
    \ifstrequal{##1}{toc}{}{\draftaddcontentsline{##1}{##2}{##3}}}%
  \let\draftaddtocontents\addtocontents
  \renewcommand{\addtocontents}[2]{%
    \ifstrequal{##1}{toc}{}{\draftaddtocontents{##1}{##2}}}%
}
\makeatother

%% file: main-text-v3.tex
\title{Topologically protected bulk-boundary entanglement: \\ Monitored edge of a Chern insulator}

\author{Haoyu Guo}
\affiliation{Department of Physics, Cornell University, Ithaca, New York 14853, USA}
\author{Chao-Ming Jian }
\affiliation{Department of Physics, Cornell University, Ithaca, New York 14853, USA}
\author{Matthew S. Foster}
\affiliation{Department of Physics and Astronomy, Rice University, Houston, Texas 77005, USA}
\email{matthew.foster@rice.edu}

\date{\today}

\begin{abstract}
We consider the effects of density monitoring at the boundary of a 2D free-fermion lattice Chern insulator.
We show that arbitrarily weak monitoring induces a jump in the
bulk-boundary
entanglement relative to the ground state
in the topological phase, due to measurement-induced scrambling of the edge-state distribution function.
Rapid monitoring instead freezes the outer layer of the crystal, while the physical edge mode reconstitutes
in the next layer. Stronger monitoring of the outer layer produces a more \emph{weakly monitored} effective
edge mode, leading to the same
bulk-boundary entanglement
jump in the high-measurement limit when the
boundary layer includes the first two rows. Our calculations employ the exact
boundary
Green's function
and an effective nonlinear sigma model, as well as microscopic numerics for monitored fermions.
\end{abstract}

\maketitle

\emph{Introduction}---
The interplay between unitary dynamics and quantum measurements has provided a fertile ground for exploring novel nonequilibrium phases of matter and the transitions between them. A prominent example is the measurement-induced phase transition (MIPT)~\cite{li2018quantum,skinner2019measurement,li2019measurement,chan2019unitary,PotterVasseurReview2021,fisher2023random}, in which entanglement-generating unitary evolution competes with entanglement-suppressing measurements, giving rise to phases with distinct scaling properties of the entanglement entropy~\cite{Jian20,Bao20}. Recent research has increasingly focused on the interplay between measurement-induced phenomena and topology~\cite{BaoChoiAltmanSymmetry2021}. For example, MIPTs can be enriched by topology~\cite{lavasani2021measurement,LavasaniAlaviradBarkeshli2021TopoOrder,KellsMeidanRomito2023}; monitored dynamical systems can exhibit topological phenomena~\cite{PanShapourianJian2025,LavasaniLuoVijay2023,SriramRakovszkyKhemaniIppoliti2023}; measurements combined with feedback can be used to prepare and stabilize topologically nontrivial states for quantum information processing~\cite{IqbalEtAl2024Feedforward,Jian25,SmithEtAl2024Adaptive,TantivasadakarnVishwanathVerresen2023}; and classifications of monitored dynamical systems based on symmetry and topology have been proposed~\cite{XiaoKawabata2026,Jian25}. Many of these advances have been made in free-fermion systems~\cite{cao2019entanglement,AlbertonBuchholdDiehlFermionPRL2021,MFava2023}, where monitored dynamics can be connected to the Altland-Zirnbauer (AZ) tenfold symmetry classification~\cite{CMJian2022}. More recently, the study of monitored dynamics has been extended to interacting fermionic systems~\cite{SKJian2021,Guo24,Poboiko24,Tiutiakina24,FosterGuoJianLudwig2026}.

\begin{figure}[b!]
    \centering
    \includegraphics[width=0.8\linewidth]{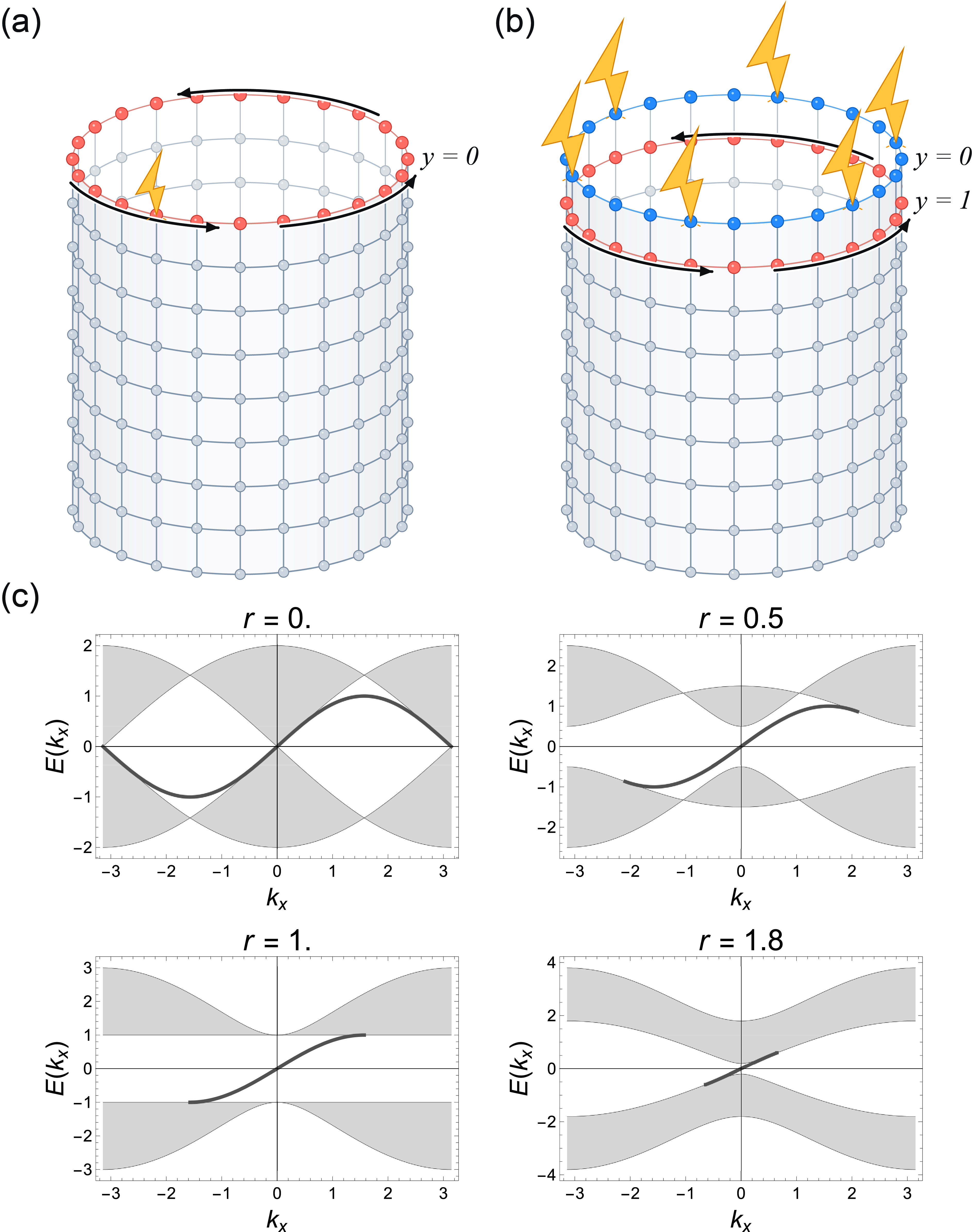}
    \caption{(a,b) Schematic of weak and strong boundary monitoring
    on a semi-infinite cylinder.
    The main effect of weak monitoring (a) is ``heating'' of the edge state,
    which produces a jump in the bulk-boundary
    entanglement relative to the ground state.
    Strong monitoring (b) Zeno freezes \cite{li2018quantum} the boundary, pushing the
    now \emph{weakly} monitored chiral edge mode to the second layer.
    (c) Bulk (gray) and edge (black) spectra of the Chern insulator model versus
    $k_x$ for the indicated values of $r$. }
    \label{fig:setup}
\end{figure}

The bulk-boundary correspondence implies that topological systems can host edge excitations~\cite{Halperin82,Hatsugai1993}. However, the dynamical behavior of these edge excitations under continuous monitoring remains relatively unexplored~\cite{KellsMeidanRomito2023,OshimaMochizukiHamazakiFuji2025,XiaoKawabata2026,PanShapourianJian2025,Jian25}. This question becomes particularly intriguing when monitoring is restricted to a subsystem~\cite{BeenakkerChen2025,DiFrescoEtAl2026}. On the one hand, sufficiently strong monitoring is expected to decouple the monitored subsystem from the bulk through the quantum Zeno effect~\cite{MisraSudarshan1977,FacchiPascazio2002,BernardJinShpielberg2018}. On the other hand, the anomaly inflow mechanism states that the edge cannot be detached from the topological bulk~\cite{CallanHarvey1985,Laughlin81}. This apparent tension raises a fundamental question: How does a topological edge respond to increasingly strong monitoring?

In this Letter, we address this question by studying the continuously monitored
boundary
of a Chern insulator. In our setup, the chiral edge mode remains coupled to a semi-infinite bulk, making the
boundary
an open subsystem (see Fig.~\ref{fig:setup}). By comparing the monitored
boundaries
of trivial and Chern insulators, we uncover qualitatively distinct dynamical behaviors. In the weak-monitoring regime (where the monitoring rate is smaller than the fermion hopping), the trivial
boundary
retains properties resembling those of its ground state, whereas the topological
case
exhibits
a ``jump'' in the bulk-boundary entanglement
relative to the ground state,
attributable to the measurement-induced heating of the edge state.
As the monitoring strength increases, we find a
topological reconstruction:
the
physical boundary
becomes Zeno frozen and effectively decouples from the rest of the system, while a new
edge state
emerges in the adjacent layer. Through numerical and analytical investigations, we demonstrate that this reconstructed
edge state
is effectively subject to weak monitoring, with an effective monitoring strength that is inversely related to the applied monitoring strength.
We show that the same entanglement jump mentioned above re-emerges in the strong-monitoring limit for the new
topological edge.

\emph{Model and monitoring protocol}---We study a two-orbital Chern insulator on the square lattice
(the Qi-Wu-Zhang model \cite{QiWuZhang06}).
We use $c_{x,y,a}$ to denote the fermion annihilation operator at site $(x,y)$ and orbital $a=1,2$. The unitary part of the dynamics is
given by $e^{-i H_0 t}$, with the
real-space Hamiltonian $H_0=\sum_{ij}c_i^\dagger h_{ij} c_j$, where $i,j$ collectively label the site and orbital indices. After transforming to momentum space, the Bloch Hamiltonian reads
\begin{align}
 h(\vex{k})&=t_0\bigl[\sigma_x\sin k_x+\sigma_y\sin k_y\nonumber\\
 &\qquad+\sigma_z(r-\cos k_x-\cos k_y)\bigr].
 \label{eq:bulk-bloch-hamiltonian}
\end{align}
Here $t_0$ sets the energy scale of hopping, and we have set the lattice constant
to one
so that
the momentum range is $-\pi <k_{x,y}\leq \pi$. The dimensionless parameter $r$ controls the band topology. The Chern number of the system is $C=\Theta(2-|r|)\sgn r$, i.e.\ the filled lower half band is topological when $-2<r<2$ and the sign of the Chern number aligns with the sign of $r$.
To expose the topological edge states, in this work we consider the semi-infinite cylinder geometry shown in Fig.~\ref{fig:setup}. The $x$-direction is periodic and the $y$-direction is semi-infinite $y=0,1,2,\dots$. The edge states of Eq.~\eqref{eq:bulk-bloch-hamiltonian} are shown in Fig.~\ref{fig:setup}(c) for a few values of $r$.

To characterize this boundary spectrum, we integrate out the
unmonitored
semi-infinite bulk. Define
$ m_k \equiv r - \cos k_x$,
$ z \equiv (\omega+i0^+)/t_0$,
and
the orbital projectors
$P_\pm \equiv (I\pm\sigma_x)/2$.
As shown in the Supplementary Material (SM)~\cite{supp}, the retarded
Green's function (without monitoring) projected onto row 0 is
\begin{equation}
    G_0^R(\omega,k_x)
    =
    \frac{1}{t_0}
    \left[
            z - \sigma_x \sin k_x - \sigma_z m_k - \Sigma^R(z,k_x)P_-
    \right]^{-1}\!\!\!\!,
 \label{eq:edge-green}
\end{equation}
where the bulk embedding self-energy is
\begin{align}
     \Sigma^R(z,k_x)
     &=
     \frac{\mathcal N(z,k_x)}{2(z-\sin k_x)},
\nonumber\\
    \mathcal N(z,k_x)
    &\equiv
    z^2 + 2 r \cos k_x - r^2
\nonumber\\
    &\quad
    -
    \sqrt{z^2-E_+^2(k_x)}\sqrt{z^2-E_-^2(k_x)},
\nonumber\\
    E_\pm^2(k)
    &\equiv
    \sin^2 k_x + (m_k \pm 1)^2.
 \label{eq:edge-self-energy}
\end{align}
The square-root branches obey retarded boundary conditions; their branch cuts
describe the bulk continuum. The surface spectral
function $\mathcal{A}_0=-2\operatorname{Im}G_0^R$ contains this continuum and a
bound-edge contribution,
\begin{align}
    \aedge(\omega,k_x)
    &=
    2\pi \, Z_k \, P_+\, \delta(\omega-t_0\sin k_x),
\nonumber\\
    Z_k
    &=
    (1-m_k^2) \Theta(1-|m_k|).
 \label{eq:edge-pole}
\end{align}
Thus the chiral mode has $\sigma_x=+1$ polarization, dispersion
$\omega=t_0\sin k$, and boundary weight $Z_k$. It exists for $|m_k|<1$;
as $|m_k|$ approaches one, its penetration into the bulk increases and
its row-0 residue vanishes as it merges with the continuum.

We monitor the boundary at $y=0$ while leaving the semi-infinite
bulk unmeasured. The initial state is the half-filled
system with both bulk and
edge states
at zero temperature.
In terms of the orbital operators introduced above,
the two local $\sigma_x$ occupations are
\begin{equation}
    c_{x,\pm}
    =
    \left(c_{x,0,1}\pm c_{x,0,2}\right)/\sqrt2,
    \qquad
    n_{x,\pm}
    =
    c_{x,\pm}^\dagger c_{x,\pm}.
 \label{eq:monitored-modes}
\end{equation}
We measure both occupations with separate records at the same rate
$\Gamma_m$; see the End Matter (EM) for more details.

\emph{Entropy jump at weak monitoring}---The unmonitored boundary exhibits 1D ``volume-law'' entanglement with the bulk
(as is required by the unbreakable spectral flow for class-A topological matter in 2D \cite{Laughlin81,Halperin82,UFO24}).
The correlation matrix for the
boundary
${C}_A(k_x)$ comes from
the exact
Green's function in Eq.~(\ref{eq:edge-green}),
\begin{align}
    {C}_A(k_x)
    =&\,
    i
    \int_{-\infty}^0
    \frac{d \omega}{2 \pi}
    \left[
        G_0^R(\omega,k_x)
        -
        \left(G_0^R\right)^\dagger(\omega,k_x)
    \right]
\nonumber\\
    =&\,
    P_+
    \,
    Z_k
    \,
    \theta\left(-k_x\right)
    +
    C_{\mathrm{bulk}}(k_x),
    \label{eq:CAunmon}
\end{align}
where the first term is the
edge-state
contribution
[Eq.~(\ref{eq:edge-pole})]
and
$C_{\mathrm{bulk}}(k_x)$ encodes
the bulk branch cut.
Here, $A$ refers to the boundary region at $y=0$.
Eigenvalues of $C_A(k_x)$ for
the case $r = 1$ are shown in Fig.~\ref{fig:Cpm} in the
EM.
Evaluating the
bulk-boundary
entanglement entropy via the free-fermion formula~\cite{Peschel2003,PeschelEisler2009,Klich2006}
\begin{align}
    S_A
    &=
    -
    \operatorname{tr}\left[C_A\ln C_A+(I-C_A)\ln(I-C_A)\right]
\label{eq:SA}
\end{align}
gives $S_A \propto L_x$.

In the limit of arbitrarily weak monitoring
of the
boundary
(but characterized on time scales much larger
than the inverse monitoring rate $\Gamma_m^{-1}$),
the primary effect of the measurements is to ``heat'' the
edge-state
fermions, producing an infinite-temperature
distribution function \cite{Poboiko23,Guo24,Poboiko24}
(although the state remains pure).
Different from the case of an isolated 1D chain,
boundary
monitoring
is insufficient to heat all degrees of freedom:
the semi-infinite bulk remains in its ground state.
Then Eq.~(\ref{eq:CAunmon}) is replaced by
\begin{align}
    \lim_{\Gamma_m \rightarrow 0^+}
    \mathbb{E}_{\mathrm B}
    \left[
        {C}_A(k_x;\Gamma_m)
    \right]
    =&\,
    {\textstyle{\frac{1}{2}}}
    \,
    P_+
    \,
    Z_k
    +
    C_{\mathrm{bulk}}(k_x).
    \label{eq:CAmon}
\end{align}
Here $\mathbb E_{\mathrm B}$ denotes the
Born-weighted trajectory average.
Due to concavity $S_A(\mathbb{E}_{\mathrm B}[C_A])\geq \mathbb{E}_{\mathrm B} [S_A(C_A)]$, the ``annealed" average in Eq.~\eqref{eq:CAmon} provides an upper bound to the averaged entanglement (``quenched'') in Eq.~\eqref{eq:trajectory-entropy} below.
In Fig.~\ref{fig:entropyresults} (g), we plot the jump due to monitoring in the volume-law coefficient as the ``Annealed" line,
\begin{align}
    \Delta s_\text{ann.}
    \equiv&\,
    S_A\left\{\mathbb{E}_{\mathrm B}\left[ {C}_A(k_x;\Gamma_m \rightarrow 0^+)\right]\right\}
    /
    L_x
\nonumber\\
    &\,
    -
   S_A\left\{{C}_A(k_x;\Gamma_m = 0)\right\}
   /
   L_x.
   \label{eq:DeltasAnn}
\end{align}
We will see that this jump re-emerges in the \emph{strong-monitoring limit},
when the entropy is computed between the first \emph{two} rows $y = 0,1$
and the $y \geq 2$ bulk.

\emph{Numerical simulation of the Entanglement Dynamics}---To numerically simulate the monitored dynamics, we utilize the fact that since both the unitary dynamics and the measurements preserve Gaussianity, the state is specified by its single-particle correlation matrix
$C_{ij}=\langle c_j^\dagger c_i\rangle$. Each time step $\Delta t$ first propagates
the state unitarily,
\begin{equation}
 C\longmapsto UCU^\dagger,\qquad U=e^{-ih\Delta t},
 \label{eq:unitary-correlation-update}
\end{equation}
followed by measurements of both $\sigma_x$ modes at each boundary site.
For each measured mode 
$|m_\ell\rangle\in\{\ket{x,y=0,\sigma_x=\pm}\}$, 
define $P_\ell=|m_\ell\rangle\langle m_\ell|$ and
$p_\ell=\langle m_\ell|C|m_\ell\rangle$. 
We draw $\upsilon$ from a Gaussian of variance
$\kappa^{-1}$ ($\kappa=\Gamma_m\Delta t$) centered at $+1$ with probability $p_\ell$, or at $-1$ with
probability $1-p_\ell$. With $M_\ell=e^{\kappa\upsilon P_\ell}$, the conditioned
correlation matrix is updated as
\begin{equation}
 C\longmapsto M_\ell C\bigl[I+(M_\ell^\dagger M_\ell-I)C\bigr]^{-1}M_\ell^\dagger.
 \label{eq:measurement-correlation-update}
\end{equation}
We discuss more details of this in the EM and the SM \cite{supp}.

\begin{figure*}[t!]
    \centering
    \includegraphics[width=\textwidth]{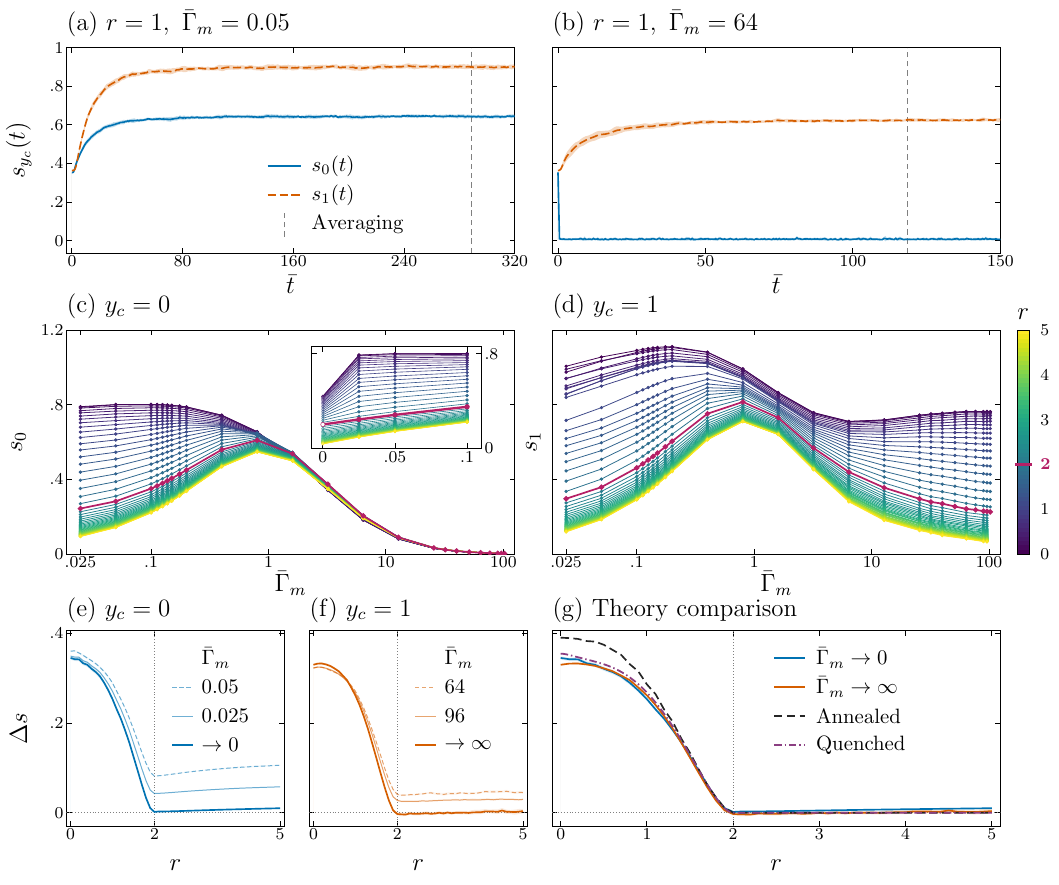}
    \caption{Boundary entanglement entropy $s_{y_c}$ [Eq.~\eqref{eq:trajectory-entropy}] at $L_x=32$, averaged over 20 trajectories. Here
    $\bar{t}=t_0 \, t$
    and
    $\bar{\Gamma}_m=\Gamma_m/t_0$ are measured in units of the hopping $t_0$.
    (a,b)
    $s_0(\bar{t}),s_1(\bar{t})$ at $r=1$, and at weak and strong monitoring rates respectively. The curves show the mean, and the bands show fluctuation over sampled trajectories. The data  between the vertical dashed lines and the right boundary are used for extracting the stationary limit $s_{y_c}(\bar{t}\to\infty)$.
    (c,d)
    The stationary values $s_0,s_1$ as a function of $\Gamma_m$ for various values of $r$. The band-touching transition at $r=2$ is highlighted with purple.
    The inset of (c) shows that the discontinuity between $s_0(\Gamma_m=0)$ and $s_0(\Gamma_m\to 0)$ starts to develop at $r=2$. (e,f)
    Excess entropies $\Delta s_{y_c}=s_{y_c}-s_0(\Gamma_m=0)$ and their extrapolations to weak monitoring for $y_c=0$ and strong monitoring for $y_c=1$.
    (g)
    Comparison of the extrapolated $\Delta s_0$ and $\Delta s_1$ with the theoretical predictions as functions of $r$.
    The ``Annealed" curve is obtained from Eqs.~\eqref{eq:CAmon} and \eqref{eq:DeltasAnn}.
    The \emph{generalized} sigma-model calculation giving the
    ``Quenched" curve is
    described in the EM.
    More details
    are provided in the SM~\cite{supp}.  }
    \label{fig:entropyresults}
\end{figure*}

We approximate the semi-infinite system by a finite strip with periodic
boundary conditions along $x=0,\ldots,L_x-1$ and open boundaries
at $y = 0$ and $y = L_y - 1$,
monitoring only row $y=0$.
We restrict our analysis
to $t<t_{\text{reflect}}$, where $t_{\text{reflect}}\propto L_y$ is the
round-trip time for fermions emitted from the monitored
boundary
to reach
the far boundary and return. Within this time interval, the
dynamics near $y = 0$
effectively obey a no-return boundary condition.
For concreteness, we consider the initial state to be a pure half-filled Slater determinant of the clean
strip. When edge states are present, we choose to occupy the edge state localized near $y=0$
\footnote{In the strip geometry used for the numerics, there are two edge states that hybridize
(with exponentially small overlap) to give energy eigenstates. We fill the negative-energy states
localized to $y = 0$, although these are not strictly speaking eigenstates.}.

Our main observable of interest is the entanglement entropy.
For the boundary region $A_{y_c}=\{(x,y):0\leq y\leq y_c\}$,
including all $x$ and both orbitals, we restrict $C$ to the block $C_A$.
The mean entropy per boundary site is
\begin{align}
    s_{y_c}(t)
    &=
    \mathbb E_{\mathrm B}[S_{A_{y_c}}(t)] / L_x.
 \label{eq:trajectory-entropy}
\end{align}
The entropy is evaluated before this
(``quenched'') average. In particular, $y_c=0$ measures the entanglement of row 0 with
the rest, whereas $y_c=1$ measures that of the union of rows 0 and 1.

Our numerical results are shown in Fig.~\ref{fig:entropyresults}. We use system size $L_x=32$, and $L_y$ is proportional to the time of simulation (see the SM~\cite{supp}).  In Fig.~\ref{fig:entropyresults} (a), (b), we show example data of $s_{y_c}(t)$ at weak and strong
monitoring
rates, respectively. We see that the fluctuation of $s_{y_c}(t)$ across trajectories is modest. Below, we use $s_{y_c}$ to denote the stationary value of the mean $s_{y_c}(t)$ extracted from the late-time data.

Fig.~\ref{fig:entropyresults} (c), (d) shows $s_{y_c}$ as a function of $\bar{\Gamma}_m=\Gamma_m/t_0$ for various values of $r$. The entanglement $s_0$ between row 0 and the rest of the system displays two features:
(1)
In the weak monitored limit $\Gamma_m\to0$, $s_0$ is sensitive to the underlying band topology. For the trivial phase $r>2$, $s_0(\Gamma_m\to 0)$ is smoothly connected to the ground-state reference $s_0(\Gamma_m=0)$, whereas in the topological phase $|r|<2$, there is a discontinuity between the two, as shown in the inset of (c). This implies that in the topological system, the weak monitoring limit $\Gamma_m\to 0$ and the long-time limit $t\to\infty$ fail to commute, which is attributed to the existence of
edge-state
modes as discussed before.
(2)
In the strong monitored limit $\Gamma_m\to\infty$, $s_0$ decays to zero for all values of $r$. This is the manifestation of the quantum Zeno effect,
where each
$y=0$
boundary site
is quenched
to a $\sigma_x$
eigenstate, eliminating its entanglement to the bulk.
For the union of
rows
0 and 1, the entanglement to the bulk
$s_1$
shows a similar non-monotonic behavior
with increasing $\Gamma_m$.
Different from $s_0$, however,
in the $\Gamma_m\to\infty$ limit $s_1$
plateaus to a nonzero constant value,
instead of
Zeno freezing.
The physical picture is that after $y=0$
boundary freezes,
the
topological
chiral edge state has now shifted inwards to $y=1$.

Remarkably, the newly emerging
edge state at $y=1$ actually experiences weak monitoring.
One example of that is  in Fig.~\ref{fig:entropyresults} (b):
While $s_0(t)$
is
quickly quenched to almost zero,
$s_1(t)$ relaxes to the stationary limit
on
a much longer time scale, suggesting that the edge mode at $y=1$ is experiencing weak monitoring.
Figure~\ref{fig:entropyresults}(e,f) shows the excess entropies $\Delta s_0$ and $\Delta s_1$ relative to the same clean row-0 reference $s_0(\Gamma_m=0)$, together with their respective weak- and strong-monitoring limits. The two extrapolated excess entropies agree well in Fig.~\ref{fig:entropyresults}(g). Both are numerically small for $r>2$ and switch on for $|r|<2$. The slight wiggle deviations between them can be attributed to finite-$L_x$ effects (see the SM~\cite{supp}).

In the same panel, we also
exhibit
two additional theoretical comparisons.
The ``Annealed" curve shows $\Delta s$ computed from the averaged correlation matrix via Eqs.~\eqref{eq:CAmon} and \eqref{eq:DeltasAnn}, which overestimates the entanglement entropy. Instead, the field-theoretic treatment below
and in the EM
computes the ``Quenched" curve, which shows superior agreement with the numerics.

\emph{Sigma model and entanglement plateau}---Monitored dynamics of free fermions can be encoded
in a replicated sigma model field theory \cite{Jian23,MFava2023,Poboiko23,Fava24},
similar to that employed in the study of Anderson localization
physics \cite{Evers08}. The distinguishing features for monitored dynamics are that the field theory is
formulated over both space and time, and the replica limit $R \rightarrow 1$ is taken
in the end  \cite{Jian20,Bao20} (instead of $R \rightarrow 0$ for quenched disorder).

One can derive the sigma model describing the monitored Chern insulator boundary in
either the slow- or rapid-measurement limits of the outer layer. Here we consider
the latter. The starting point is the Green's function on the Keldysh
contour \cite{Kamenev23}
for the un-monitored fermions in the form
\begin{align}
    {G}_{2}
    \equiv
    \begin{bmatrix}
    L_0 & \ket{-}\!\bra{+} \\[3pt]
    \ket{+}\!\bra{-} & \left(G_0\right)^{-1}
    \end{bmatrix}_{y}^{-1},
    \label{eq:G2}
\end{align}
where the block decomposition is in layer $y = 0,1$ space,
$L_0$ is the inverse Green's function for a single row
of the model in Eq.~(\ref{eq:bulk-bloch-hamiltonian}), and $G_0$ is the Green's function
for the semi-infinite Chern insulator whose retarded component
is given by Eq.~(\ref{eq:edge-green}).
All blocks are matrices in orbital ($\sigma$) and Keldysh contour spaces;
the off-diagonal terms couple the $y = 0,1$ layers through edge ($\sigma_x=+$) and bulk ($\sigma_x=-$) orbital channels.

We use a replicated Grassmann Keldysh path integral in order to average
over weak measurements in both orbital channels of the $y = 0$ layer.
A replica-valued SU($R$) matrix field $\hat{X}$ is introduced
to decouple the measurement-averaged quartic-fermion term \cite{Guo24}.
In the large-$\Gamma_m$ limit,
we then
(1) integrate out the $y = 0$ row,
(2) integrate out the bulk ($-$) sector of the $y = 1$ row, and
(3) perform a gradient expansion using the remaining edge ($+$) sector
of the latter.
The result is the sigma-model action [see the EM]
\begin{multline}
    \!\!\!\!
    S[\hx]
    =
    -\frac{M_X}{2}
    \int dt \, dx \,
    \tr\!_R\!\left[\hx(t,x) + \hx^\dagger(t,x)\right]
\\
    +
    \frac{1}{2}
    \int
    \frac{d \omega}{2 \pi}
    \,
    d x
    \,
    \lambda_{00}(\omega)
    \,
    \tr\!_R\!\left[
        \omega^2
        \,
        \hx^\dagger(\omega,x)
        \,
        \hx(\omega,x)
    \right]\!,\!\!\!\!
\label{eq:sigma}
\end{multline}
where we neglect spatial gradients that are not needed
for a saddle-point evaluation of the entanglement entropy.

In the usual case of monitored, but otherwise isolated
free fermions with U(1) charge conservation,
the sigma model possesses SU($R$) $\times$ SU($R$) (``strong'') symmetry,
corresponding to independent replica rotations on the forward and backward contours \cite{Fava24,Guo24}.
Here, the presence of the unmonitored bulk continuum produces the mass term $M_X$,
which reduces the symmetry to the diagonal (``weak'') SU($R$).
The frequency coupling in the sigma model is
\begin{align}
    \lambda_{00}(\omega)
    \sim
    \frac{\Gamma_m}{16 \pi \sqrt{r(2-r)}}
    \left\{
        \log\left[\frac{16 r(2-r)}{\Gamma_m |\omega|}\right]
    +
    \textrm{const.}
    \right\},
    \label{eq:lambda00}
\end{align}
which is mildly nonlocal due to the logarithm.

The most important feature of the sigma model is
that the stiffness $\lambda_{00}$ \emph{grows}
with increasing monitoring rate $\Gamma_m$
in the topological regime with $0 < r < 2$.
This is
a direct consequence of the fact that the
slowest mode in the system is the $y = 1$ physical
edge state that emerges in this limit; it is
\emph{weakly} monitored with a rate proportional
to $1 / \Gamma_m$, see Eq.~(\ref{eq:Gsppfinal}) in the EM.
By contrast, the mass due to the presence of the
bulk cavity scales as $M_X \sim 1 / \Gamma_m$ [Eq.~(\ref{eq:MXEval})].

When the logarithm in Eq.~(\ref{eq:lambda00}) is neglected,
the saddle-point calculation in the SM~\cite{supp} gives the
bulk-boundary
quenched entanglement entropy per boundary site for the two-row region $A_1$,
\begin{align}
    \frac{\mathbb E_{\mathrm B}[S_{A_1}]}{L_x}
    \simeq 4 \sqrt{M_X \, \lambda_{00}},
    \label{eq:SAsigma}
\end{align}
which is \emph{independent of $\Gamma_m$}.
Thus the sigma model predicts a \emph{measurement-independent plateau}
for the
bulk-boundary
entanglement entropy in the $\Gamma_m \rightarrow \infty$ limit,
consistent with the numerical results shown in Fig.~\ref{fig:entropyresults} (d)
(note that the latter is plotted on a log scale).
A quantitative estimate of the plateau entropy using the sigma model
requires solving the temporally nonlocal saddle-point equation with a cyclic
replica permutation boundary condition imposed at the final time \cite{Guo24,Poboiko24}.
In fact, it turns out that the quadratic sigma model action in Eqs.~(\ref{eq:sigma}) and (\ref{eq:lambda00})
is insufficient to significantly improve upon the annealed estimate for the entropy jump.
A calculation using a \emph{generalized sigma model action}
is described in
the EM and the SM~\cite{supp};
the result is the ``Quenched'' curve in Fig.~\ref{fig:entropyresults} (g).

\emph{Discussion and outlook}---We have shown that arbitrarily weak monitoring heats up the
chiral edge states, producing a ``jump'' in the
bulk-boundary
entanglement relative to the ground state.
While strong monitoring Zeno freezes the outermost
layer of the crystal,
the chiral edge mode reconstructs into the adjacent layer, where it is effectively weakly monitored --- consistent with the topological protection of the chiral edge mode in symmetry class A. The edge reconstruction here parallels the relocation of topological edge states under strong boundary disorder \cite{WuDuSacksteder2013,Schubert2012,Ringel2012}.

As an outlook, it would be interesting to study other symmetry classes \cite{CMJian2022,XiaoKawabata2026,Jian25} as well as the effects of interactions \cite{SKJian2021,Guo24,Poboiko24,Tiutiakina24,FosterGuoJianLudwig2026}. We note that these two aspects can be intertwined: not all Altland--Zirnbauer symmetry classes are accessible to monitored Gaussian (free-fermion) circuits without post selection \cite{Jian25}, and for their realization it is necessary to involve either
interactions
or non-Gaussian measurements.

\begin{acknowledgments}
\emph{Acknowledgments}---We acknowledge useful discussions and previous collaborations with Andreas Ludwig. C.-M.J. is supported by the Alfred P. Sloan Foundation through a Sloan Research Fellowship.

\emph{AI Use Disclosure}---ChatGPT Codex was employed in parts of this work.
The formulation and evaluation of the generalized sigma
model action was performed by GPT 6.0 Astra; analytical steps were verified
by the authors.
The numerical simulation code is written and developed by GPT 5.6 Sol and 6.0 Astra. The language of the manuscript is polished using GPT 6.0 Astra and 6.2 Astra.
The authors take full responsibility for the content of the publication.
\end{acknowledgments}

\putbib[\jobname Notes,Refsv2,SM/MCI--SM-saddle]

\appendix

\clearpage
$\phantom{0}$\\
\centerline{{\bf End Matter}}
\vspace{2pt}

\emph{Appendix: Monitoring details}---For one density measurement on
the $y = 0$ boundary of the semi-infinite Chern insulator of
mode $i=(x, y = 0,\pm)$
[where $\pm$ labels the $\sigma_x$ orbital in Eq.~(\ref{eq:monitored-modes})],
a real readout $\upsilon$ over an interval $\Delta t$
is represented by the Gaussian Kraus operator
\begin{align}
    K_i(\upsilon)
    &=
    \left(\frac{\kappa}{2\pi}\right)^{1/4}
    \exp\left[-\frac{\kappa}{4}(\upsilon-q_i)^2\right],
\nonumber\\
     q_i&=2n_i-1,\qquad \kappa=\Gamma_m\Delta t.
\label{eq:gaussian-kraus}
\end{align}
Due to $n_i=0,1$, these operators satisfy the POVM condition $\int d\upsilon\,K_i^\dagger(\upsilon)K_i(\upsilon)=I$.
To specify an evolution trajectory, divide time into intervals $\Delta t$.
Each step consists of unitary evolution $\mathcal U=e^{-iH_0\Delta t}$
followed by measurements of all boundary occupations. For step $n$, let
$K_n=\prod_{x,s=\pm}K_{(x,0,s)}(\upsilon_{x,s,n})$ collect the Kraus operators
for its readouts $\upsilon_{x,s,n}$. Starting from the half-filled pure ground-state
density matrix $\rho_0$, the unnormalized density matrix for the full
record at $t=N\Delta t$ is
\begin{align}
    D[\upsilon(t)]
    &=
    K_N\mathcal  U
    \cdots
    K_1 \, \mathcal U
    \,
    \rho_0
    \,
    \mathcal U^\dagger \, K_1^\dagger
    \cdots
    \mathcal U^\dagger K_N^\dagger.
     \label{eq:trajectory-density-matrix}
\end{align}
Its trace gives the Born probability density of the measurement record,
with respect to $\prod_{n,x,s}d\upsilon_{x,s,n}$, and the normalized conditioned
state is $\rho(t)=D(t)/\operatorname{Tr}D(t)$. Continuous monitoring is
the limit $\Delta t\to0$ at fixed $\Gamma_m$.

\begin{figure}[b!]
    \centering
    \includegraphics[width=0.7\linewidth]{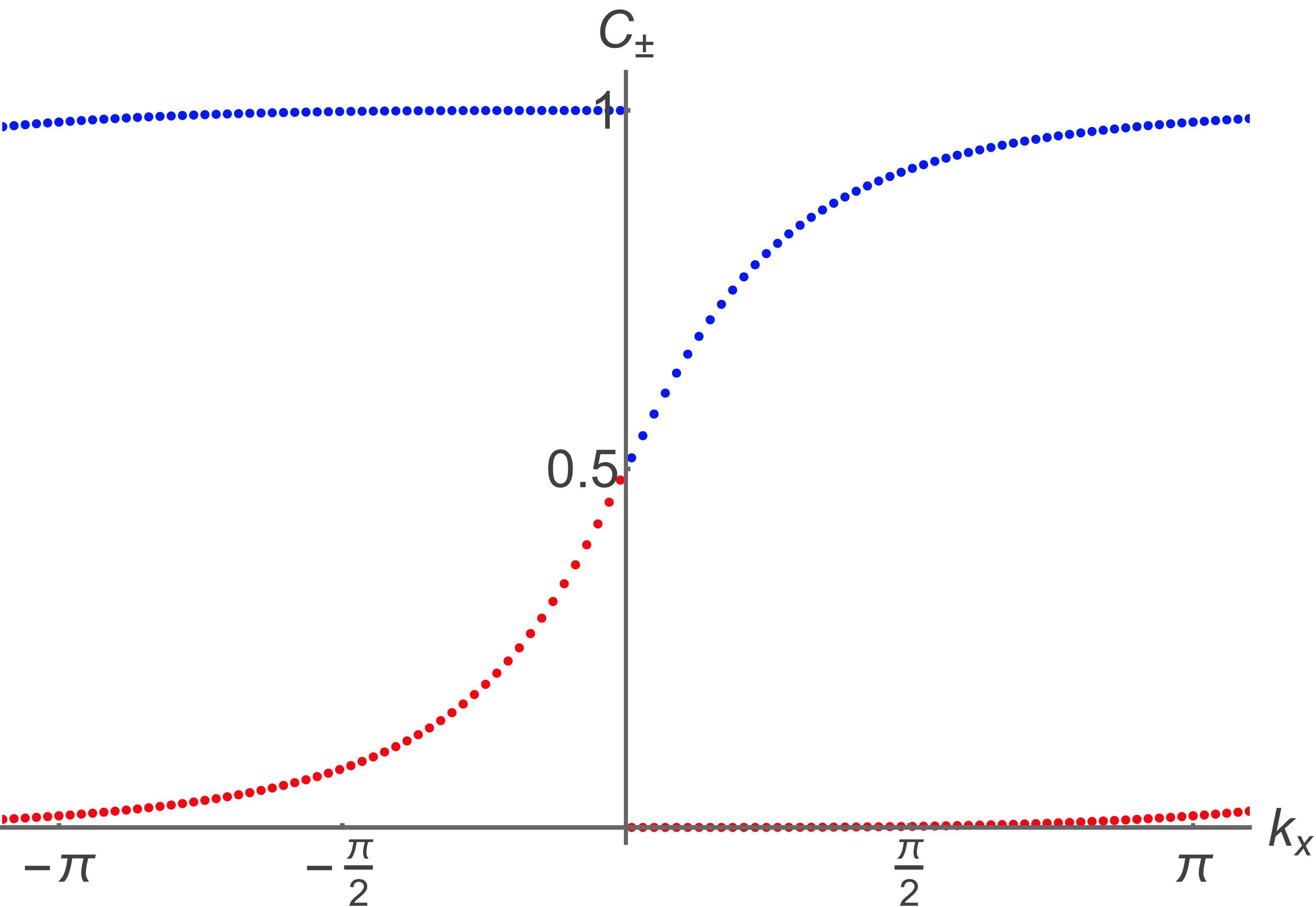}
    \caption{
    Eigenvalues $C_{\pm}(k_x)$
    of the one-particle density matrix $C_A(k_x)$
    for the bulk-edge entanglement entropy
    in the absence of monitoring, evaluated for $r = 1$.
    }
    \label{fig:Cpm}
\end{figure}

\emph{Appendix: Sigma model via nested Schur complements}---After averaging over
measurements and decoupling the resulting 4-fermion terms with matrix fields,
the action can be written as \cite{Guo24}
\begin{align}
    S
    =&\,
    \frac{1}{2 \Gamma_m}
    \sum_{\sigma = \pm}
    \sum_{x}
    \int d t \,
    \tr\!\left\{\left[\hat{Q}_\sigma(t,x) \, \tau_x\right]^2\right\}
\nonumber\\
    &\,
    \qquad
    -
    \tr
    \left\{\log
    \begin{bmatrix}
    \left(L_0 + \hat{Q}\right) & \ket{-}\!\bra{+} \\[5pt]
    \ket{+}\!\bra{-} & \left(G_0\right)^{-1}
    \end{bmatrix}_{y}
    \right\},
\label{eq:S1}
\end{align}
where we integrate out the fermions with Keldysh Green's function $G_2$ [Eq.~(\ref{eq:G2})]
on rows $y= 0,1$, $\hat{Q}_{\pm}$ decouples independent edge- and bulk-orbital measurement channels,
$\hat{Q} = \diag(\hat{Q}_+,\hat{Q}_-)_\sigma$ is a matrix in orbital, Keldysh, and replica spaces, and $\tau_x$ is a
Keldysh-space Pauli matrix [we employ the Larkin-Ovchinnikov (LO) basis \cite{Kamenev23,Guo24}].
Note that in the absence of the layer off-diagonal terms $\ket{\pm}\!\bra{\mp}$,
$S$ describes an isolated, non-topological 1D monitored chain and a disconnected,
unmonitored 2D Chern insulator boundary.

The matrix $\hat{Q}$ takes the saddle-point value $\hat{Q}_\spp = i (\Gamma_m/2) \tau_z$ \cite{Guo24}.
Goldstone fluctuations are independent of orbital space and are parameterized by
\begin{align}
    \hat{Q}
    \equiv&\,
    i
    {\textstyle{\left(\frac{\Gamma_m}{2}\right)}}
    \hat{q}
    =
    i
    {\textstyle{\left(\frac{\Gamma_m}{2}\right)}}
    \left(\tau_z + \widehat{\delta q}\right),
\\[3pt]
    \widehat{\delta q}
    \equiv&\,
    \frac{1}{2}
    \begin{bmatrix}
    \hx + \hx^\dagger - 2 & \hx^\dagger - \hx
    \\
    \hx - \hx^\dagger & - \hx - \hx^\dagger + 2
    \end{bmatrix}_{\mathsf{LO}},
\end{align}
with the SU($R$) matrix field satisfying $\hx^\dagger \hx = 1_R$.
With this constraint, the action in Eq.~(\ref{eq:S1}) reduces
to the trace-log.

In the strong monitoring limit, we can integrate out the outer $y=0$
layer; the block inversion yields
\begin{align}
    S
    \sim&\,
    -
    \tr
    \left\{
    \log
        \left[
             \left(G_0\right)^{-1}
                -
                \ket{+}\!\bra{-}\left(L_0 + \hat{Q}\right)^{-1}\ket{-}\!\bra{+}
        \right]
    \right\}.
\label{eq:S2}
\end{align}
Now
\begin{align}
    \left[L_0 + i (\Gamma_m/2) \hat{q}\right]^{-1} \sim - i (2/\Gamma_m) \hat{q},
\end{align}
using $\hat{q}^2 = 1$ and assuming that the monitoring rate is much larger
than the bandwidth of the $y = 0$ chain.
Then
\begin{align}
    S
    \sim&\,
    -
    \tr
    \left\{
    \log
        \begin{bmatrix}
             \omega - s_k + i \frac{2}{\Gamma_m} \hat{q}
        &
            - m_k
        \\
            - m_k
        &
            \omega + s_k - \Sigma(\omega,k_x)
        \end{bmatrix}_\sigma
    \right\},
\label{eq:S3}
\end{align}
where the block decomposition is in the orbital $\sigma_x = \pm 1$ basis
and $s_k \equiv \sin k_x$.
Finally, integrating out the bulk ($-$) orbital channel, we get
\begin{align}
    S
    =
    -
    \tr
    \left\{
    \log
    \left[
        1 + G_{\spp} \, i \, (2/\Gamma_m) \, \widehat{\delta q}
    \right]
    \right\},
\label{eq:S4}
\end{align}
where the effective saddle-point Green's function
for the new edge that emerges along row $y = 1$
in the strong-monitoring limit is
\begin{align}
    G_{\spp}(\omega,k_x)
    =
    \!
    \left[
    \begin{aligned}
    &\,
        \omega - s_k + i \frac{2}{\Gamma_m} \tau_z
    \\
    +
    &\,
        \frac{m_k^2 \, (\omega - s_k)}{
        Z_k + (\omega - s_k)\left[\Sigma_{\mathrm{reg}}(\omega,k_x) - \omega - s_k\right]
        }
    \end{aligned}
    \right]^{-1}\!\!\!\!\!.
    \label{eq:Gspp}
\end{align}
Here $\Sigma_{\mathrm{reg}}(\omega,k_x)$ is the regular part of the self-energy
due to the bulk (with zero residue on the edge shell $\omega = s_k$).
Close to the edge shell, we can approximate
\begin{align}
    G_{\spp}(\omega,k_x)
    \sim
    \frac{Z_k}{\omega - s_k + i \left(\frac{2 Z_k}{\Gamma_m}\right) \tau_z}.
    \label{eq:Gsppfinal}
\end{align}
This is the saddle-point chiral edge-state Green's function
in the \emph{weak-monitoring} limit
(since the rate $\Gamma_m \rightarrow \infty$).
Note that $G_{\spp}(\omega,k_x)$ contains only retarded and advanced
components; the Keldysh contribution \emph{to the edge Green's function}
is zero due to measurement-induced heating \cite{Poboiko23,Guo24}.

To obtain the sigma model action, we expand Eq.~(\ref{eq:S4}) in powers
of $\widehat {\delta q}$.
The first-order contribution is
\begin{align}
    S_1
    =&\,
    -
    \frac{1}{\Gamma_m}
    \int d t \, d x \,
    \tr\left[ \tau_z \, \widehat {\delta q}(t,x) \right]
\nonumber\\
    =&\,
    -
    \frac{1}{\Gamma_m}
    \int d t \, d x \,
    \tr\!_R\left[\hx + \hx^\dagger\right],
    \label{eq:S1order}
\end{align}
where we use the sum rule
\[
    \int \frac{d \omega}{2 \pi} \, \frac{d k_x}{2 \pi} \, G_{\spp}(\omega, k_x) = - \frac{i}{2} \tau_z.
\]
Eq.~(\ref{eq:S1order}) receives contributions from the entire spectrum
(bulk and edge) due to the sum rule evaluation.

At second order,
\begin{align}
    S_2
    =
    -
    \left(\frac{2}{\Gamma_m}\right)^2
    \int &\frac{d \omega}{2 \pi} \, \frac{d k_x}{2 \pi}\,
    \Pi(\omega,k_x)
\nonumber\\
    &\,\times \tr\!_R\!\left[\hy(\omega,k_x) \, \hy(-\omega,-k_x)\right],
    \label{eq:S2order}
\end{align}
where we expand \cite{Guo24}
\begin{align}
    \widehat{\delta q}
    \sim
    -(i/2)\,
    \tau_y\,
    (\hx - \hx^\dagger)
    \sim
    \tau_y \, \hy.
\end{align}
Here $\hx = \exp(i \hy)$ and $\hy^\dagger = \hy$.
In Eq.~(\ref{eq:S2order}),
$\Pi(\omega,k_x)$ denotes the fermion bubble evaluated
explicitly in the SM~\cite{supp}.

Combining Eqs.~(\ref{eq:S1order}) and (\ref{eq:S2order}), resumming the
Gaussian fluctuations to get the constrained $\hx$ and $\hx^\dagger$ fields,
and neglecting spatial gradients gives
Eqs.~(\ref{eq:sigma}) and (\ref{eq:lambda00}).
The explicit form of the mass term due to the bulk is
\begin{align}
    M_X
    =
    \frac{2}{\Gamma_m}
    \!
    \left\{
        1
        -
        \frac{1}{2 \pi}
        \!\!
        \left[
        \begin{aligned}
        &\,
            (3 r + 1)\sqrt{r(2-r)}
        \\
        &\,
            +
            2(1 - 2 r^2)
            \tan^{-1}
            \left(\sqrt{\frac{2}{r} - 1}\right)
        \end{aligned}
        \right]
        \!\!
    \right\}.
    \label{eq:MXEval}
\end{align}

\emph{Appendix: Generalized sigma model saddle-point calculation sketch}---The above construction of the sigma model
in Eqs.~(\ref{eq:sigma}) and (\ref{eq:lambda00}) follows the usual route familiar from electron systems in
equilibrium with quenched disorder \cite{Kamenev23,AltlandBook}:
determine the saddle-point configuration for the fermionic trace-log,
evaluate the quadratic fluctuation kernel, and
express the resulting action in terms of the nonlinear field constrained to the curved
``target manifold''
$\hx^\dagger\hx=1_R$.
The constraint is imposed by hand, without an exact integration over massive-mode fluctuations away from this manifold.
A further local approximation to the temporal kernel, neglecting the logarithm in Eq.~(\ref{eq:lambda00}), gives Eq.~(\ref{eq:SAsigma})
as the saddle-point entropy per boundary site (see the SM~\cite{supp}).
This result \emph{qualitatively} explains the monitoring-independent bulk-boundary entanglement entropy plateau in the strong-monitoring limit, as described in the main text and observed in the numerics shown in Fig.~\ref{fig:entropyresults} (d).

In order to obtain the \emph{quantitative} result for the quenched entropy in Fig.~\ref{fig:entropyresults} (g), a more elaborate saddle-point calculation is needed. This is described in detail in the SM~\cite{supp}; here we sketch the essential ingredients.
The starting point is the effective edge trace-log in Eq.~(\ref{eq:S4}), using the nearly on-shell propagator in Eq.~(\ref{eq:Gsppfinal}).
In the large-$\Gamma_m$ limit, $\left(G_{\spp} /\Gamma_m\right) \widehat{\delta q}$ is of order one. For a saddle-point configuration $\hx_{\spp}(t)$ that involves a finite deformation, truncation of the trace-log to quadratic order is not justified. Instead, a \emph{generalized sigma model action} must be employed, which retains terms to all orders in the fermion determinant.

The key steps are as follows. We work in the ``replica Fourier'' basis that diagonalizes the replica permutation operator needed to calculate entanglement.
Then $\hx_{\spp}$ can be taken to be a diagonal matrix, with $N$ diagonal phases $\exp(i\theta_\ell)$, $\ell=1,\ldots,N$, to calculate the $N$th Renyi entropy \cite{Poboiko24}.
Each diagonal element contributes a phase variable $\theta_\ell(t)$ to be optimized for the saddle point. The log-det for each $\theta_\ell(t)$ contains a single fermion mode, whose determinant can be evaluated by  an ordinary differential equation~\cite{KKirstenFunctionalAoP2003,SMDowker12}. The physical meaning of this ODE is to  re-express the Keldysh evolution as a Lindblad equation \cite{Sieberer16,SMThompsonKamenev23} for a synthetic density matrix.

In a fixed configuration $\theta_\ell(t)$ and fixed boundary momentum $k=k_x$, the Lindblad evolution produces ``probabilities'' (which may be complex-valued) $p_{k,0}$ and $p_{k,1}$ for the edge mode to have occupation zero or one. These correspond to correlation matrices
\begin{align}
    C_{k,n} \equiv C_{\mathrm{bulk}}(k) + n \, P_+ \, Z_k, \;\; n \in \{0,1\},
\end{align}
which act on the orbital $\sigma_x = \pm$ space of row 1.
Combining the corresponding density matrices with the weights $p_{k,0}$ and $p_{k,1}$ obtained from the Lindblad solution, we calculate the number-counting contribution to the action needed to evaluate entanglement via the usual free-fermion methodology~\cite{SMKlich03,Peschel2003},
as detailed in the SM~\cite{supp}.

The summed contribution from all replica Fourier channels depends on the $N$ nontrivial angles $\{\theta_\ell(t)\}$. The sum over $N$ can be performed before optimizing the angles by representing it as a contour integral, similar to a Matsubara summation. The final action is a functional of only a single angle $\theta(t,u)$, a function of time and the contour variable $u$.
The saddle-point solution is obtained numerically through optimization of the Lindbladian evolution,
leading to the ``Quenched'' curve in Fig.~\ref{fig:entropyresults} (g).

%% file: SM/MCI--SM-v3.tex
\setcounter{secnumdepth}{3}
\counterwithout*{equation}{section}
\setcounter{section}{0}
\setcounter{subsection}{0}
\setcounter{subsubsection}{0}
\setcounter{equation}{0}
\setcounter{figure}{0}
\setcounter{table}{0}
\renewcommand{\theequation}{S\arabic{equation}}
\renewcommand{\thefigure}{S\arabic{figure}}
\renewcommand{\thetable}{S\arabic{table}}
\renewcommand{\theHequation}{SM.\arabic{equation}}
\renewcommand{\theHfigure}{SM.\arabic{figure}}
\renewcommand{\theHtable}{SM.\arabic{table}}
\renewcommand{\theHsection}{SM.\arabic{section}}
\renewcommand{\bibnumfmt}[1]{[S#1]}
\renewcommand{\citenumfont}[1]{S#1}
\let\Tr\SMTr
\let\tr\SMtr
\renewcommand{\Re}{\text{Re}}
\renewcommand{\Im}{\text{Im}}
\graphicspath{{SM/}}

\title{Supplementary Material --- Topologically protected bulk-boundary entanglement: Monitored edge of a Chern insulator}
\author{Haoyu Guo}
\affiliation{Department of Physics, Cornell University, Ithaca, New York 14853, USA}
\author{Chao-Ming Jian }
\affiliation{Department of Physics, Cornell University, Ithaca, New York 14853, USA}
\author{Matthew S. Foster}
\affiliation{Department of Physics and Astronomy, Rice University, Houston, Texas 77005, USA}
\email{matthew.foster@rice.edu}

\date{\today}

\maketitle
\tableofcontents

\section{Unmonitored boundary Green's function}\label{sec:unGF}

In the absence of monitoring, the Green's function for the semi-infinite cylindrical 2D Chern insulator
shown in Fig.~\ref{fig:setup}, evaluated on the boundary row $y = 0$, satisfies a version of Eq.~(\ref{eq:G2}) in the main
text:
\begin{align}
    \left(G\right)_{0,0}
    =
    \left\{
    \begin{bmatrix}
    L_0 & \ket{-}\!\bra{+} \\[3pt]
    \ket{+}\!\bra{-} & \left(G\right)_{1,1}^{-1}
    \end{bmatrix}_{y}^{-1}
    \right\}_{0,0}
    =
    \left(
    L_0
    -
    \ket{-}\!\bra{+} \left(G\right)_{1,1}\ket{+}\!\bra{-}
    \right)^{-1},
\end{align}
where  $\left(G\right)_{0,0}$  [$\left(G\right)_{1,1}$] includes
all possible hopping processes into the bulk that start and end on layer $0$ ($1$).
Here we have set the hopping strength $t_0 = 1$. Here $\ket{\pm}$ denotes the eigenstate of $\sigma_x=\pm1$.
In the absence of monitoring or other perturbations, we impose
$\left(G\right)_{0,0} = \left(G\right)_{1,1} \equiv G_0$, leading
to the self-consistent equation
\begin{align}
    G_0 = \Big[L_0 -  \ket{-}\!\bra{+} G_0 \ket{+}\!\bra{-}\Big]^{-1},
    \qquad
    L_0 = \omega -  \bigl[\sigma_x\sin k_x + \sigma_z(r-\cos k_x)\bigr].
\end{align}
Solving this $2 \times 2$ matrix equation with a causal pole prescription
and restoring $t_0$
gives the retarded Green's function in the main text,
Eqs.~(\ref{eq:edge-green})--(\ref{eq:edge-pole}).

\section{Sigma model details}\label{sec:NLsM}

\subsection{Fermion bubble \label{sec:NLsMbubble}}

\begin{figure}[t!]
\begin{center}
\includegraphics[width=0.4\textwidth]{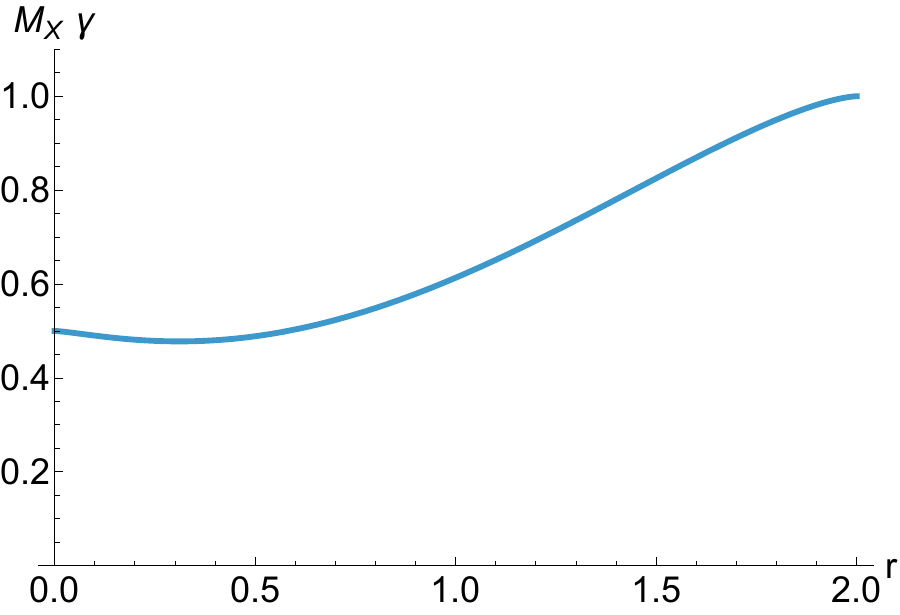}
\caption{Sigma-model mass parameter $\gamma M_X(r)$, from Eq.~(\ref{MXDef}).
\label{Fig--mass}
}
\end{center}
\end{figure}

In the second-order gradient expansion for the sigma-model action in Eq.~(\ref{eq:S2order}) of the main text, the fermion bubble is
\begin{align}
	\Pi(\omega,k)
	=
	\frac{1}{2}
	\intl{\Omega,q}
	\tr_{\tau}
	\left[
		G_\spp\left(\Omega + \frac{\omega}{2},q + \frac{k}{2}\right)
		\,
		\tau_y
		\,
		G_\spp\left(\Omega - \frac{\omega}{2},q - \frac{k}{2}\right)
		\,
		\tau_y
	\right],
\end{align}
where
\[
    \intl{\Omega,q} \equiv \int_{-\infty}^\infty \frac{d \Omega}{2 \pi} \int_{-\pi}^\pi \frac{d q}{2 \pi}.
\]
For a temporal boundary layer calculation, we can neglect the momentum dependence of the bubble.
The simplest approximation replaces $G_\spp$ in Eq.~(\ref{eq:Gspp}) of the main text with the ``nearly'' on-shell edge
version in Eq.~(\ref{eq:Gsppfinal}),
\begin{align}
	\Pi(\omega,0)
	\simeq&\,
	\frac{1}{2}
	\intl{\Omega,q}
	\left[
		G_\spp^R\left(\Omega + \frac{\omega}{2},q\right)
		\,
		G_\spp^A\left(\Omega - \frac{\omega}{2},q\right)
		+
		G_\spp^A\left(\Omega + \frac{\omega}{2},q\right)
		\,
		G_\spp^R\left(\Omega - \frac{\omega}{2},q\right)
	\right]
\nonumber\\
	=&\,
	\intl{\Omega,q}
	\left\{
		\frac{
			4 \gamma^2
			\left[
				\gamma^2 Z_q^2 (2 s_q - \omega - 2 \Omega) (2 s_q + \omega - 2 \Omega) + 4 Z_q^4
			\right]
		}{
			\gamma^4 \left[\omega^2 - 4 (s_q - \Omega)^2 \right]^2
			+
			8 \gamma^2 Z_q^2 \left[
						4 (s_q - \Omega)^2 + \omega ^2
					\right]
			+
			16 Z_q^4
		}
	\right\}
\nonumber\\
	=&\,
	\intl{q}
	\frac{2 \gamma  Z_q^3(q)}{(\gamma \omega)^2 + 4 Z_q^2(q)},
\end{align}
where
\begin{align}\label{SMeq:gamma}
    \gamma \equiv \frac{\Gamma_m}{2}.
\end{align}
Now,
\begin{align}
	Z_q
	=
	\left(1 - m_q^2\right)\theta\left(1 - m_q^2\right).
\end{align}
The threshold condition for nonzero edge quasiparticle weight $Z_q > 0$ is $|m_{\pm q^*}| = 1$, or
\begin{align}
	\pm q^* = \pm \arccos\left(r - 1\right),
\end{align}
valid for $0 < r < 2$.
Then
\begin{align}
	\Pi(\omega,0)
	=&\,
	\frac{2 \gamma}{\pi}
	\int_{0}^{\arccos\left(r - 1\right)}
	d q
	\,
	\frac{\left\{1 - \left[r - \cos(q)\right]^2\right\}^3}{(\gamma \omega)^2 + 4 \left\{1 - \left[r - \cos(q)\right]^2\right\}^2}
\nonumber\\
	=&\,
	\frac{2 \gamma}{\pi}
	\int_{r - 1}^{1}
	\frac{d y}{\sqrt{1 - y^2}}
	\,
	\frac{\left[1 - (r - y)^2\right]^3}{(\gamma \omega)^2 + 4 \left[1 - (r - y)^2\right]^2}.
    \label{eq:integral}
\end{align}
For $\omega = 0$, we have
\begin{align}\label{Pi00}
	\Pi(0,0)
	=&\,
	\frac{\gamma}{4 \pi}
	\left[
		(3 r + 1) \sqrt{r(2 - r)}
		+
		2\left(1 - 2 r^2\right)
		\tan^{-1}\left(\sqrt{\frac{2}{r}-1}\right)
	\right].
\end{align}
We combine Eqs.~(\ref{eq:S1order}) and (\ref{eq:S2order}) in the main text with Eq.~(\ref{Pi00}) to get the mass term:
\begin{align}\label{MXDef}
\begin{gathered}
	S_M
	=
	-
	\frac{M_X}{2}
	\intl{t,x}
	\tr_R\left[\hx + \hx^\dagger\right],
\\
	M_X
	=
	\frac{1}{\gamma}
	-
	\frac{2\Pi(0,0)}{\gamma^2}
	=
	\frac{1}{\gamma}
	\left\{
		1
		-
		\frac{1}{2 \pi}
		\left[
			(3 r + 1) \sqrt{r(2 - r)}
			+
			2\left(1 - 2 r^2\right)
			\tan^{-1}\left(\sqrt{\frac{2}{r}-1}\right)
		\right]
	\right\}.
\end{gathered}
\end{align}
We plot the mass $M_X(r)$ in Fig.~\ref{Fig--mass}.

\subsubsection{Integral evaluation for nonzero $\omega$}

\begin{figure}[t!]
\begin{center}
\includegraphics[width=0.45\textwidth]{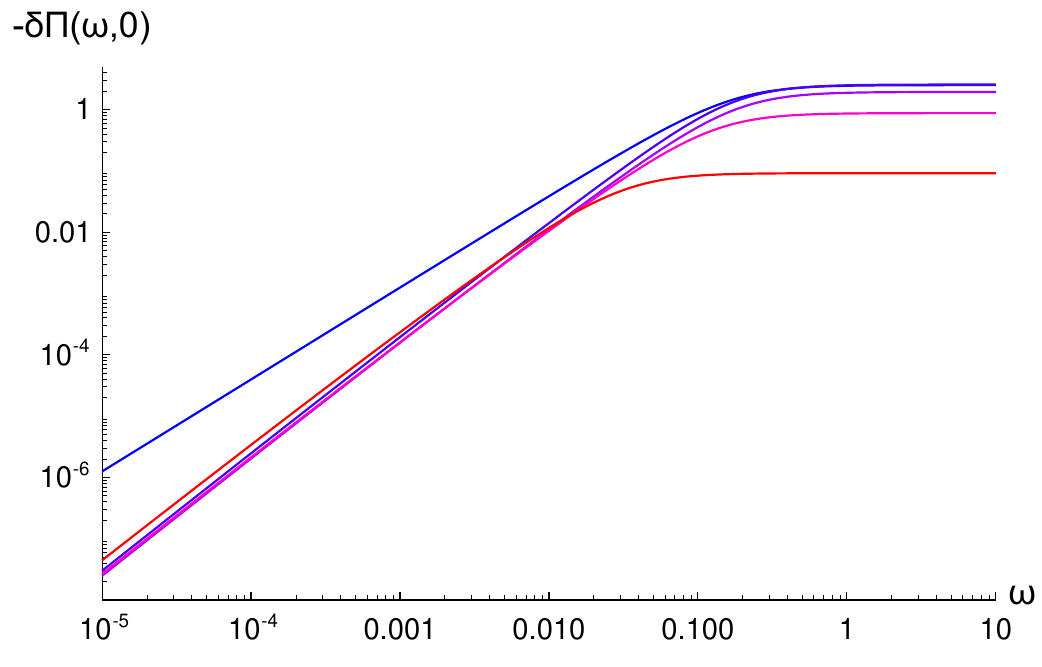}
\caption{Sigma-model frequency-coupling function $-\delta\Pi(\omega,0)$,
from Eq.~(\ref{dPiDef}) and its $r=0$ limit in Eq.~(\ref{eq:r-zero-exact}).
Results are shown for $\gamma=10$ and
$r=\{0,0.5,1.0,1.5,1.9\}$ (blue to red).
\label{Fig--dPi}}
\end{center}
\end{figure}

We now evaluate the edge-state-dominated bubble for real $\omega$, $\gamma > 0$, and $0 < r < 2$ [Eq.~(\ref{eq:integral})].
Introduce
\begin{align}
	h\equiv\frac{\gamma|\omega|}{2},
\qquad
	s^*\equiv\sqrt{r(2-r)}=\sin(q^*),
\qquad
	c\equiv\sqrt{1+i h}.
	\label{eq:parameters}
\end{align}
A compact answer uses the elementary resolvent
\begin{align}
	F(z)
	\equiv&\,
	\frac{2}{\sqrt{z-1}\sqrt{z+1}}
	\arctan\left[
		\sqrt{\frac{2-r}{r}}\,
		\frac{\sqrt{z+1}}{\sqrt{z-1}}
	\right].
	\label{eq:resolvent}
\end{align}
The principal branch is assumed for the
complex square roots and arctangent in Eqs.~(\ref{eq:parameters}) and
(\ref{eq:resolvent}).
The frequency-dependent part of the bubble is
\bsub\label{dPiDef}
\begin{align}
    \!\!\!
	\delta\Pi(\omega,0)
    \equiv&\,
    \Pi(\omega,0)-\Pi(0,0)
\nonumber\\[6pt]
	=&\,
	-\frac{\gamma h^2}{4\pi}
	\Re\left[\frac{F(r+c)-F(r-c)}{c}\right]
	\label{eq:closed-form}
\\[12pt]
	=&\,
	-\frac{\gamma(\gamma\omega)^2}
	{16\pi\sqrt{1+(\gamma\omega/2)^2}}
	\sum_{\mu=\pm1}\frac{1}{\Delta_\mu e_\mu}
    \!
	\left\{
	\begin{aligned}
	&v(\mu \, u \, x_\mu-e_\mu^2)
	\left[\frac{\pi}{2}-\arctan\left(
	\frac{e_\mu[r\Delta_\mu-(2-r)R_\mu]}
	{v s^*(\Delta_\mu+R_\mu)}\right)\right]
	\\[8pt]
	&\quad-(\mu \, u \, e_\mu^2+v^2x_\mu)
	\arctanh\left[
	\frac{4s^*e_\mu R_\mu}
	{(\Delta_\mu+R_\mu)[r\Delta_\mu+(2-r)R_\mu]}
	\right]
	\end{aligned}
	\right\}\!,\!\!\!\!
    \label{SMeq:deltaPireal}
\\[12pt]
	u\equiv&\,
	\sqrt{\frac{1+\sqrt{1+h^2}}{2}},
\qquad
	v\equiv\frac{h}{2u},
\qquad
	x_\mu\equiv r + \mu \, u,
\qquad
	R_\mu\equiv(1+x_\mu)^2+v^2,
\\[10pt]
	\Delta_\mu\equiv&\,
	\sqrt{r^2(r+2 \, \mu \, u)^2+4v^2(r + \mu \, u)^2},
\qquad
	e_\mu\equiv\sqrt{\frac{\Delta_\mu-r^2-2 \, \mu \, r \, u}{2}}.
\end{align}
\esub
The second form in Eq.~(\ref{SMeq:deltaPireal})
is manifestly real. All displayed real square roots
are nonnegative, $e_\mu>0$, and the argument of $\arctanh$ lies between
zero and one. Here $u+i v=c$, and $\mu=\pm1$ is a summation index
for the two roots of the denominator.
The first line is useful for a compact expression, while the second uses only
the real radicals $u$, $\Delta_\mu$, and $e_\mu$.
The result for $-\delta\Pi(\omega,0)$ is plotted in Fig.~\ref{Fig--dPi}.

\subsubsection{Frequency coupling term}

From Eq.~(\ref{eq:S2order}) in the main text, the frequency-coupling term is
\begin{align}
	S_2
	=&\,
	\frac{1}{2}\intl{\omega,x}
	\lambda_{00}(\omega)\,
	\tr_R\left[\omega^2 \, \hx^\dagger(\omega,x)\,\hx(\omega,x)\right],
\qquad
	\lambda_{00}(\omega)
    \equiv
    -\frac{2}{(\gamma \omega)^2}\delta\Pi(\omega,0).
    \label{eq:S2EvalFinal}
\end{align}

For fixed $0<r<2$, the small-$\omega$ expansion is
\begin{align}
	\delta\Pi(\omega,0)
	=&\,
	-\frac{\gamma^3\omega^2}{16\pi\sqrt{r(2-r)}}
	\left\{
	\log\left[\frac{8r(2-r)}{\gamma|\omega|}\right]
	+2\sqrt{\frac{2-r}{2+r}}\,\arccos\left(\frac r2\right)
	\right\}
	+\ord{|\omega|^3},
	\label{eq:bubble-small-frequency}
\\[10pt]
	\lambda_{00}(\omega)
	=&\,
	\frac{\gamma}{8\pi\sqrt{r(2-r)}}
	\left\{
	\log\left[\frac{8r(2-r)}{\gamma|\omega|}\right]
	+2\sqrt{\frac{2-r}{2+r}}\,\arccos\left(\frac r2\right)
	\right\}
	+\ord{|\omega|},
	\label{eq:kernel-small-frequency}
\end{align}
which is Eq.~(\ref{eq:lambda00}) in the main text with $\gamma = \Gamma_m/2$.

At the topological quantum phase transition between $C = \pm 1$ Chern
insulators at $r = 0$,
the exact result simplifies to
\begin{align}
	\left.\delta\Pi(\omega,0)\right|_{r=0}
	=&\,
	-\frac{\gamma h^{3/2}}{2\sqrt{2}}
	\frac{\sqrt{\sqrt{1+h^2}-h}}{\sqrt{1+h^2}},
\qquad
	\left.\Pi(0,0)\right|_{r=0}=\frac{\gamma}{4}.
	\label{eq:r-zero-exact}
\end{align}
Thus
\begin{align}
	\left.\delta\Pi(\omega,0)\right|_{r=0}
	=&\,
	-\frac{\gamma^{5/2}}{8}|\omega|^{3/2}
	+\ord{|\omega|^{5/2}},
\\[8pt]
	\omega^2 \, \left.\lambda_{00}(\omega)\right|_{r=0}
	=&\,
	\frac{\sqrt{\gamma}}{4}|\omega|^{3/2}
	+\ord{|\omega|^{5/2}}.
	\label{eq:kernel-r-zero}
\end{align}

If, as a local-stiffness estimate, we replace the frequency-dependent braces
in Eq.~(\ref{eq:kernel-small-frequency}) by unity, then
$\lambda_{00}\simeq\gamma/[8\pi\sqrt{r(2-r)}]$. Combining this with
Eq.~(\ref{MXDef}) gives the corresponding boundary-layer estimate
(see Sec.~\ref{SMSec:SPentropy}, below)
\begin{align}
	\frac{\mathbb E_{\mathrm B}[S_{A_1}]}{L_x}
	\simeq&\,
	4\sqrt{M_X\lambda_{00}}
	=\sqrt{\frac{2}{\pi}}
	\sqrt{
	\frac{1}{\sqrt{r(2-r)}}
	\left\{
	1-\frac{(1-2r^2)\arccos(r-1)+(1+3r)\sqrt{r(2-r)}}{2\pi}
	\right\}},
\end{align}
which is the explicit version of Eq.~(\ref{eq:SAsigma}) in the main text.

\subsection{Saddle-point entropy neglecting temporal nonlocality \label{SMSec:SPentropy}}

Neglecting spatial gradients and treating the temporal stiffness $\lambda_{00}(\omega)$ as a constant,
the sigma model action is
\begin{align}
    S[\hx]
    =&\,
    -\frac{M_X}{2}
    \int_{-\infty}^0
    d t
    \int_{0}^{L_x}
    dx
    \,
    \tr\!_R\!\left[\hx + \hx^\dagger - 2 \hat{1}_R\right]
    +
    \frac{\lambda_{00}}{2}
    \int_{-\infty}^0
    d t
    \int_{0}^{L_x}
    dx
    \,
    \tr\!_R\!\left[
        \parr_t
        \,
        \hx^\dagger
        \,
        \parr_t
        \,
        \hx
    \right],
\label{SMeq:sigma}
\end{align}
where we take the initial condition to occur in the infinite past, while
the entanglement is computed at the final time $t = 0$.
In Eq.~(\ref{SMeq:sigma}), we include a constant term such that $S[\hx = \hat{1}_R] = 0$.

The mass term in Eq.~(\ref{SMeq:sigma}) couples to a class function of the field $\hx(t,x)$: although this term is SU($R$) symmetric
under a similarity transformation $\hx \rightarrow \hat{U}^\dagger \, \hx \, \hat{U}$ and $\hat{U} \in $ SU($R$),
$M_X > 0$ prefers the identity configuration $\hx = \hat{1}_R$.
At the final time slice, adjacent replicas are glued together by a signed permutation matrix $\hat{\mathcal{C}}_N$ in order to calculate the entanglement entropy
\cite{Guo24,Poboiko24},
\begin{align}
    \hx(0,x) =  \hat{\mathcal{C}}_N \oplus \hat{1}_{R-N},
    \quad
    \hat{\mathcal{C}}_N
    \rightarrow
    \begin{bmatrix}
    0  & 0 & 0 & \cdots & 0 & 1 \\
    -1 & 0 & 0 & \cdots & 0 & 0 \\
    0 & -1 & 0 & \cdots & 0 & 0 \\
    \vdots & \vdots & \vdots & \ddots & \\
    0 & 0 & 0 & \cdots & -1 & 0
    \end{bmatrix}.
\end{align}
Here $\hat{\mathcal{C}}_N$ acts on the first $N$ replicas, while the boundary condition for
the remaining $R-N$ replicas is the identity matrix. At the end of the calculation,
we take $R \rightarrow 1$ to enforce the Born rule, and separately $N \rightarrow 1$
in order to compute the entanglement entropy.

The eigenvalues of $\hat{\mathcal{C}}_N$ are Bloch factors  $\{e^{i \alpha_\ell}\}$,
where
\begin{align}
    \alpha_\ell = \frac{2 \pi}{N}\left(\ell - \frac{N+1}{2}\right), \quad \ell \in \{1,2,\ldots,N\}.
\label{SMeq:replicaAngles}
\end{align}
The saddle-point configuration of $\hx(t)$ can be expressed as
\begin{align}\label{SMeq:hxParam}
    \hx(t) = \hat{U}^\dagger \, \diag\{e^{i \theta_1(t)},e^{i \theta_2(t)},\ldots,e^{i \theta_N(t)},1,\ldots,1\} \, \hat{U},
\end{align}
where the $N$ phase variables satisfy the twisted boundary conditions
\begin{align}
    \theta_\ell(t = 0) = \alpha_\ell.
\label{SMeq:localTwistedBoundary}
\end{align}
The transformation $\hat{U}$ can be taken as the constant matrix that diagonalizes $\hat{\mathcal{C}}_N$;
any time-dependence in the diagonalizer costs additional action and can be neglected at the saddle-point level.

Inserting the parameterization of Eq.~(\ref{SMeq:hxParam}) into Eq.~(\ref{SMeq:sigma}) gives a sum of decoupled sine-Gordon actions,
\begin{align}
    \frac{S_N[\hx]}{L_x}
    =&\,
    \sum_{\ell = 1}^N
    \int_{-\infty}^0
    d t
\left[
    \,
    \frac{\lambda_{00}}{2}
    \,
    {\dot{\theta}_\ell}^2(t)
    +
    M_X
    \left\{
            1 - \cos\left[\theta_\ell(t)\right]
    \right\}
\right].
\label{SMeq:SG}
\end{align}
Only angles satisfying the twisted boundary condition contribute;
the saddle-point action is independent of the total number of $R$ replicas.

The solution to the equation of motion satisfying the boundary condition
for each angular variable is the sine-Gordon soliton,
\begin{align}
    \theta_\ell(t)
    =
    4 \tan^{-1}\left[
            \tan\left(\frac{\alpha_\ell}{4}\right)
            e^{t / \tau}
            \right],
    \qquad
    \tau \equiv \sqrt{\lambda_{00}/M_X}.
\end{align}
The action evaluates to
\begin{align}
    \frac{S_N}{L_x}
    =
    4 \sqrt{M_X \, \lambda_{00}}
    \,
    \sum_{\ell = 1}^N
   \left[1 - \cos\left(\alpha_\ell/2\right)\right]
    =
    4 \sqrt{M_X \, \lambda_{00}}
    \,
    \left[
    N - \csc\left(\frac{\pi}{2 N}\right)
    \right].
\end{align}
The entropy obtains from
\begin{align}
    \lim_{N \rightarrow 1}
    \parr_N
    S_N
    =
     4 \sqrt{M_X \, \lambda_{00}} \, L_x.
\end{align}

\section{Saddle-point entropy from generalized sigma model action}
\label{SMSec:twoRowSaddle}

The derivation of the nonlinear sigma model action in Eqs.~(\ref{eq:sigma}) and (\ref{eq:lambda00}) of the main text was presented in the \ifmaintext EM\else End Matter (EM)\fi{}
and in Sec.~\ref{sec:NLsMbubble}, above.
Here we retain the same constrained SU($R$) target manifold,
but determine the temporal domain-wall (``instanton'') saddle
used to compute the entanglement entropy
directly from the trace-log in Eq.~(\ref{eq:S4}).
In other words, we employ a sigma model with a \emph{generalized, non-local action} that retains terms of all orders
from the expansion of the fermion determinant.
Using the nearly on-shell propagator of Eq.~(\ref{eq:Gsppfinal}), we keep the full temporal dependence of the
frequency pole and all orders in the replica matrix field $\hx$,
together with the mass in Eq.~(\ref{eq:MXEval}) due to the bulk continuum.
The resulting determinant can be evaluated by a
two-state transfer equation for any specified field history. This remains a constrained saddle-point
approximation: fluctuations away from the manifold are frozen, not integrated exactly.

We calculate the bulk-boundary entanglement for the subsystem
$A_1\equiv\{y=0,1\}$,
which includes both orbitals and the full circumference of the outer two layers of the
boundary-monitored Chern-insulator cylinder.
This yields the quantitative estimate of the quenched, Born-averaged entropy labeled
``Quenched''
in Fig.~\ref{fig:entropyresults} (g) of the main text. The generalized sigma-model saddle-point matches well
the results from the simulated Chern insulator lattice model in this figure, and should be compared
to the annealed upper bound obtained from the mean density matrix in Eq.~(\ref{eq:CAmon})
[``Annealed'' in  Fig.~\ref{fig:entropyresults} (g)].
Entropies below are given per circumference cell.

\subsection{Fermion determinant and saddle-point parameterization}
\label{SMSec:slowProjection}

We first derive the fermion determinant and the semiclassical action that we need to minimize by variational method.

Set $t_0=1$ and use $\gamma=\Gamma_m/2$, as in Eq.~(\ref{SMeq:gamma}).
We take the semi-infinite bulk limit first and the stationary limit before sending $\gamma$ to infinity.
The bulk continuum is kept in its ground state, while the reconstructed edge mode has stationary occupation $1/2$
[Eq.~(\ref{eq:CAmon})].
For $0<r<2$, introduce the slow time $\mathsf{t}$ and the dimensionless mass $\mu_r$, defined via
\begin{align}
    \mathsf{t}\equiv\frac{t}{\gamma},
\qquad
    \int_k\equiv\int_{-\pi}^{\pi}\frac{dk}{2\pi},
\qquad
    \mu_r\equiv\gamma M_X=1-\int_k Z_k.
 \label{SMeq:twoRowScales}
\end{align}
The last equality follows from Eq.~(\ref{MXDef}).

We assume the saddle of interest is spatially homogeneous (independent of $x$), so we work on the time domain $-T\leq\mathsf{t}\leq0$, with $T>0$. Here, $\mathsf{t}=0$ is the final time where we insert the replica permutations to extract the entanglement, and $\mathsf{t}=-T$ represents the initial state of the system. Since we are interested in the entropy of the stationary limit, we will take $T\to\infty$ eventually and assume the system at $\mathsf{t}=-T$ is already at the stationary limit.

For momenta with $Z_k>0$, we employ the nearly on-shell Green's function in Eq.~(\ref{eq:Gsppfinal}) of the main text in the trace-log of Eq.~(\ref{eq:S4}).
Its field-dependent inverse is
\begin{align}
 G_{\spp}^{-1}+\frac{i}{\gamma}\widehat{\delta q}
 \simeq\frac{1}{Z_k}\left[i\partial_t-s_k+\frac{iZ_k}{\gamma}\hat q\right],
 \qquad \hat q=\tau_z+\widehat{\delta q}.
 \label{SMeq:twoRowPoleInverse}
\end{align}
The field-independent factor $1/Z_k$ cancels between the twisted and untwisted determinants in the evaluation of the entropy \cite{Guo24,Poboiko24}.
For the spatially uniform, fixed-eigenvector replica saddle of Eq.~(\ref{SMeq:hxParam}), each active eigenphase $\theta(\mathsf{t})$ therefore has the inverse propagator
\begin{align}
 D_{k,\theta}=i\partial_{\mathsf{t}}+iZ_k q_\theta,
 \qquad q_\theta=\tau_z\cos\theta+\tau_y\sin\theta,
 \label{SMeq:twoRowD}
\end{align}
after removing the conjugating by $\exp[-is_kt]$ to remove the $s_k$ term   and rescaling to $\mathsf{t}=t/\gamma$.
The same phase history couples to every momentum due to the translationally invariant boundary condition.
Replica eigenphases occur in opposite pairs, preserving the SU($R$) constraint.

Equation~(\ref{SMeq:twoRowD}) specifies the effective boundary-sector determinant to all orders in $\theta$.
The bulk continuum supplies the additional mass action $\mu_r\int d\mathsf{t}(1-\cos\theta)$.
This separation retains the full spectral sum rule in the first-order term: the pole part cancels against the static pole bubble, leaving the continuum weight $1-\int_kZ_k$ in $\mu_r$.
Near the slow pole, $G_{\spp}\,\delta q/\gamma$ is of order $\delta q$, so higher trace-log terms survive for a finite replica rotation.
\emph{This is why a generalized action is necessary for the calculation of the saddle-point entropy.}
The small-angle expansion of this determinant recovers the quadratic temporal kernel obtained above in Eqs.~(\ref{eq:S2EvalFinal})--(\ref{eq:kernel-small-frequency}). We check this explicitly in Eq.~(\ref{SMeq:twoRowBubbleCheck}) below.

The action per circumference cell is a sum over the $N$ active replica angles,
\begin{equation}
  \begin{aligned}
    \frac{S_N[\{\theta_\ell\}]}{L_x}
    &= \sum_{\ell=1}^{N}\mathcal E_r[\theta_\ell;\alpha_\ell],\\
    \mathcal E_r[\theta;\alpha]
    &\equiv \mu_r\int_{-T}^{0}d\mathsf{t}\,\bigl[1-\cos\theta(\mathsf{t})\bigr]
      -\int_k\log\mathcal Z_k[\theta;\alpha]-i\alpha .
  \end{aligned}
  \label{SMeq:twoRowFiniteNAction}
\end{equation}
The first term in $\mathcal E_r$ is the mass contribution.
For $Z_k>0$, $\mathcal Z_k$ is the normalized determinant of the edge operator in Eq.~(\ref{SMeq:twoRowD}),
\begin{equation} \label{eq:Zkdet}
    \mathcal Z_k[\theta_\ell;\alpha_\ell]
    =\frac{\det_{\rho_*,\hat W(k,z_\ell)}D_{k,\theta_\ell}}
           {\det_{\rho_*,I}D_{k,0}},
    \qquad z_\ell=e^{-i\alpha_\ell}.
\end{equation}
In Eq.~(\ref{SMeq:localTwistedBoundary}), $e^{i\alpha_\ell}$ is the eigenvalue of $\hat{\mathcal C}_N$ on channel $\ell$. The field $\hx$ carries the forward replica index first and the backward index second. For the $N$ active microscopic replicas on the cut, the final trace pairs the same indices in reverse order. Its one-particle sewing matrix from the forward to the backward branch is therefore $\hat{\mathcal C}_N^{\T}=\hat{\mathcal C}_N^{-1}$~\cite{Guo24,Poboiko24}, with eigenvalue $z_\ell=e^{-i\alpha_\ell}$ on the same channel.
The determinant subscripts specify the initial state $\rho_*$ at $\mathsf t=-T$ and the final insertion $\hat W(k,z_\ell)$ or $I$ at $\mathsf t=0$. Section~\ref{SMSec:edgeFermionBC} derives the corresponding boundary conditions.
For $Z_k=0$ there is no edge mode, so the bulk contribution $\mathcal Z_k[\theta_\ell;\alpha_\ell]$ retains the twist $\alpha_\ell$ and is independent of the phase history $\theta_\ell(\mathsf t)$.
The centering term $\log z_\ell=-i\alpha_\ell$ subtracts the mean count of one fermion in the two row-one orbitals, making each channel action particle-hole symmetric. It cancels in the sum since $\sum_\ell\alpha_\ell=0$.

The rest of the computation consists of the following steps
\begin{enumerate}
    \item Derive the boundary conditions for $D_{k,\theta_\ell}$ and evaluate its determinant by solving an ordinary differential equation (ODE). Section~\ref{SMSec:lindbladianMapping} also gives the equivalent evolution under a synthetic Lindbladian.
    \item Specify the boundary condition for $\theta(\mathsf{t})$.
    \item Perform the analytic continuation of sum over $\ell=1\dots N$ using a Matsubara method.
    \item Numerically optimize over $\theta(\mathsf{t})$.
\end{enumerate}

\subsection{Evaluation of the determinant}
\label{SMSec:twoStateTransfer}

In this section, we explain how to calculate the determinant defined in Eq.~\eqref{eq:Zkdet}. We first rotate from the LO basis back to the Keldysh contour ($T\bar{T}$) basis.
With $H=2^{-1/2}\left(\begin{smallmatrix}1&1\\1&-1\end{smallmatrix}\right)$, the change from LO fields gives
\begin{align}
	D_{k,\theta}
	\rightarrow
	\tau_z H D_{k,\theta}H
	=
	\begin{pmatrix}
		i\partial_{\mathsf{t}} & iZ_ke^{i\theta} \\
		-iZ_ke^{-i\theta} & -i\partial_{\mathsf{t}}
	\end{pmatrix}.
\label{SMeq:twoRowBranch}
\end{align}

\subsubsection{Computing determinant through ODE}
\label{SMSec:dirichletShooting}

We first illustrate the idea of calculating the determinant with an ODE~\cite{KKirstenFunctionalAoP2003,SMDowker12}, which turns the boundary-value problem on an interval $[-T,0]$ to a initial-value problem starting on $\mathsf{t}=-T$. This is also related to the shooting method for solving the boundary-value problem using the initial-value solver~\cite{SMDriscollBraun17}.

Consider the eigenvalue problem $H_V\phi=\lambda\phi$ on $[-T,0]$, where
$H_V=-\partial_{\mathsf t}^2+V(\mathsf t)$ and $\phi(-T)=\phi(0)=0$.
For $V=-\omega^2$, the equation becomes $\phi''+(\lambda+\omega^2)\phi=0$.
The two Dirichlet conditions select the sine modes
$\phi_j(\mathsf t)\propto\sin[k_j(\mathsf t+T)]$, with $k_j=j\pi/T$ and
$j=1,2,\ldots$. A nontrivial solution therefore exists precisely at
$\lambda=k_j^2-\omega^2$.
The free operator $H_0=-\partial_{\mathsf t}^2$ has the same eigenfunctions
with eigenvalues $k_j^2$. We choose $\omega>0$ distinct from every $k_j$.
For $\lambda$ outside the free spectrum, we take the ratio of the two
characteristic polynomials at a common mode cutoff $M$ and then let $M\to\infty$,
\[
 \frac{\det_{\rm DD}(H_V-\lambda)}{\det_{\rm DD}(H_0-\lambda)}
 =\lim_{M\to\infty}\prod_{j=1}^{M}
   \frac{k_j^2-\omega^2-\lambda}{k_j^2-\lambda}.
\]
At $\lambda=0$, Euler's product for the sine gives
\[
 \frac{\det_{\rm DD}H_V}{\det_{\rm DD}H_0}
 =\prod_{j=1}^{\infty}\left(1-\frac{\omega^2T^2}{j^2\pi^2}\right)
 =\frac{\sin(\omega T)}{\omega T}.
\]

In the shooting method we choose a trial $\lambda$ and solve
$(H_V-\lambda)y_V=0$ with $y_V(-T;\lambda)=0$ and $y'_V(-T;\lambda)=1$.
Writing $q^2=\lambda+\omega^2$, we obtain
\[
 y_V(\mathsf t;\lambda)=\frac{\sin[q(\mathsf t+T)]}{q},
 \qquad y_V(0;\lambda)=\frac{\sin(qT)}{q},
\]
with the value at $q=0$ taken by continuity. As $\lambda$ varies, the endpoint
$y_V(0;\lambda)$ vanishes precisely at $\lambda=k_j^2-\omega^2$, where the
solution satisfies the right Dirichlet condition. These zeros suggest that
$y_V(0;\lambda)$ is proportional to the characteristic determinant
$\det_{\rm DD}(H_V-\lambda)$. By Euler's sine product, the endpoint is
\[
 y_V(0;\lambda)=T\prod_{j=1}^{\infty}
 \frac{k_j^2-\omega^2-\lambda}{k_j^2}.
\]
Setting $\omega=0$ gives the corresponding product for $y_0(0;\lambda)$.
Taking their ratio cancels the common factor $T$ and the $k_j^{-2}$ in each
pair of factors, reproducing the spectral determinant ratio above.

For any real continuous $V(\mathsf t)$, the Gel'fand--Yaglom
formula~\cite{SMLevitSmilansky77,KKirstenFunctionalAoP2003} gives the same
identity for solutions with these unit-slope initial data,
\begin{equation}
  \frac{\det_{\rm DD}(H_V-\lambda)}{\det_{\rm DD}(H_0-\lambda)}
  =\frac{y_V(0;\lambda)}{y_0(0;\lambda)},
  \qquad \lambda\notin\{k_j^2\}_{j=1}^{\infty}.
  \label{SMeq:dirichletShooting}
\end{equation}
At $\lambda=0$ we write $y_V(\mathsf t)=y_V(\mathsf t;0)$.
Then $y_0(\mathsf t)=\mathsf t+T$, and for $V=-\omega^2$ the ratio reduces
to $\sin(\omega T)/(\omega T)$.

The method applies to other types of boundary conditions as well.
The eigenfunctions for mixed Dirichlet--Neumann (DN) conditions satisfy
$y(-T)=0$ and $y'(0)=0$. We propagate $y_V$ from the same unit-slope initial
data and evaluate $y'_V(0)$ at the right endpoint.
For $V=-\omega^2$, the solutions above give
\[
 \frac{\det_{\rm DN}H_V}{\det_{\rm DN}H_0}
 =\frac{y'_V(0)}{y'_0(0)}=\cos(\omega T).
\]
At a zero of the cosine, $y_V$ itself satisfies both boundary conditions and the determinant vanishes.

Another example: Antiperiodic (AP) conditions couple the two endpoints through
$x(0)=-x(-T)$, where $x=(y,y')^\T$.
Let $U_V$ propagate the initial data of $H_Vy=0$ so that $x(0)=U_Vx(-T)$.
The boundary condition becomes $(I+U_V)x(-T)=0$, giving the two-dimensional
determinant $\det(I+U_V)$. For $V=-\omega^2$, $U_V$ has eigenvalues
$e^{\pm i\omega T}$, while $U_0=\left(\begin{smallmatrix}1&T\\0&1\end{smallmatrix}\right)$. Thus
\[
 \frac{\det_{\rm AP}H_V}{\det_{\rm AP}H_0}
 =\frac{\det(I+U_V)}{\det(I+U_0)}
 =\frac{(1+e^{i\omega T})(1+e^{-i\omega T})}{4}
 =\cos^2(\omega T/2).
\]
Kirsten and McKane derive the determinant ratio for general linear boundary
conditions defining a self-adjoint Sturm--Liouville problem~\cite{KKirstenFunctionalAoP2003,SMKirstenMcKane04}.

\subsubsection{Specifying the boundary conditions}
\label{SMSec:edgeFermionBC}

Now we go back to our first order differential operator, which acts on a two-component vector. The missing ingredient to apply the ODE argument is to specify the boundary conditions. We will then construct an initial-value problem starting from $\mathsf{t}=-T$, and then evaluate the boundary conditions involving $\mathsf{t}=0$ and take the ratios. To make that more transparent, it is useful to restore the fermion operators and consider
\begin{equation}
    \det D_{k,\theta} = \int \mathcal{D}(\bar\chi,\chi) \exp\left(i \int d\mathsf{t}\bar\chi D_{k,\theta}\chi\right)\,.
\end{equation}

\emph{Boundary condition at $\mathsf{t}=-T$:} Since we are interested in the stationary state, at $\mathsf{t}=-T$ the edge mode is heated to effectively infinite temperature, with occupation number $1/2$.
Its density matrix is therefore $\rho_*=I/2$ in the empty and occupied basis.
Let $(\chi_+,\bar\chi_+)$ and $(\chi_-,\bar\chi_-)$ be the Grassmann fields on the forward and backward branches, respectively.
We use the coherent-state representation of the fermionic trace~\cite{AKamenev2009} and place its minus sign at $\mathsf t=-T$.
At this endpoint the coherent-state matrix element, together with the integration weights on the two branches, gives
\[
 e^{-\bar\chi_+\chi_+-\bar\chi_-\chi_-}
 \langle-\bar\chi_+|\rho_*|\chi_-\rangle
 =\tfrac12 e^{-\bar\chi_+\chi_+-\bar\chi_+\chi_- -\bar\chi_-\chi_-}.
\]
The coefficients of $\bar\chi_+$ and $\chi_-$ in this exponent give the initial boundary equations for $\chi$ and $\bar\chi$, respectively,
\[
 \chi_+(-T)+\chi_-(-T)=0,\qquad
 \bar\chi_+(-T)+\bar\chi_-(-T)=0.
\]
Thus $(1,-1)^\T$ spans the allowed initial data for the two-component ODE in the contour basis of Eq.~(\ref{SMeq:twoRowBranch}).

\emph{Boundary condition at $\mathsf{t}=0$:}
For the state $\rho_\xi$ conditioned on record $\xi$ and its reduction $\rho_{A_1,\xi}$ to $A_1=\{y=0,1\}$,
\[
 \operatorname{Tr}_{A_1}(\rho_{A_1,\xi}^{\,N})
 =\operatorname{Tr}\!\left(\rho_\xi^{\otimes N}\hat{\mathcal T}_{A_1}\right),
\]
where the twist $\hat{\mathcal T}_{A_1}$ cycles the $N$ copies on $A_1$ and acts as the identity elsewhere.

In the strong-monitoring limit, we can simplify the trace by Zeno decoupling the $y=0$ row. This is because for every quantum trajectory $\xi$, the density matrix factorizes to $\rho_\xi=\rho_{0|\xi}\otimes \rho_\text{rest|$\xi$}$, and $\rho_{0|\xi}$ is collapsed to a pure state. Purity implies $\operatorname{Tr}_0(\rho_{0|\xi}^{\,N})=1$. In channel $\ell$, the twist operator therefore acts on row $y=1$ by $z_\ell^{\hat N_1}$ with $z_\ell$ from Eq.~(\ref{eq:Zkdet}). We subtract the half-filled charge $L_x$ from $\hat{N}_1$ since $\prod_\ell z_\ell^{-L_x}=1$, giving
\[
 z_\ell^{\hat N_1-L_x}=z_\ell^{-L_x}\prod_k z_\ell^{\hat N_{1,k}},\qquad
 \hat N_{1,k}=\sum_{a=1}^2c^\dagger_{k,1,a}c_{k,1,a}.
\]
The factor $z_\ell^{-L_x}$ gives $\log z_\ell=-i\alpha_\ell$ in the action per site in Eq.~(\ref{SMeq:twoRowFiniteNAction}).

For $Z_k>0$, let $|\mathrm{GS}_{\mathrm{bulk},k}\rangle$ be the ground state of the bulk continuum at momentum $k$.
Taking the continuum matrix element of the row-one twist leaves an operator on the edge mode,
\begin{equation}
 \hat W(k,z_\ell)=\langle\mathrm{GS}_{\mathrm{bulk},k}|z_\ell^{\hat N_{1,k}}|\mathrm{GS}_{\mathrm{bulk},k}\rangle
 = w_{\emptyset}(k,z_\ell)|0\rangle\langle0|+w_{\mathrm{occ}}(k,z_\ell)|1\rangle\langle1|.
\end{equation}
Number conservation makes $\hat W(k,z_\ell)$ diagonal. With the edge mode empty, the correlation matrix on row $1$ is $b(k)=C_{\mathrm{bulk}}(k)$, with orbital matrix elements
\[
 b_{ab}(k)=\sum_{\lambda\,\in\,\mathrm{continuum}:\,E_{\lambda k}<0}
 \langle 1,a|\lambda k\rangle\langle\lambda k|1,b\rangle ,
\]
where $|\lambda k\rangle$ is a bulk eigenstate of energy $E_{\lambda k}$ for the semi-infinite strip starting at $y=1$, and $|1,a\rangle$ labels orbital $a=1,2$ on that row.
Filling the edge mode adds $Z_kP_+$ to $b(k)$, with row-one weight $Z_k=1-(r-\cos k)^2$ for $|r-\cos k|<1$ and orbital projector $P_+=(I_2+\sigma_x)/2$.
For a Slater determinant, each eigenvalue $\nu$ of the row-one correlation matrix contributes $1-\nu+z_\ell\nu$ to the counting weight in channel $\ell$. Multiplying the two factors gives
\begin{align}
 w_{\emptyset}(k,z_\ell)
 &=\langle 0,\mathrm{GS}_{\mathrm{bulk},k}|z_\ell^{\hat N_{1,k}}|0,\mathrm{GS}_{\mathrm{bulk},k}\rangle
 =\det\nolimits_2\!\left[I_2+(z_\ell-1)b(k)\right],
 \label{SMeq:twoRowEmptyWeight}\\
 w_{\mathrm{occ}}(k,z_\ell)
 &=\langle 1,\mathrm{GS}_{\mathrm{bulk},k}|z_\ell^{\hat N_{1,k}}|1,\mathrm{GS}_{\mathrm{bulk},k}\rangle
 =\det\nolimits_2\!\left[I_2+(z_\ell-1)\bigl(b(k)+Z_kP_+\bigr)\right].
 \label{SMeq:twoRowOccupiedWeight}
\end{align}
With the trace minus sign already at $-T$, the forward ket and backward bra at $\mathsf t=0$ are joined by
$\langle\bar\chi_-|\hat W|\chi_+\rangle=w_{\emptyset}+w_{\mathrm{occ}}\bar\chi_-\chi_+$.
Including the backward coherent-state integration weight gives
\[
 e^{-\bar\chi_-\chi_-}\langle\bar\chi_-|\hat W|\chi_+\rangle
 =w_{\emptyset}+\bar\chi_-\bigl(w_{\mathrm{occ}}\chi_+-w_{\emptyset}\chi_-\bigr).
\]
The coefficient of $\bar\chi_-$ gives the condition on $\chi$. Reading the coefficient of $\chi_+$
with the forward integration weight $e^{-\bar\chi_+\chi_+}$ gives the condition on $\bar\chi$.
Together these are
\[
 w_{\emptyset}\chi_-(0)=w_{\mathrm{occ}}\chi_+(0),\qquad
 w_{\emptyset}\bar\chi_+(0)=w_{\mathrm{occ}}\bar\chi_-(0).
\]
For shooting, we evaluate $w_{\mathrm{occ}}\chi_+(0)-w_{\emptyset}\chi_-(0)$ on the propagated column.
The coherent-state overlap fixes the overall normalization since multiplying both weights by $c$ multiplies the counting trace by $c$.
For the ordinary trace, $z_\ell=1$ and both weights equal one.

\emph{Summary:}
For fixed $k$ with $Z_k>0$ and phase history $\theta=\theta_\ell$, integrate Eq.~(\ref{SMeq:twoRowBranch}) from $\mathsf t=-T$ to $0$ for the contour components $u_\theta=(u_{\theta,+},u_{\theta,-})^\T$,
\[
 u_\theta(-T)=\binom{1}{-1},\qquad
 \partial_{\mathsf t}u_\theta(\mathsf t)
 =-Z_k\begin{pmatrix}0&e^{i\theta(\mathsf t)}\\ e^{-i\theta(\mathsf t)}&0\end{pmatrix}u_\theta(\mathsf t).
\]
Evaluating the final boundary condition on $u_{\theta_\ell}(0)$ and dividing by its ordinary-trace value at $\theta=0$, $z=1$ gives the determinant ratio in Eq.~(\ref{eq:Zkdet}),
\begin{equation}
 \label{SMeq:contourEndpointRatio}
 \mathcal Z_k[\theta_\ell;\alpha_\ell]
 =\frac{w_{\mathrm{occ}}(k,z_\ell)u_{\theta_\ell,+}(0)-w_{\emptyset}(k,z_\ell)u_{\theta_\ell,-}(0)}
        {u_{0,+}(0)-u_{0,-}(0)} .
\end{equation}
The reference solution $u_0(0)=e^{Z_kT}(1,-1)^\T$ gives the denominator $2e^{Z_kT}$.

\subsubsection{Mapping to Lindbladian equation}
\label{SMSec:lindbladianMapping}

We provide an alternative computation of the determinant, which maps it to a Lindbladian equation.

Reinstate Grassmann fermions $\chi=(\chi_+,\chi_-)^\T$, with independent barred fields, using this operator as their action kernel:
\begin{align}
	\mathcal Z_k[\theta;\boldsymbol w]
	&=
	\int_{\mathrm{BC}}
	\mathcal D(\bar\chi,\chi)
	\,
	e^{iS_k},
\nonumber\\
	S_k[\bar\chi,\chi;\theta]
	&=
	\int_{-T}^0
	d\mathsf{t}
	\,
	\bar\chi D_{k,\theta}\chi
	+
	iZ_kT.
\label{SMeq:twoRowFermionIntegral}
\end{align}
The subscript BC denotes the initial state and final insertion, specified below after deriving the evolution equation.
The Gaussian integration is over the fermions for a fixed history $\theta(\mathsf{t})$.

The Keldysh contour implements the Trotter decomposition of density-matrix evolution, with the forward and backward fields representing its two operator sides.
To identify the corresponding Markovian evolution, we reorganize the action into its free kinetic term and jump contributions using the fermionic Lindblad--Keldysh construction \cite{SMThompsonKamenev23}.
For a contour branch $s=\pm$, introduce the Grassmann symbols
\[
	\begin{aligned}
		J_{\mathrm{out},s}
		&=
		\sqrt{Z_k}\,\chi_s,
		&\bar J_{\mathrm{out},s}
		&=
		\sqrt{Z_k}\,\bar\chi_s,
		\\
		J_{\mathrm{in},s}
		&=
		\sqrt{Z_k}\,\bar\chi_s,
		&\bar J_{\mathrm{in},s}
		&=
		\sqrt{Z_k}\,\chi_s.
	\end{aligned}
\]
They describe loss and gain, respectively, each with rate $Z_k$ in slow time.
The barred symbols represent adjoint jump operators.
Their same-branch products must be normal ordered before taking Grassmann symbols:
\[
	[J_{\mathrm{out}}^\dagger J_{\mathrm{out}}]_{\mathrm{N},s}
	=
	Z_k\bar\chi_s\chi_s,
\qquad
	[J_{\mathrm{in}}^\dagger J_{\mathrm{in}}]_{\mathrm{N},s}
	=
	Z_k(1-\bar\chi_s\chi_s).
\]
The constant in the gain term follows from $cc^\dagger=1-c^\dagger c$.
Ordering backward-branch fields first in the cross-contour products, Eq.~(\ref{SMeq:twoRowFermionIntegral}) becomes
\begin{align}
	S_k
	&=
	\int_{-T}^0
	d\mathsf{t}
	\,
	\left[
		\bar\chi_+i\partial_{\mathsf{t}}\chi_+
		-
		\bar\chi_-i\partial_{\mathsf{t}}\chi_-
		-
		i\mathscr D_{k,\theta}
	\right],
\nonumber\\
	\mathscr D_{k,\theta}
	&=
	e^{-i\theta}\bar J_{\mathrm{out},-}J_{\mathrm{out},+}
	+
	e^{i\theta}\bar J_{\mathrm{in},-}J_{\mathrm{in},+}
	-
	\frac12
	\sum_{\substack{\eta=\mathrm{out},\mathrm{in}\\s=\pm}}
	[J_\eta^\dagger J_\eta]_{\mathrm{N},s}
\nonumber\\
	&=
	Z_k
	\left[
		e^{-i\theta}\bar\chi_-\chi_+
		-
		e^{i\theta}\bar\chi_+\chi_-
		-
		1
	\right].
\label{SMeq:twoRowJumpAction}
\end{align}
The relative sign of the cross-contour bilinears follows from $\chi_-\bar\chi_+=-\bar\chi_+\chi_-$.
The occupation-dependent same-branch terms cancel between equal-rate loss and gain; their remaining constant $-Z_k$ gives the term $iZ_kT$ in the action.
Thus the no-jump contribution is retained.
The factors $e^{\mp i\theta}$ multiply only the recycling terms linking the contours.

Replacing these Grassmann symbols by the single-mode operators
$J_{\mathrm{out}}=\sqrt{Z_k}c$ and $J_{\mathrm{in}}=\sqrt{Z_k}c^\dagger$ gives
\begin{align}
	\partial_{\mathsf{t}}\rho_\theta
	=
	Z_ke^{-i\theta}c\rho_\theta c^\dagger
	+
	Z_ke^{i\theta}c^\dagger\rho_\theta c
	-
	Z_k\rho_\theta,
\qquad
	c=|0\rangle\langle1|.
\label{SMeq:twoRowLindblad}
\end{align}
Here $\rho_\theta$ is an auxiliary counting operator, with momentum index $k$ suppressed.
At $\theta=0$, Eq.~(\ref{SMeq:twoRowLindblad}) is an ordinary Lindblad equation with stationary state $I/2$; the coherence decays at rate $Z_k$, and the occupation imbalance at rate $2Z_k$.
For nonzero $\theta$, the generator is tilted and $\rho_\theta$ need not be positive or have unit trace.
It is not the physical reduced density matrix whose entropy is sought.

The diagonal occupation sector is invariant under this evolution.
Writing $\rho_\theta=p_{k,0}|0\rangle\langle0|+p_{k,1}|1\rangle\langle1|$, we obtain the two-state transfer equation
\begin{align}
	\dot p_k
	=
	L_{k,\theta}p_k,
\qquad
	L_{k,\theta}
	=
	Z_k
	\begin{pmatrix}
		-1 & e^{-i\theta} \\
		e^{i\theta} & -1
	\end{pmatrix}.
\label{SMeq:twoRowTransfer}
\end{align}
Dots denote derivatives with respect to $\mathsf{t}$.
The two entries are diagonal occupation components, not Keldysh branches or spatial layers.

We now specify the boundary data.
The half-filled initial state is
\[
	\rho_\theta(-T)
	=
	\rho_*
	=
	\frac{I}{2},
\qquad
	p_k(-T)
	=
	p_*
	\equiv
	\frac12\binom11.
\]
It has $F=1-2\langle c^\dagger c\rangle=0$, consistent with the reference pole Green's function, and justifies restriction to the diagonal sector.
At the final time insert the counting operator
$\hat W=\operatorname{diag}(w_{\emptyset},w_{\mathrm{occ}})$, whose weights refer to the empty and occupied states of this single mode.
The replica angle and spatial cut determine these weights through Eq.~(\ref{SMeq:twoRowWeights}).
This is a final observable insertion, not a prescribed final density matrix.
For $\boldsymbol w=(w_{\emptyset},w_{\mathrm{occ}})^\T$, the determinant is
\[
	\mathcal Z_k[\theta;\boldsymbol w]
	=
	\operatorname{tr}[\hat W\rho_\theta(0)]
	=
	\boldsymbol w^\T\mathcal T\exp\!\left[
		\int_{-T}^0
		L_{k,\theta(\mathsf{t})}
		d\mathsf{t}
	\right]p_*,
\]
with later intervals multiplying on the left.
These initial and final contractions specify BC in Eq.~(\ref{SMeq:twoRowFermionIntegral}).
For $\theta=0$ and $\hat W=I$, $\mathcal Z_k=1$.
For general sources one must retain the weighted trace rather than normalize $\rho_\theta$ during propagation.
This transfer evaluates the determinant for each trial phase history; the saddle equation for $\theta$ follows by varying the resulting nonlocal action.

As a check, for $\hat W=I$ and a small phase supported away from the endpoints, the second cumulant gives
\begin{align}
	[-\log\mathcal Z_k]^{(2)}
	=
	\frac12
	\int\frac{d\nu}{2\pi}
	\frac{Z_k\nu^2}{\nu^2+4Z_k^2}
	|\theta(\nu)|^2,
\qquad
	\int_k
	\frac{Z_k\nu^2}{\nu^2+4Z_k^2}
	=
	\left.\gamma\omega^2\lambda_{00}(\omega)\right|_{\omega=\nu/\gamma}.
\label{SMeq:twoRowBubbleCheck}
\end{align}
This reproduces the pole bubble of Sec.~\ref{sec:NLsMbubble}, including the factor two in its relaxation rate.
The full transfer also retains all higher connected cumulants.

The slow-mode evolution must be supplemented by the counting insertion for the physical two-row subsystem. We first determine its row-one weights from the stationary single-particle correlation matrix and then treat the monitored row $y=0$.
Use the ground-state boundary density matrix $C_A(k)$ of Eq.~(\ref{eq:CAunmon}) of the main text at the translated boundary $y=1$, and denote its continuum contribution by
\begin{align}
	b(k)
	\equiv
	C_{\mathrm{bulk}}(k)
	=
	C_A(k)
	-
	\Theta(-\sin k)Z_kP_+.
\label{SMeq:twoRowContinuum}
\end{align}
This is the restriction of the occupied continuum to the two row-one orbitals, including their off-diagonal coherence.
Accordingly, $b(k)+\frac12Z_kP_+$ is the mean boundary density matrix already given in Eq.~(\ref{eq:CAmon}) of the main text, now at the displaced boundary.
At bound-state occupation $n=0,1$, denote the row-one correlation matrix by $C_{k,n}=b(k)+nZ_kP_+$ and the corresponding normalized, number-conserving Gaussian reduced density operator by $\rho_{k,n}$.
Introduce the dimensionless number-counting variable $z=e^{-i\alpha}$, where the endpoint phase $\alpha$ takes the physical replica values $\alpha_\ell$ defined in Eq.~(\ref{SMeq:replicaAngles}).
For the particle-number operator $\hat N_{1,k}$ of the two row-one orbitals, the Gaussian mode-trace identity \cite{SMKlich03,Peschel2003} gives
\[
	\operatorname{Tr}_{\mathrm{Fock}}\!\left[
		\rho_{k,n}z^{\hat N_{1,k}}
	\right]
	=
	\prod_{j=1}^{2}
	\left[
		1-\nu_{k,n,j}+z\nu_{k,n,j}
	\right]
	=
	\det\nolimits_2\!\left[
		I+(z-1)C_{k,n}
	\right],
\]
where $\nu_{k,n,j}$ are the eigenvalues of $C_{k,n}$.
Each factor is the trace over the empty and occupied states of one eigenmode of $C_{k,n}$.
The trace is over the four-dimensional Fock space of the two row-one orbitals, while the determinant acts on their single-particle space.
Each replica channel $\ell$ uses both edge occupations $n=0,1$ with the same counting factor $z_\ell$.
The terminal weights $w_{\emptyset}$ and $w_{\mathrm{occ}}$ are these traces for $n=0$ and $n=1$, respectively:
\begin{align}
	w_{\emptyset}(k,z)
	&=
	\det\nolimits_2\!\left[I+(z-1)b(k)\right],
\nonumber\\
	w_{\mathrm{occ}}(k,z)
	&=
	\det\nolimits_2\!\left[
		I
		+
		(z-1)\left(b(k)+Z_kP_+\right)
	\right].
\label{SMeq:twoRowWeights}
\end{align}
For $Z_k>0$, fix a trial history $\theta(\mathsf{t})$ and let $p_{k,n}(0)$ be the final weight of edge occupation $n$, obtained from Eq.~(\ref{SMeq:twoRowTransfer}).
These weights are the two diagonal entries of the auxiliary operator $\rho_\theta(0)$ and can be complex.
We keep the continuum in the same cold state for every history, so the conditional row-one operator depends on the history only through its final occupation $n$.
Summing over that occupation gives the unnormalized operator on row one,
\[
	\widetilde{\rho}_{1,k}[\theta]
	=
	p_{k,0}(0)\,\rho_{k,0}+p_{k,1}(0)\,\rho_{k,1}.
\]
Taking the final trace with the replica twist $z^{\hat N_{1,k}}$ gives
\begin{align*}
	\mathcal Z_k[\theta;\alpha]
	&=\operatorname{Tr}_{\mathrm{row}\,1}\!\left[z^{\hat N_{1,k}}\widetilde{\rho}_{1,k}[\theta]\right]\\
	&=p_{k,0}(0)\,w_{\emptyset}(k,z)+p_{k,1}(0)\,w_{\mathrm{occ}}(k,z)
	=\operatorname{tr}_{\mathrm{edge}}\!\left[\hat W\rho_\theta(0)\right].
\end{align*}
The first trace runs over the four Fock states of the two row-one orbitals. Evaluating it for each final occupation gives the diagonal entries of $\hat W=\operatorname{diag}(w_{\emptyset},w_{\mathrm{occ}})$, leaving only the trace over the empty and occupied edge states.
At $z=1$, both weights equal one and $\hat W=I$.
Including the momenta for which the bound state is absent, we obtain
\begin{align}
	\mathcal Z_k[\theta;\alpha]
	=
	\begin{cases}
		\boldsymbol w(k,z)^\T\mathcal T\exp\!\left[
			\int_{-T}^0
			L_{k,\theta(\mathsf{t})}
			d\mathsf{t}
		\right]p_*, & Z_k>0,\\[4pt]
		\det\nolimits_2[I+(z-1)b(k)], & Z_k=0,
	\end{cases}
\qquad
	\boldsymbol w=(w_{\emptyset},w_{\mathrm{occ}})^\T.
\label{SMeq:twoRowDeterminant}
\end{align}
The continuum in this endpoint factor supplies ordinary boundary entanglement even when there is no bound state.
It is distinct from the continuum contribution to the dynamical mass.

\emph{Equivalence with the ODE approach:} For $Z_k>0$, the contour solution $u_\theta$ in Eq.~(\ref{SMeq:contourEndpointRatio}) gives the empty and occupied components of $\rho_\theta$ through
\[
 \binom{p_{k,0}(\mathsf t)}{p_{k,1}(\mathsf t)}
 =\frac{e^{-Z_k(\mathsf t+T)}}{2}
 \binom{-u_{\theta,-}(\mathsf t)}{u_{\theta,+}(\mathsf t)} .
\]
Thus $u_\theta(-T)=(1,-1)^\T$ gives $p_k(-T)=(1,1)^\T/2$. Differentiating with the contour ODE gives Eq.~(\ref{SMeq:twoRowTransfer}), with the diagonal term $-Z_k p_k$ supplied by the exponential.
At $\mathsf t=0$ the Lindblad trace is exactly the endpoint ratio in Eq.~(\ref{SMeq:contourEndpointRatio}),
\[
 \operatorname{tr}[\hat W\rho_\theta(0)]
 = w_{\emptyset}p_{k,0}(0)+w_{\mathrm{occ}}p_{k,1}(0)
 =\frac{w_{\mathrm{occ}}u_{\theta,+}(0)-w_{\emptyset}u_{\theta,-}(0)}{2e^{Z_kT}} .
\]

\subsection{Boundary condition for the phase field $\theta(\mathsf{t})$}

The boundary condition for the variational problem over $\theta(\mathsf{t})$ is the following:

In the far past $\mathsf{t}=-T$, we use the standard condition of $\theta(\mathsf{t}=-T)=0$, which corresponds to the fact that the steady state is symmetric under replica permutation.

At the final time we vary the endpoint of the slow profile freely in Eq.~(\ref{SMeq:twoRowFiniteNAction}). The microscopic field reaches $\theta(0)=\alpha$ as required by Eq.~(\ref{SMeq:localTwistedBoundary}). To connect the two, we allow a boundary layer of duration $a$ in physical time $t$, or $\Delta\mathsf t=a/\gamma$ in slow time. We show below that $1/\gamma\ll a\ll\gamma$, equivalently $1/\gamma^2\ll\Delta\mathsf t\ll1$, suffices.

We argue that with the condition $a\ll\gamma$, the action becomes insensitive to the boundary value $\theta(\mathsf{t}=0)$. This is because the action is not penalized for a non-smooth configuration. Consider a solution $\theta(\mathsf{t})$, which optimizes the action and has $\theta(0)=\beta$. Now we consider an alternative function $\tilde{\theta}(\mathsf{t})$, which is constructed by
\begin{equation}
    \begin{cases}
        \tilde{\theta}(\mathsf{t}) = \theta(\mathsf{t})\,,\quad -T\leq \mathsf{t}\leq -\Delta\mathsf{t}\,, \\
        \tilde{\theta}(\mathsf{t})=\alpha+\dfrac{\mathsf{t}}{\Delta\mathsf{t}}\bigl[\alpha-\theta(-\Delta\mathsf{t})\bigr]\,,\quad -\Delta\mathsf{t}\leq \mathsf{t}\leq 0 \,,
    \end{cases}
\end{equation} i.e. only the last interval of $\Delta \mathsf{t}$ is modified to match with the imposed boundary condition. The difference of action cost between $\theta$ and $\tilde{\theta}$ is
\[
\mathcal E_r[\tilde\theta;\alpha]-\mathcal E_r[\theta;\alpha]=\mu_r\int_{-\Delta\mathsf t}^{0}d\mathsf t\,(\cos\theta-\cos\tilde\theta)-\int_k\log\frac{\mathcal Z_k[\tilde\theta;\alpha]}{\mathcal Z_k[\theta;\alpha]}=O(a/\gamma),
\]
where the first term is the mass contribution, bounded by $2\mu_r\Delta\mathsf t=O(a/\gamma)$, and the second is the edge log-determinant contribution, also $O(a/\gamma)$ since the contour generator above Eq.~(\ref{SMeq:contourEndpointRatio}) changes only over $\Delta\mathsf t$ and the normalized final contraction stays uniformly away from zero on the regular branch. Therefore, the action difference is negligible when $a\ll \gamma$, making $\theta(0)$ effectively free.

The lower bound $a\gg1/\gamma$ comes from the monitored row $y=0$. In Eq.~(\ref{eq:S1}) of the main text, eliminating row zero factors the full fermion determinant into $\det(L_0+\hat Q)$ and the determinant retained in Eq.~(\ref{eq:S2}).
The second determinant gives the slow action above. For this action to remain valid in the boundary layer, the cost of turning the monitored row from $\beta$ to $\alpha$ must be negligible. We show below that, for a fixed angle difference, this cost is $O(1/(\gamma a))$, so $a\gg1/\gamma$ suffices.

For one monitored orbital, let the phase turn linearly from $\beta$ to $\alpha$ in physical time $a$, with $v=(\alpha-\beta)/a$.
Writing the contour components as $u_\pm=e^{\pm i\widetilde\theta/2}w_\pm$ reduces the row-zero equation from Eq.~(\ref{eq:S1}) to
\[
 \partial_t w=Kw,\qquad
 K=\begin{pmatrix}-iv/2&-\gamma\\-\gamma&iv/2\end{pmatrix},
 \qquad K^2=\kappa^2 I,\quad \kappa^2=\gamma^2-v^2/4.
\]
The slowly varying incoming field selects the growing solution $g=(1,-1)^\T/\sqrt{2}$ to leading order.
Since the turn ends at the prescribed angle $\alpha$, the final trace projects onto the same $g$ in this frame.
Dividing by the trace $e^{\gamma a}$ of an orbital held at $\alpha$ throughout, and using $g^\dagger K g=\gamma$, gives the excess action per orbital
\[
 \Delta F_0
 =-\log\!\left[e^{-\gamma a}g^\dagger e^{aK}g\right]
 =-\log\!\left[e^{-\gamma a}\left(\cosh(\kappa a)+\frac{\gamma}{\kappa}\sinh(\kappa a)\right)\right]
 =\frac{(\alpha-\beta)^2}{8\gamma a}+O\!\left((\gamma a)^{-2}\right).
\]
The expansion holds for fixed $\alpha-\beta$ and $\gamma a\gg1$.
Choosing $a$ fixed makes both this cost and the $O(a/\gamma)$ change in the slow action vanish.
The slow profile can therefore approach any regular endpoint $\beta$ and reach the microscopic angle $\alpha$ within a layer of slow-time width $a/\gamma$.

\subsection{Finite-angle saddle and entropy continuation}
\label{SMSec:twoRowFunctional}

At fixed $\alpha$, let $\theta_{\spp}$ denote the stationary profile on the branch connected to the identity. Its contribution to the replica sum in Eq.~(\ref{SMeq:twoRowFiniteNAction}) is
\begin{equation}
  \epsilon_r(\alpha)=\mathcal E_r[\theta_{\spp};\alpha].
  \label{SMeq:twoRowPhysicalAction}
\end{equation}
Particle-hole pairing after momentum integration allows the branch connected to the identity to be chosen even in $\alpha$.
Continuing the source and field with $\alpha=iu$ (so $z=e^u$) and $\theta=i\psi$ gives
\begin{align}
	F_r(u)
	\equiv
	-\epsilon_r(iu)
	=
	\lim_{T\to\infty}\min_{\psi}
	\left\{
		\mu_r
		\int_{-T}^0
		d\mathsf{t}
		\,
		[\cosh\psi(\mathsf{t})-1]
		+
		\int_k\log\mathcal Z_k[\psi;u]
		-
		u
	\right\},
\label{SMeq:twoRowMinimum}
\end{align}
where $\mathcal Z_k[\psi;u]$ denotes Eq.~(\ref{SMeq:twoRowDeterminant}) with $e^{\pm i\theta}\to e^{\mp\psi}$ and $z=e^u$.
For $Z_k>0$, substituting $\theta=i\psi$ in the contour ODE for Eq.~(\ref{SMeq:contourEndpointRatio}) gives
\[
 \partial_{\mathsf t}u_{i\psi}(\mathsf t)
 =-Z_k\begin{pmatrix}
  0 & e^{-\psi(\mathsf t)} \\
  e^{\psi(\mathsf t)} & 0
 \end{pmatrix}u_{i\psi}(\mathsf t),
 \qquad u_{i\psi}(-T)=\binom{1}{-1}.
\]
Evaluating Eq.~(\ref{SMeq:contourEndpointRatio}) with this solution and $z=e^u$ gives $\mathcal Z_k[\psi;u]$.
In the Lindblad representation, the continued generator is
\[
	L_{k,\psi}
	\equiv
	L_{k,\theta=i\psi}
	=
	Z_k
	\begin{pmatrix}
		-1 & e^\psi \\
		e^{-\psi} & -1
	\end{pmatrix}.
\]
The profile approaches zero in the distant past and has no prescribed terminal value.
The sign follows by evaluating $-\mathcal E_r[i\psi;iu]$ at its stationary profile; for each replica eigenvalue, $X=e^{i\theta}=e^{-\psi}$ and $X^{-1}=e^\psi$ is the analytic continuation of $X^\dagger$.
For $u\geq0$, the terminal weights are positive and the transfer is a positive expectation of exponentials linear in $\psi$.
Its logarithm is convex; the positive mass makes the continued variational problem strictly convex.

\begin{figure}[t!]
	\centering
	\includegraphics[width=0.82\linewidth]{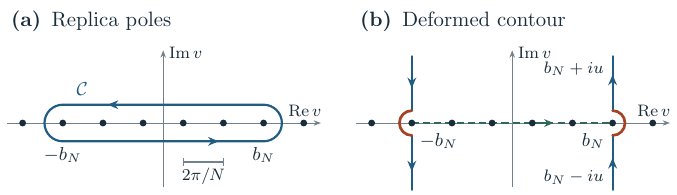}
	\caption{Contour evaluation of the replica sum in Eq.~(\ref{SMeq:twoRowReplicaSum}).
	(a) The dots mark poles of $K_N$ in the complex $v$ plane. The contour encloses the $N$ replica angles ($N=6$ shown).
	(b) The outward semicircles give the first term of Eq.~(\ref{SMeq:twoRowAbelPlana}), the dashed real interval gives the second, and the two vertical paths give the third.}
	\label{Fig--replica-contour}
\end{figure}

For completeness, the Born and entanglement replicas are distinguished as follows \cite{Guo24,Poboiko24}:
\begin{align}
	\mathcal Q_N
	=
	\lim_{R\to1}
	\frac{
		\int d\mu(\xi)\,p_\xi^R\operatorname{tr}\rho_{A_1,\xi}^{\,N}
	}{
		\int d\mu(\xi)\,p_\xi^R
	},
\qquad
	\frac{\mathbb E_{\mathrm B}S_{A_1}}{L_x}
	=
	-\left.\frac{1}{L_x}\partial_N\log\mathcal Q_N\right|_{N=1}.
\label{SMeq:twoRowReplicaDefinition}
\end{align}
Here $p_\xi$ is the Born weight of record $\xi$ and $\rho_{A_1,\xi}$ is normalized.
At the retained diagonal replica saddle the untwisted spectators cancel, and
\begin{align}
	-\frac{1}{L_x}\log\mathcal Q_N
	\simeq
	\mathcal S_r(N)
	=
	\sum_{\ell=1}^{N}\epsilon_r(\alpha_\ell).
\label{SMeq:twoRowReplicaSum}
\end{align}
The phase decomposition is a property of this saddle, not a factorization of the physical trajectory average.
For integer $N>1$, the angles in Eq.~(\ref{SMeq:replicaAngles}) are $-b_N+2\pi j/N$, with $b_N=\pi(1-N^{-1})$ and $j=\ell-1$ running from $0$ to $N-1$.
As in a Matsubara sum, the cotangent kernel $K_N$ below has unit residue at each replica angle. Integrating counterclockwise on the contour $\mathcal C$ in Fig.~\ref{Fig--replica-contour} (a) gives
\[
	\mathcal S_r(N)=\oint_{\mathcal C}\frac{dv}{2\pi i}\,\epsilon_r(v)K_N(v),
	\qquad K_N(v)=\frac{N}{2}\cot\!\left[\frac{N}{2}(v+b_N)\right].
\]
To deform $\mathcal C$ as in Fig.~\ref{Fig--replica-contour} (b), first subtract the limiting values $\mp iN/2$ of $K_N$ in the upper and lower half-planes.
Their difference gives $(N/2\pi)\int_{-b_N}^{b_N}\epsilon_r(v)\,dv$ along the dashed interval.
The subtracted kernel decays exponentially with $|\operatorname{Im}v|$, so the horizontal edges can be sent to infinity under the growth assumption on $\epsilon_r$.
Follow the left vertical downward and the right vertical upward, passing around each endpoint pole on an outward semicircle.
Each arc contributes half a residue, giving $\epsilon_r(b_N)$ in total by evenness.
On either vertical the subtracted kernel at height $\pm u$ is $\mp iN/(e^{Nu}-1)$ for $u>0$. Pairing the two vertical integrals then gives
\begin{align}
	\mathcal S_r(N)
	=
	\epsilon_r(b_N)
	+
	\frac{N}{\pi}\int_0^{b_N}\epsilon_r(v)\,dv
	+
	\frac{iN}{\pi}\int_0^\infty du\,
	\frac{
		\epsilon_r(b_N-iu)-\epsilon_r(b_N+iu)
	}{
		e^{Nu}-1
	}.
\label{SMeq:twoRowAbelPlana}
\end{align}

We now continue the right-hand side in $N$. At $N=1$, $b_1=0$ and $b'_1=\pi$.
The first two terms have zero derivative since $\epsilon_r(0)=\epsilon'_r(0)=0$.
In the last term the numerator vanishes at $N=1$ by evenness, so only its derivative through $b_N$ contributes. Using Eq.~(\ref{SMeq:twoRowMinimum}), we have
\[
	\left.\partial_N\big[\epsilon_r(b_N-iu)-\epsilon_r(b_N+iu)\big]\right|_{N=1}
	=-2\pi\epsilon'_r(iu),
	\qquad F'_r(u)=-i\epsilon'_r(iu).
\]
Inserting this in Eq.~(\ref{SMeq:twoRowAbelPlana}) and integrating by parts gives
\begin{align}
	s_{\mathrm{SP}}(r)
	=
	\mathcal S'_r(1)
	=
	2\int_0^\infty
	\frac{F'_r(u)}{e^u-1}\,du
	=
	2\int_0^\infty du\,
	\frac{e^u}{(e^u-1)^2}F_r(u).
\label{SMeq:twoRowEntropy}
\end{align}
The boundary term $F_r(u)/(e^u-1)$ vanishes at the origin since $F_r(u)=O(u^2)$, and at infinity under the growth assumption used in the contour deformation.
The continuation assumes an even analytic stationary branch with sufficient growth control to differentiate under the integral.
Convexity on the real $\psi$ contour establishes the numerical minimum but does not by itself establish that complex-angle assumption.
At finite $N$, $-\log\mathcal Q_N/(N-1)$ is a moment-based R\'enyi entropy; its limit as $N\to1$ targets the mean von Neumann entropy.

\subsection{Saddle equation and numerical implementation}
\label{SMSec:twoRowNumerics}

We use the Lindblad form of the continued ODE to evaluate $\mathcal Z_k[\psi;u]$ numerically.
For each $u$, we propagate a forward vector and an adjoint vector for a trial shared profile:
\begin{align}
	\dot p_k
	=
	L_{k,\psi}p_k,
\quad
	p_k(-T)=p_*,
\qquad
	\dot\ell_k
	=
	-L_{k,\psi}^{\T}\ell_k,
\quad
	\ell_k(0)=\boldsymbol w(k,e^u).
\label{SMeq:twoRowAdjoint}
\end{align}
Their contraction $\ell_k^\T p_k=\mathcal Z_k$ is time independent.
Varying the transfer gives the nonlocal wall equation
\begin{align}
	0
	=
	\mu_r\sinh\psi(\mathsf{t})
	+
	\int_{Z_k>0}\frac{dk}{2\pi}\,Z_k
	\frac{
		e^\psi\ell_{k,0}p_{k,1}
		-
		e^{-\psi}\ell_{k,1}p_{k,0}
	}{
		\ell_k^\T p_k
	}.
\label{SMeq:twoRowWallEquation}
\end{align}
The earlier and later parts of the history enter through $p_k$ and $\ell_k$, respectively.
The counting source fixes the adjoint endpoint, rather than fixing $\psi(0)$.

We discretize the profile as constant on intervals of length $\Delta_j$.
Each interval is propagated exactly:
\begin{align}
	P_{k,j}
	=
	e^{\Delta_jL_{k,\psi_j}}
	=
	\frac12
	\begin{pmatrix}
		1+a_{k,j} & (1-a_{k,j})e^{\psi_j}
		\\
		(1-a_{k,j})e^{-\psi_j} & 1+a_{k,j}
	\end{pmatrix},
\qquad
	a_{k,j}=e^{-2Z_k\Delta_j}.
\label{SMeq:twoRowStep}
\end{align}
Forward multiplication and backward adjoint multiplication evaluate the action and its exact discrete gradient.
For example, with $p_{k,j}$ just before interval $j$ and $\ell_{k,j+1}$ just after it,
\begin{align}
	\frac{\partial}{\partial\psi_j}\bigl[-\mathcal E_r[i\psi;iu]\bigr]
	=
	\mu_r\Delta_j\sinh\psi_j
	+
	\int_{Z_k>0}\frac{dk}{2\pi}
	\frac{
		\ell_{k,j+1}^\T(\partial_{\psi_j}P_{k,j})p_{k,j}
	}{
		\mathcal Z_k
	},
\qquad
	\partial_{\psi_j}P_{k,j}
	=
	\frac{1-a_{k,j}}{2}
	\begin{pmatrix}
		0 & e^{\psi_j}
		\\
		-e^{-\psi_j} & 0
	\end{pmatrix}.
\label{SMeq:twoRowDiscreteGradient}
\end{align}
Vectors are rescaled during propagation and their logarithmic normalization factors accumulated to avoid overflow.
We minimize in variables $v_j=\sqrt{\Delta_j}\psi_j$ using L-BFGS-B \cite{SMByrd95}, with the preceding counting-field solution as a starting point.
The implementation uses $v_j\geq0$ for $u\geq0$; the positive-source saddle is nonnegative, and unconstrained minimization supplies a check.
The settings are a scaled-gradient tolerance $2\times10^{-9}$, relative function tolerance $2\times10^{-14}$, at most 700 iterations, 40 line-search steps, and 25 stored correction pairs.

The row-one correlation matrix $b(k)$ for the occupied continuum can be obtained from Eq.~(\ref{SMeq:twoRowContinuum}) without a finite transverse strip.
For a practical real quadrature in the $(+,-)$ orbital basis, define
\begin{align}
	\Lambda_k(\vartheta)
	&=
	1+m_k^2-2m_k\cos\vartheta,
\qquad
	E_k(\vartheta)
	=
	\sqrt{\sin^2k+\Lambda_k(\vartheta)},
\nonumber\\
	I_k
	&=
	\int_0^\pi
	\frac{d\vartheta}{\pi}
	\frac{\sin^2\vartheta}{E_k(\vartheta)},
\qquad
	J_k
	=
	\int_0^\pi
	\frac{d\vartheta}{\pi}
	\frac{
		\sin^2\vartheta[E_k(\vartheta)-\sin k]
	}{
		E_k(\vartheta)\Lambda_k(\vartheta)
	}.
\label{SMeq:twoRowContinuumQuadrature}
\end{align}
The occupied-continuum spectral integral then gives
\begin{align}
	b(k)
	=
	\begin{pmatrix}
		m_k^2J_k & -m_kI_k
		\\
		-m_kI_k & \frac12+\sin k\,I_k
	\end{pmatrix}.
\label{SMeq:twoRowContinuumMatrix}
\end{align}
The sign of $m_k$ fixes the off-diagonal coherence.
The expressions also retain the finite compact-dimer contribution at $m_k=0$, where $b_{--}=[1+\sin k/\sqrt{1+\sin^2k}]/2$.

The scan uses 500 time cells with edges $x=-\mathsf{t}=0$ followed by 500 geometrically spaced points from $10^{-6}$ to $800$.
Propagation runs from the oldest cell toward $x=0$.
Momentum integration uses 100 Gauss--Legendre nodes per interval, splitting $0\leq k\leq\pi$ at $q^*=\arccos(r-1)$ and, for $r<1$, at $\arccos r$; negative momenta are included by reflection.
The $\vartheta$ integral in Eq.~(\ref{SMeq:twoRowContinuumQuadrature}) uses 700 nodes.
We solve at $u=0,0.25,\ldots,24$ and apply composite Simpson quadrature to Eq.~(\ref{SMeq:twoRowEntropy}).
The removable $u=0$ limit of its integrand is estimated as $2F_r(u_0)/u_0^2$ with $u_0=0.002$.

Several checks constrain the numerical solution.
At $u=0$, $F_r(0)=0$ and the minimum is $\psi=0$.
At zero profile, rank-one dependence on the occupation gives
\begin{align}
	\mathcal Z_k[0;u]
	=
	\frac{w_{\emptyset}+w_{\mathrm{occ}}}{2}
	=
	\det\nolimits_2\!\left[
		I
		+
		(e^u-1)\left(
			b(k)+\frac12Z_kP_+
		\right)
	\right].
\label{SMeq:twoRowCovarianceCheck}
\end{align}
Thus the zero-profile trial reproduces the entropy obtained from the mean correlation matrix in Eq.~(\ref{eq:CAmon}) of the main text and bounds the minimized saddle from above.
The bounds $0\leq F_r(u)\leq F_{\mathrm{cov}}(u)\leq u$ give an omitted entropy tail above $u=U$ no larger than
\begin{align}
	2\left[
		\frac{U}{e^U-1}
		-
		\log(1-e^{-U})
	\right],
\label{SMeq:twoRowTail}
\end{align}
which is $1.89\times10^{-9}$ at $U=24$.
Refining to 600 time cells out to $1600$, momentum order 144, transverse order 900, and counting-field spacing $0.125$ gives
\begin{align}
	\begin{array}{c|ccc}
		r & 1.0 & 1.5 & 1.9
		\\ \hline
		s_{\mathrm{SP}} & 0.62160423 & 0.41258533 & 0.23038568
		\\
		|s_{\mathrm{SP}}-s_{\mathrm{SP}}^{\mathrm{standard}}|
		& 5.1\times10^{-7} & 6.4\times10^{-8} & 6.1\times10^{-10}
	\end{array}.
\label{SMeq:twoRowBenchmarks}
\end{align}
The analytic gradient and the quadratic kernel in Eq.~(\ref{SMeq:twoRowBubbleCheck}) can be checked independently by finite differences.
These convergence errors concern the stated saddle and do not estimate omitted spatial or replica fluctuations.

\subsection{Connection to the curve in the main text}
\label{SMSec:twoRowPlottedCurve}

The ``Quenched'' curve in Fig.~\ref{fig:entropyresults} (g) uses the infinite-circumference saddle just described, evaluated at $r=0,0.1,\ldots,1.9$.
Its plotted ordinate is
\begin{align}
	s_{\mathrm{SP}}^{\infty}(r)
	-
	\frac{S_{0,\mathrm{GS}}^{L_x=32}(r)}{32}.
\label{SMeq:twoRowPlottedOrdinate}
\end{align}
The subtracted clean row-zero entropy is exactly the finite-$L_x$ reference used for the simulation data; it is not replaced by an infinite-circumference reference.
For $r\geq2$, the bound sector is absent and the zero-profile solution returns the clean displaced-boundary entropy.
The endpoint at $r=0$ is a formal critical extension of the calculation.

The resulting plateau follows because $\gamma$ drops out of the slow-time functional.
It concerns stationary relaxation before the strong-rate limit, rather than freezing at fixed physical time.
The projection is understood by first taking $\gamma\to\infty$ at fixed slow time and away from the edge--bulk attachment momenta, then removing the momentum regulator; it does not assert a uniform fixed-$\gamma$ infrared expansion.
The other assumptions are a cold incoming continuum and a common-orbital, spatially uniform replica saddle with fixed eigenvectors.
The transfer is exact for each specified profile within that projected problem; the subsequent replica saddle and its analytic continuation remain approximations to the microscopic Born-averaged entropy.

\section{Numerical methods and analysis}
\label{SMSec:numericalDetails}

We simulate individual measurement trajectories of the finite Chern-insulator
strip and compute the entanglement between a boundary region and its
complement. Both the quadratic Hamiltonian and the conditioned occupation
measurements preserve the number-conserving Gaussian form of the state.
This allows us to evolve the occupied single-particle orbitals and evaluate
the entropy from a small boundary correlation matrix.

\subsection{Algorithmic design}
\label{SMSec:numAlgorithm}

\paragraph{Discrete-time evolution of the correlation matrix.}
For an individual trajectory, the single-particle correlation matrix is
$C_{ij}(t)=\langle c_j^\dagger c_i\rangle_t$, with $i,j$ labeling the
physical strip orbitals. We divide time into intervals $\Delta t$ and
write $C_n=C(t_n)$, where $t_n=n\Delta t$ denotes the time immediately
after the $n$th measurement sweep. Starting from $C_n$, we first evolve
with the clean single-particle Hamiltonian $h$ for one interval,
\begin{equation}
 C_{n+1}^{(0)}=U C_n U^\dagger,
 \qquad U=e^{-ih\Delta t},
 \label{SMeq:numCorrelationUnitary}
\end{equation}
using $\hbar=1$. We then measure both $\sigma_x$ modes at every site of
the boundary row $y=0$,
\begin{equation}
 c_{x,\pm}=\frac{c_{x,0,1}\pm c_{x,0,2}}{\sqrt{2}},
 \label{SMeq:numMeasuredModes}
\end{equation}
where the last index labels the two orbitals. Explicitly, the ordered
single-particle modes are
\[
 |0,+\rangle,\ |0,-\rangle,\ |1,+\rangle,\ |1,-\rangle,\ \ldots,\
 |L_x-1,+\rangle,\ |L_x-1,-\rangle.
\]
We label them by $\ell=1,\ldots,2L_x$, with
\[
 \begin{aligned}
 |m_{2x+1}\rangle&=|x,+\rangle
   =\frac{|x,0,1\rangle+|x,0,2\rangle}{\sqrt{2}},\\
 |m_{2x+2}\rangle&=|x,-\rangle
   =\frac{|x,0,1\rangle-|x,0,2\rangle}{\sqrt{2}},
 \end{aligned}
 \qquad x=0,\ldots,L_x-1.
\]
Here $|x,y,a\rangle$ denotes physical orbital $a$ at cell $(x,y)$.
For each measured mode, set $P_\ell=|m_\ell\rangle\langle m_\ell|$.
The matrix $C_{n+1}^{(\ell)}$ denotes the state after the first $\ell$
measurements of this sweep.

The occupation probability for measurement $\ell$ is evaluated in the
state conditioned on all preceding outcomes,
\begin{equation}
 p_\ell=\langle m_\ell|C_{n+1}^{(\ell-1)}|m_\ell\rangle.
 \label{SMeq:numConditionalOccupation}
\end{equation}
For $\kappa=\Gamma_m\Delta t>0$, we draw the scaled readout
\begin{equation}
 \eta_\ell=\kappa\zeta_\ell+\sqrt{\kappa}\,\xi_\ell,
 \qquad
 \Pr(\zeta_\ell=+1)=p_\ell,
 \quad \Pr(\zeta_\ell=-1)=1-p_\ell,
 \quad \xi_\ell\sim\mathcal N(0,1).
 \label{SMeq:numReadout}
\end{equation}
Each measurement uses a fresh Gaussian draw. Conditional on
$\zeta_\ell=\pm1$, the readout $\upsilon_\ell=\eta_\ell/\kappa$ is
Gaussian with mean $\pm1$ and variance $\kappa^{-1}$. The associated
single-particle filter is
\begin{equation}
 M_\ell=e^{\eta_\ell P_\ell}
       =I+(e^{\eta_\ell}-1)P_\ell,
 \label{SMeq:numPhysicalFilter}
\end{equation}
and the normalized conditioned correlation matrix is
\begin{equation}
 C_{n+1}^{(\ell)}=
 M_\ell C_{n+1}^{(\ell-1)}
 \left[I+({M_\ell}^\dagger M_\ell-I)C_{n+1}^{(\ell-1)}\right]^{-1}
 {M_\ell}^\dagger.
 \label{SMeq:numCorrelationMeasurement}
\end{equation}
For fixed readouts, the $2L_x$ measurement updates within a sweep commute.
After all $2L_x$ outcomes, we set $C_{n+1}=C_{n+1}^{(2L_x)}$ and repeat
the unitary-then-measurement sequence. At $\Gamma_m=0$, the measurement
sweep is omitted. The sequential sampling generates the Born distribution
of records, so independently generated trajectories receive equal weight
in ensemble averages.

The inverse in Eq.~\eqref{SMeq:numCorrelationMeasurement} can be evaluated
as a rank-one update. For measurement $\ell$, write $C$, $P$, and $p$ for the premeasurement matrix, the measured projector, and its occupation, and set $\eta=\eta_\ell$. Writing $\alpha=e^{2\eta}-1$ gives
${M_\ell}^\dagger M_\ell-I=\alpha P$. Since $PCP=pP$, the inverse is
\begin{equation}
 (I+\alpha PC)^{-1}=I-\frac{\alpha}{1+\alpha p}PC.
\end{equation}
Substituting this expression into
Eq.~\eqref{SMeq:numCorrelationMeasurement} yields
\begin{equation}
 C'=M_\ell\left(C-\frac{\alpha}{1+\alpha p}CPC\right){M_\ell}^\dagger.
 \label{SMeq:numCorrelationRankOne}
\end{equation}
Thus each outcome requires a rank-one correction and rescaling along the
measured mode. These equations specify the discretized stochastic
evolution. The occupied-orbital implementation described next produces
the same correlation matrix while avoiding storage and evolution of the
full matrix $C$.

\paragraph{State representation and initialization.}
For a strip with two orbitals per unit cell, the single-particle Hilbert space
has dimension $N=2L_xL_y$. Starting from a half-filled Slater determinant,
the unitary and conditioned measurement updates preserve a pure Gaussian
state with $M=N/2$ particles. Its correlation matrix is therefore a
rank-$M$ projector: $C^2=C$, with eigenvalues equal to zero or one.
The discrete updates preserve this property in exact arithmetic, but
accumulated roundoff can cause a directly evolved $C$ to deviate from a
projector. Restoring its spectrum by diagonalizing the full $N\times N$
matrix is computationally expensive. We instead represent the occupied
subspace by the columns of an $N\times M$ matrix $Q$ satisfying
\begin{equation}
 Q^\dagger Q=I_M,
 \qquad C=QQ^\dagger.
 \label{SMeq:numOrbitals}
\end{equation}
This construction gives $C^2=Q(Q^\dagger Q)Q^\dagger=C$ and
$\operatorname{Tr}C=M$. Maintaining the projector constraint thus reduces
to maintaining the orthonormality of $Q$, which we restore periodically
by a thin QR factorization. This avoids repeated diagonalization of $C$;
the full correlation matrix need not be formed during evolution.

We construct the initial orbitals by diagonalizing the clean strip
Hamiltonian in the momentum sectors $k_x=2\pi n/L_x$, with
$n=0,\ldots,L_x-1$. Each sector is a $2L_y\times2L_y$ matrix. For $0<r<2$,
the two states at the half-filling boundary in the $k_x=0$ sector form the
designated edge pair. We diagonalize the position operator $y$ within their
two-dimensional span and occupy the combination with the smaller mean
position. The opposite-edge combination is left empty, and all other
occupied orbitals retain their clean half-filled occupations. For $r=0$
and $r\geq2$, we use ordinary energy-ordered half filling. If an exactly
degenerate Fermi subspace is partially occupied, its occupied directions
are selected in order of increasing projected position $y$.

The position-selected edge state can be a superposition of two levels with
a finite-width energy splitting. In that case the initial Slater determinant
is not an exact energy eigenstate. The clean entropy used as a reference
below is the entropy of this prepared state at $t=0$.

\paragraph{Unitary evolution in the interaction picture.}
The correlation-matrix propagation in
Eq.~\eqref{SMeq:numCorrelationUnitary} is implemented by
$Q\mapsto e^{-ih\Delta t}Q$. To implement this evolution efficiently,
write $h=W\varepsilon W^\dagger$, where $W$ combines
the Fourier transform along $x$ with the eigenvectors of the strip momentum
blocks, and $\varepsilon$ is diagonal. We store the interaction-picture
frame $\widetilde Q(t)$ defined by
\begin{equation}
 Q(t)=W e^{-i\varepsilon t}\widetilde Q(t).
 \label{SMeq:numInteractionFrame}
\end{equation}
In this energy basis, the same $2L_x$ boundary modes are
$|\widetilde m_\ell\rangle=W^\dagger|m_\ell\rangle$, explicitly
\[
 \begin{aligned}
 |\widetilde m_{2x+1}\rangle
   &=\frac{W^\dagger|x,0,1\rangle+W^\dagger|x,0,2\rangle}{\sqrt{2}},\\
 |\widetilde m_{2x+2}\rangle
   &=\frac{W^\dagger|x,0,1\rangle-W^\dagger|x,0,2\rangle}{\sqrt{2}},
 \end{aligned}
 \qquad x=0,\ldots,L_x-1.
\]
Between measurements $\widetilde Q$ is constant. At the end of step
$n+1$, multiplication of these energy-basis modes by
$e^{i\varepsilon t_{n+1}}$ gives the interaction-picture modes
\begin{equation}
 v_\ell(t_{n+1})=e^{i\varepsilon t_{n+1}}W^\dagger |m_\ell\rangle.
 \label{SMeq:numMovingModes}
\end{equation}
Evaluating these modes at the end of the step implements the stated
unitary-then-measurement order. Clean propagation therefore requires only
spectral phase factors during the trajectory. Physical orbitals are
reconstructed on the rows needed for observations, using
Eq.~\eqref{SMeq:numInteractionFrame}.

\paragraph{Conditioned updates of occupied orbitals.}
Let $\widetilde Q^{(\ell)}$ denote the occupied frame after the first
$\ell$ measurements of the sweep. The overlap of the interaction-picture
mode $v_\ell$ with the occupied orbitals before measurement $\ell$ is
$a_\ell=(\widetilde Q^{(\ell-1)})^\dagger v_\ell$. Its squared norm
$p_\ell=a_\ell^\dagger a_\ell$ is the conditional occupation in
Eq.~\eqref{SMeq:numConditionalOccupation}. We sample $\eta_\ell$ from
Eq.~\eqref{SMeq:numReadout} and update the frame as
\begin{equation}
 M_\ell=I+(e^{\eta_\ell}-1)v_\ell v_\ell^\dagger,
 \qquad A_\ell=M_\ell\widetilde Q^{(\ell-1)},
 \qquad \widetilde Q^{(\ell)}=A_\ell(A_\ell^\dagger A_\ell)^{-1/2}.
 \label{SMeq:numNormalizedFilter}
\end{equation}
Right multiplication by $(A_\ell^\dagger A_\ell)^{-1/2}$ orthonormalizes
$A_\ell$ while preserving its column space. The Gram matrix is
\begin{equation}
 A_\ell^\dagger A_\ell=I_M+(e^{2\eta_\ell}-1)a_\ell a_\ell^\dagger.
 \label{SMeq:numFilterGram}
\end{equation}
For $p_\ell>0$, it has eigenvalue $d_\ell=1+(e^{2\eta_\ell}-1)p_\ell$
along $a_\ell$ and unit eigenvalues in the orthogonal directions.
Its inverse square root is therefore
\[
 (A_\ell^\dagger A_\ell)^{-1/2}
 =I_M+\frac{d_\ell^{-1/2}-1}{p_\ell}\,a_\ell a_\ell^\dagger.
\]
Multiplying on the left by
$A_\ell=\widetilde Q^{(\ell-1)}+(e^{\eta_\ell}-1)v_\ell a_\ell^\dagger$
gives the explicit
normalized orbital update
\begin{equation}
 \widetilde Q^{(\ell)}
 =\widetilde Q^{(\ell-1)}+
 \left[
   \frac{d_\ell^{-1/2}-1}{p_\ell}\,\widetilde Q^{(\ell-1)}a_\ell
   +\frac{e^{\eta_\ell}-1}{\sqrt{d_\ell}}\,v_\ell
 \right]a_\ell^\dagger.
 \label{SMeq:numExplicitOrbitalUpdate}
\end{equation}
For $p_\ell=0$, one has $a_\ell=0$ and
$\widetilde Q^{(\ell)}=\widetilde Q^{(\ell-1)}$.
Thus a single measurement requires only a matrix-vector product and an
outer-product correction, without a full matrix inverse square root.
The updated projector is
$\widetilde Q^{(\ell)}(\widetilde Q^{(\ell)})^\dagger
=A_\ell(A_\ell^\dagger A_\ell)^{-1}A_\ell^\dagger$.
Using Eq.~\eqref{SMeq:numFilterGram} to evaluate this inverse gives the
rank-one rule in Eq.~\eqref{SMeq:numCorrelationRankOne}, expressed in
the interaction picture. The orbital and correlation-matrix updates
therefore describe the same conditioned pure state.

\paragraph{Compression of a boundary measurement sweep.}
Applying Eq.~\eqref{SMeq:numExplicitOrbitalUpdate} directly to each of the
$2L_x$ measured modes would repeatedly update the full $N\times M$
orbital frame. Here $M=L_xL_y$, whereas the number of measured modes is
only $2L_x$. We exploit this difference by identifying the occupied-orbital
combinations that overlap the measured modes. Only these combinations
need to be evolved during the measurement sweep; the others remain
unchanged.

At a fixed measurement time, collect the interaction-picture modes of
Eq.~\eqref{SMeq:numMovingModes} into the $N\times2L_x$ matrix
$V=(v_1,\ldots,v_{2L_x})$. For readout $\eta_\ell$, the corresponding
boundary filter is
\[
 M_\ell=I+(e^{\eta_\ell}-1)v_\ell v_\ell^\dagger.
\]
This is the single-particle measurement filter of
Eq.~\eqref{SMeq:numPhysicalFilter}, expressed in the interaction picture:
it multiplies the component along $v_\ell$ by $e^{\eta_\ell}$ and leaves
orthogonal components unchanged. The normalized orbital update associated
with this filter is Eq.~\eqref{SMeq:numExplicitOrbitalUpdate}.

Writing $\widetilde Q=\widetilde Q^{(0)}$ for the frame at the start
of the sweep, we identify the affected occupied combinations by a thin QR
factorization of the overlap matrix,
\begin{equation}
 \widetilde Q^\dagger V=ZR,
 \qquad Z^\dagger Z=I_K,
 \qquad U_0=\widetilde QZ.
 \label{SMeq:numCompression}
\end{equation}
Here $Z$ is $M\times K$, with $K=\min(M,2L_x)$, and $U_0$ is an
$N\times K$ orthonormal frame. The projector $ZZ^\dagger$ acts in the
space of occupied-orbital coefficients. Its complement selects
combinations with zero overlap with every measured mode, since
\[
 V^\dagger\widetilde Q(I-ZZ^\dagger)
 =R^\dagger Z^\dagger(I-ZZ^\dagger)=0,
\]
where the last equality uses $Z^\dagger Z=I_K$. Consequently every
$M_\ell$ leaves $\widetilde Q(I-ZZ^\dagger)$ unchanged. This complement
is also orthogonal to $U_0$ and to every $v_\ell$, so it remains
orthogonal to the updated compressed frame. Normalization can therefore
be performed entirely within that frame.

Let $U_\ell$ denote the $N\times K$ compressed frame after the first
$\ell$ measurements, with $U_0=\widetilde QZ$. For
$\ell=1,\ldots,2L_x$, compute the overlap with the next measured mode,
its occupation, and the normalization factor for the readout $\eta_\ell$:
\[
 b_\ell=U_{\ell-1}^\dagger v_\ell,
 \qquad p_\ell=b_\ell^\dagger b_\ell,
 \qquad d_\ell=1+(e^{2\eta_\ell}-1)p_\ell.
\]
Here $b_\ell$ is the $K$-component overlap in the compressed frame.
For $p_\ell>0$, the explicit update is
\[
 U_\ell=U_{\ell-1}+
 \left[
  \frac{d_\ell^{-1/2}-1}{p_\ell}\,U_{\ell-1}b_\ell
  +\frac{e^{\eta_\ell}-1}{\sqrt{d_\ell}}\,v_\ell
 \right]b_\ell^\dagger.
\]
If $p_\ell=0$, set $U_\ell=U_{\ell-1}$. After the last measurement the
compressed frame is $U_{2L_x}$. Restoring the unchanged complement gives
\begin{equation}
 \widetilde Q^{(2L_x)}
 =U_{2L_x}Z^\dagger+\widetilde Q(I-ZZ^\dagger)
 =\widetilde Q+(U_{2L_x}-U_0)Z^\dagger.
 \label{SMeq:numCompressedUpdate}
\end{equation}
In the implementation, readouts are first sampled by sequentially updating
the $2L_x\times2L_x$ boundary correlation matrix
$V^\dagger\widetilde Q\widetilde Q^\dagger V
=(\widetilde Q^\dagger V)^\dagger(\widetilde Q^\dagger V)$, using the
conditioned correlation-matrix rule above. These same readouts are then
applied to the compressed frame. The compression preserves the conditional
probabilities and the resulting state: its purpose is to replace repeated
sequential updates of an $N\times M$ frame by updates of an
$N\times K$ frame. The overlap, projection, and reconstruction involving
the full frame are evaluated as matrix products once per sweep.
Within the compressed update, the parallel and perpendicular components
along $v_\ell$ are rescaled using $e^{-|\eta_\ell|}$ and normalized,
which evaluates the filter without large positive exponentials.

\paragraph{Stabilization and entropy evaluation.}
The unitary evolution and normalized measurement updates preserve
$\widetilde Q^\dagger\widetilde Q=I_M$ in exact arithmetic. Repeated
floating-point updates, however, accumulate roundoff errors in the norms
and mutual orthogonality of the columns. Once
$\widetilde Q^\dagger\widetilde Q\neq I_M$, the matrix
$\widetilde Q\widetilde Q^\dagger$ is no longer an exact projector.
We correct this drift at fixed physical-time intervals by the thin QR
factorization
\[
 \widetilde Q=Q_{\mathrm{QR}}R_{\mathrm{QR}},
 \qquad Q_{\mathrm{QR}}^\dagger Q_{\mathrm{QR}}=I_M,
\]
where $Q_{\mathrm{QR}}$ is $N\times M$ and $R_{\mathrm{QR}}$ is an
$M\times M$ upper-triangular matrix. We then discard $R_{\mathrm{QR}}$
and replace the evolving frame by
\[
 \widetilde Q\ \longleftarrow\ Q_{\mathrm{QR}}.
\]
For a full-column-rank frame, this replacement preserves the occupied
subspace while restoring orthonormal columns to numerical precision.
Consequently $Q_{\mathrm{QR}}Q_{\mathrm{QR}}^\dagger$ is again the
rank-$M$ projector onto that subspace, to the same precision. The
stabilization therefore maintains the pure-state constraint and particle
number without diagonalizing the full correlation matrix. A final QR is
also performed at the last integration step.

To evaluate the entropy of the region
$A_{y_c}=\{(x,y):0\leq y\leq y_c\}$, including both orbitals and all $x$,
we reconstruct the restricted physical frame $Q_A$ and form
$C_A=Q_AQ_A^\dagger$. If its eigenvalues are $\lambda_\alpha$, the
trajectory entropy is
\begin{equation}
 S_{A_{y_c}}=-\sum_\alpha\left[
 \lambda_\alpha\ln\lambda_\alpha+
 (1-\lambda_\alpha)\ln(1-\lambda_\alpha)\right],
 \qquad 0\ln0=0.
 \label{SMeq:numEntropy}
\end{equation}
All logarithms are natural. The cut $y_c=0$ contains row 0, while
$y_c=1$ contains the union of rows 0 and 1. In particular, the latter
entropy includes correlations between the two rows and is evaluated from
their joint correlation matrix.

\subsection{Simulation parameters}
\label{SMSec:numParameters}

We use periodic boundary conditions along $x$ and open boundaries along
$y$, with monitoring restricted to $y=0$. The far boundary is a physical
open boundary; there is no absorbing layer. We set $\hbar=1$ and use the
hopping amplitude $t_0$ to define dimensionless time
$\bar t=t t_0$ and measurement rate $\bar\Gamma_m=\Gamma_m/t_0$.
The main-text numerical figure uses $L_x=32$ and
$r=0,0.1,\ldots,5$, with 20 trajectories at every positive-rate point.
The evolution uses complex double precision, time step
$\Delta t=0.005t_0^{-1}$, observation interval $0.5t_0^{-1}$, and QR
interval $1t_0^{-1}$ (200 integration steps).

\begin{table}[htbp]
 \centering
 \caption{Strip depth and evolution time for the main-text numerical
 results. Each final averaging window contains 64 observations separated
 by $0.5t_0^{-1}$. The interval endpoints are included.}
 \label{SMtab:numSchedule}
 \begin{tabular}{lccc}
  \toprule
  Parameter subset & $L_y$ & $Tt_0$ & Averaging window in $\bar t$ \\
  \midrule
  $r\leq2$, $\bar\Gamma_m=0.025,\,0.05$ & 180 & 320 & $[288.5,320]$ \\
  All other displayed points & 80 & 150 & $[118.5,150]$ \\
  \bottomrule
 \end{tabular}
\end{table}

The positive rates displayed for every $r$ are
\begin{align}
 \bar\Gamma_m\in\{&0.025,\,0.05,\,0.1,\,0.1125,\,0.125,\,0.1375,
                  \,0.15,\,0.175,\,0.2,\nonumber\\
                 &0.4,\,0.8,\,1.6,\,3.2,\,6.4,\,12.8,\,25.6,
                  \,32,\,40,\,64,\,89.6,\,96\}.
 \label{SMeq:numRateGrid}
\end{align}
For $r\leq2$, the scan also includes $\bar\Gamma_m=51.2,76.8,102.4$.
There are therefore 24 positive rates for $r\leq2$ and 21 for $r>2$.
The representative time traces use $r=1$ and
$\bar\Gamma_m=0.05$ and $64$.

\subsection{Finite-depth checks}
\label{SMSec:numFiniteDepth}

A finite strip approximates the semi-infinite geometry only before
excitations emitted from the monitored boundary can return from the far
edge. We examine this return directly by comparing row-0 entropy histories
at several strip depths. The comparison uses $L_x=32$,
$\bar\Gamma_m=0.025$, $r=0.3,1,1.9,2.5,3$, and
$L_y=60,90,120,150,180$. At each point two trajectories are evolved to
$\bar t=400$, with observations separated by $0.5$ in $\bar t$.

For each depth, let $\overline S_0^{(L_y)}(\bar t)$ denote the instantaneous
mean of the two trajectory entropies, without division by $L_x$. We define
the deviation between adjacent depths as
\begin{equation}
 d_{L_y}(\bar t)=\left|
 \overline S_0^{(L_y)}(\bar t)-
 \overline S_0^{(L_y+30)}(\bar t)\right|.
 \label{SMeq:numHeightDifference}
\end{equation}
The onset time is the first saved time at which $d_{L_y}>0.05$ nats and
remains above this threshold for at least five units of $\bar t$. With the
chosen observation cadence, this requires 11 consecutive samples including
both endpoints. The threshold refers to the total row entropy, rather than
the entropy per boundary site.

\begin{figure}[p]
 \centering
 \includegraphics[width=\linewidth]{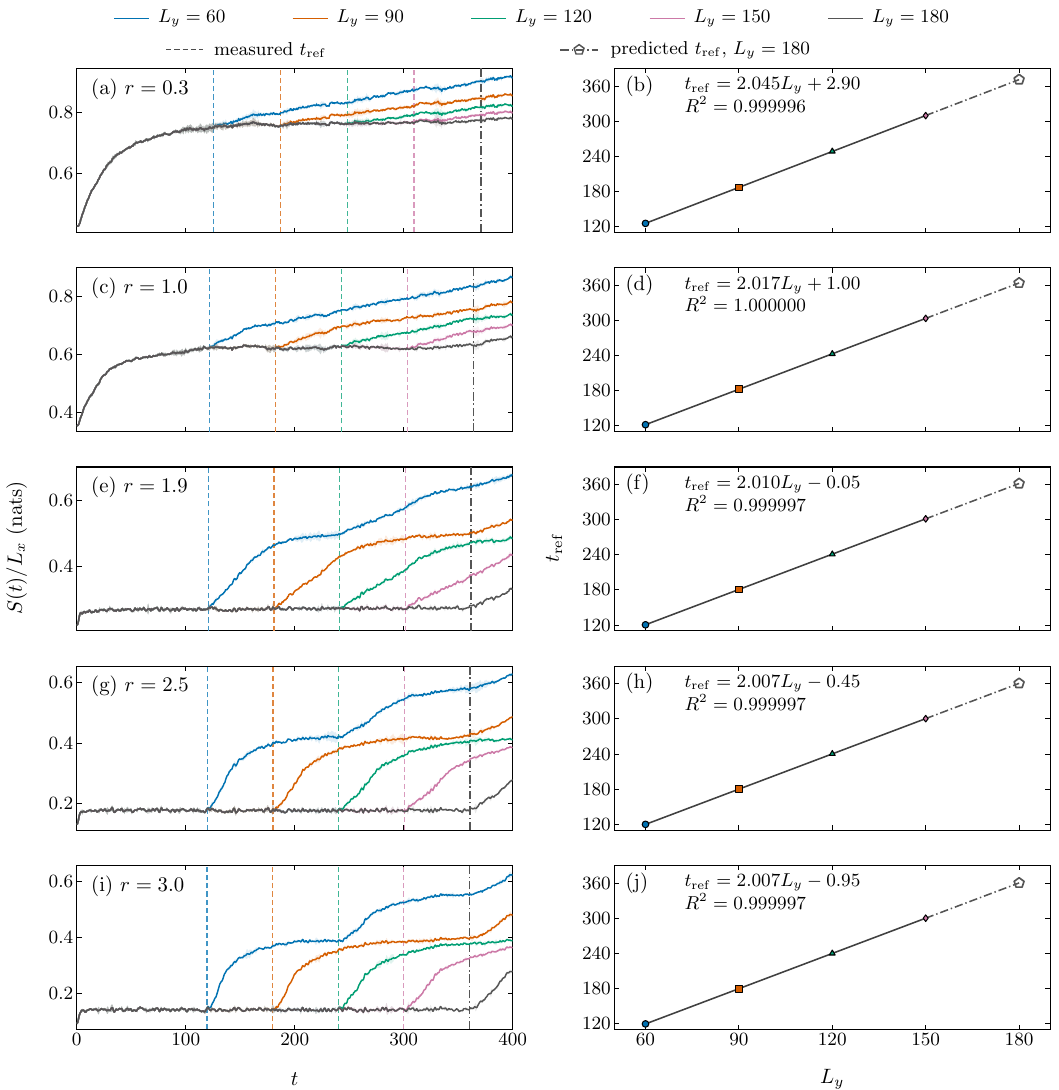}
 \caption{Finite-depth effects at $L_x=32$ and $\bar\Gamma_m=0.025$.
 Rows show $r=0.3,1,1.9,2.5,3$.
 Left: instantaneous mean row-0 entropy per boundary site for the five
 depths in the legend; shading denotes one sample standard deviation
 across two trajectories, using the $N-1$ denominator.
 All entropy curves are solid and unsmoothed.
 Colored dashed vertical lines mark the measured onset times defined in
 the text. Right: measured onset times at $L_y=60,90,120,150$ and
 unweighted linear fits with free intercept; fitted equations and $R^2$
 are displayed. Hollow pentagons show the extrapolated $L_y=180$ onsets,
 excluded from the fits. Gray dash-dot lines mark these predictions on
 the left and the extrapolated fit segments on the right.
 The plot labels $t$, $t_{\mathrm{ref}}$, and $S(t)$ denote $\bar t$,
 $\bar t_{\mathrm{onset}}$, and $\overline S_0(\bar t)$, respectively.}
 \label{SMfig:numReflection}
\end{figure}

Figure~\ref{SMfig:numReflection} shows the entropy histories and the
extracted onset times. For each $r$, an unweighted, free-intercept linear
fit to the four measured onset times
at $L_y=60,90,120,150$ gives
\begin{equation}
 \bar t_{\mathrm{onset}}=a+bL_y.
 \label{SMeq:numReflectionFit}
\end{equation}
The fitted coefficients are displayed in the right-hand panels.
The depth $L_y=180$ supplies the reference history for the $L_y=150$
comparison. Its own onset is extrapolated from the four-depth fit and is
not an additional measured point.

The nearly linear increase of the onset time with depth supports choosing
$L_y$ in proportion to the desired observation time. At the tested
topological-side values of $r$, the predicted $L_y=180$ onset lies beyond
the main weak-rate averaging window ending at $\bar t=320$.

\clearpage

\subsection{Data processing}
\label{SMSec:numProcessing}

\paragraph{Trajectory averages and late-time windows.}
The entropy is evaluated separately on each pure trajectory before
averaging. For trajectory $j$, let $S_{A_{y_c}}^{(j)}(t)$ be the entropy
from Eq.~\eqref{SMeq:numEntropy}. For the 20-trajectory data, the plotted
time-dependent mean is
\begin{equation}
 s_{y_c}(t)=\frac{1}{N_{\mathrm{tr}}L_x}
 \sum_{j=1}^{N_{\mathrm{tr}}}S_{A_{y_c}}^{(j)}(t),
 \qquad N_{\mathrm{tr}}=20.
 \label{SMeq:numTrajectoryMean}
\end{equation}
The bands on these time traces show one sample standard deviation of
$S_{A_{y_c}}^{(j)}(t)/L_x$ across trajectories. They describe trajectory
fluctuations, rather than the uncertainty of the mean.

For the rate scans, we first form a late-time mean for each trajectory,
\begin{equation}
 s_{y_c}^{(j)}=
 \frac{1}{64L_x}\sum_{\ell=0}^{63}
 S_{A_{y_c}}^{(j)}\!\left(T-\frac{0.5\ell}{t_0}\right),
 \qquad
 \widehat s_{y_c}=\frac{1}{N_{\mathrm{tr}}}
 \sum_{j=1}^{N_{\mathrm{tr}}}s_{y_c}^{(j)}.
 \label{SMeq:numWindowMean}
\end{equation}
The resulting $\widehat s_{y_c}$ are the finite-window estimates denoted
by $s_{y_c}$ in the stationary-value plots of the main text. The windows
are specified in Table~\ref{SMtab:numSchedule}. The 64 samples within a
trajectory are temporally correlated and are not treated as independent
trajectories. This procedure averages the nonlinear entropy itself,
rather than taking the entropy of an averaged correlation matrix.

\paragraph{Clean-reference subtraction.}
For each $r$, let $s_{0,\mathrm{GS}}=S_{A_0}(t=0)/L_x$ be the deterministic
clean row-0 reference used in the main-text figure. The excess entropies
are
\begin{equation}
 \Delta s_0=\widehat s_0-s_{0,\mathrm{GS}},
 \qquad
 \Delta s_1=\widehat s_1-s_{0,\mathrm{GS}}.
 \label{SMeq:numSubtraction}
\end{equation}
Both branches use this same row-0 reference: the strong-monitoring branch
measures the entropy of the two-row region, but subtracts the initial
one-row entropy. The reference uses the finite circumference $L_x=32$
and the initial-state convention specified above. The label ``GS'' denotes
this prepared clean-state reference, including the edge-occupation
prescription; it is not a separately evolved zero-rate trajectory.

\paragraph{Rate extrapolations.}
At each $r$, the weak- and strong-monitoring limits are estimated from free,
unweighted quadratic fits,
\begin{align}
 \widehat s_0(\bar\Gamma_m)&\simeq
 a_0+b_0\bar\Gamma_m+c_0\bar\Gamma_m^2,
 \label{SMeq:numWeakFit}\\
 \widehat s_1(\bar\Gamma_m)&\simeq
 a_\infty+\frac{b_\infty}{\bar\Gamma_m}
          +\frac{c_\infty}{\bar\Gamma_m^2}.
 \label{SMeq:numStrongFit}
\end{align}
\noindent The weak fit uses the nine rates
$\bar\Gamma_m\in\{0.025,0.05,0.1,0.1125,0.125,0.1375,0.15,0.175,0.2\}$.

\noindent For $r\leq2$, the strong fit uses
$\bar\Gamma_m\in\{12.8,25.6,32,40,51.2,64,76.8,89.6,96,102.4\}$.

\noindent For $r>2$, the strong fit uses
$\bar\Gamma_m\in\{12.8,25.6,32,40,64,89.6,96\}$.

All three coefficients are
free at each $r$, and the clean zero-rate point is not used as a fit
anchor. The extrapolated excess entropies are
$a_0-s_{0,\mathrm{GS}}$ and $a_\infty-s_{0,\mathrm{GS}}$.

\paragraph{Sampling uncertainties.}
We use 400 bootstrap resamples, each formed by drawing 20 whole
trajectories with replacement. The same trajectory indices are used
across rates, cuts, and $r$. For each resample, we recompute the entropy
averages and both quadratic fits. Error bars and bands on the rate scans
and extrapolated curves show the pointwise $2.5$th and $97.5$th percentiles
of the bootstrap estimates.

\clearpage
\subsection{$L_x$-dependence}
\label{SMSec:numCircumference}

\begin{figure}[p]
 \centering
 \includegraphics[width=0.97\linewidth]{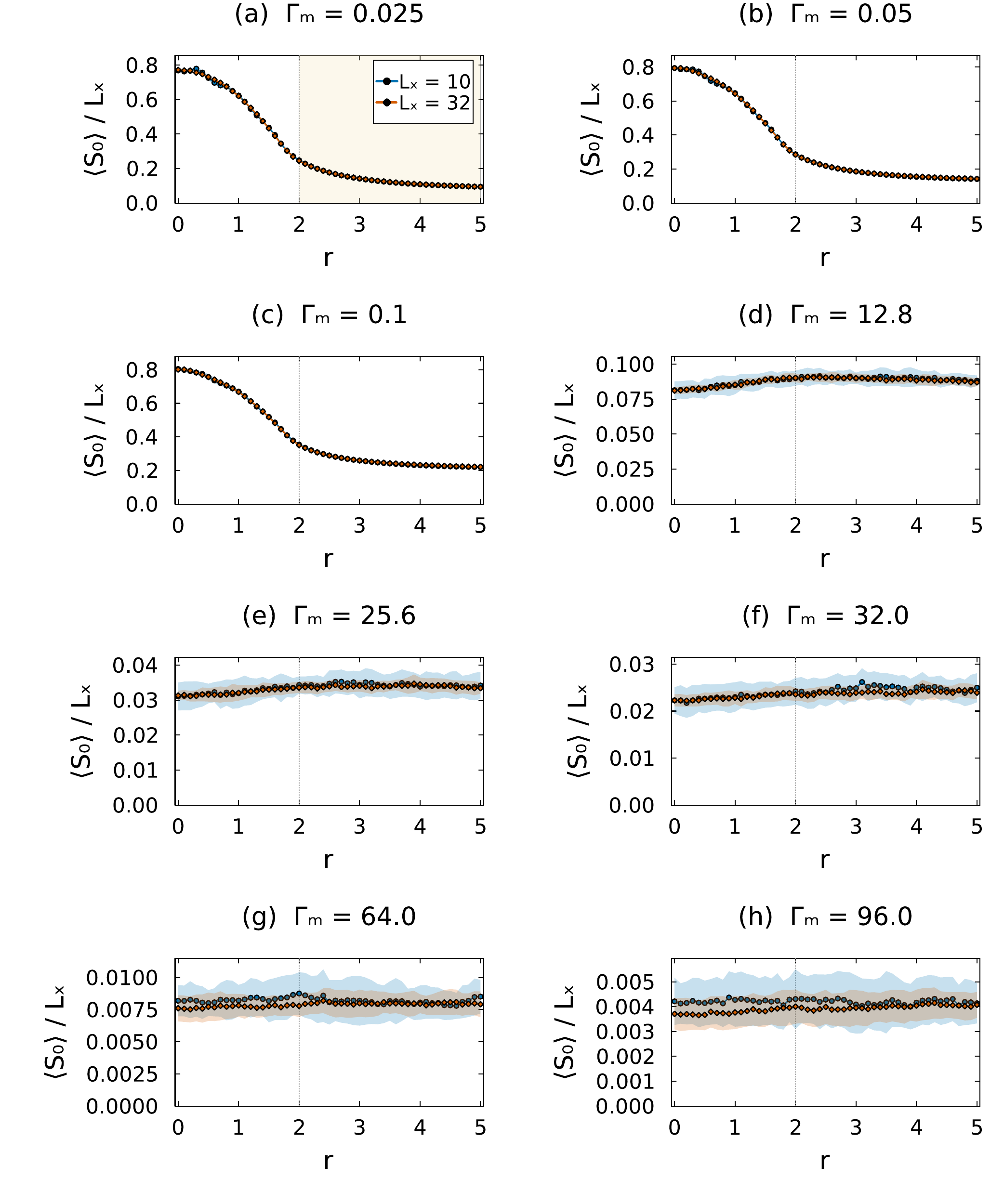}
 \caption{Mean row-0 entropy per unit circumference, $\widehat s_0$.
 Blue circles with solid lines show $L_x=10$; orange diamonds with
 dashed lines show $L_x=32$.
 The plot label $\Gamma_m$ denotes $\bar\Gamma_m$.
 Vertical scales vary between panels. Each curve is a mean over 20 trajectories.
 Colored bands show $\pm1$ sample standard deviation across the 20
 trajectory-averaged entropies, evaluated with the $N-1$ denominator.
 Pale background shading in the $\bar\Gamma_m=0.025$ panel marks the region with
 different depths and averaging windows specified in the text.
 The vertical dotted lines mark $r=2$.}
 \label{SMfig:numCircumference}
\end{figure}

Figure~\ref{SMfig:numCircumference} compares the row-0 entropy at
$L_x=10$ and $32$ for eight finite monitoring rates over $0\leq r\leq5$.
Each curve shows the trajectory-averaged row-0 entropy per unit
circumference, $\widehat s_0$, before clean-reference subtraction.
Each panel uses its own vertical scale.

For this comparison, both sizes use 20 trajectories, time step
$\Delta t=0.005t_0^{-1}$, and 64 observations spaced by $0.5t_0^{-1}$
in each averaging window. At $\bar\Gamma_m=0.025$, we use $L_y=90$ and
$\bar t\in[128.5,160]$ for $L_x=10$ throughout the scan and for $L_x=32$
at $r\leq2$. The $L_x=32$ points at $r>2$ instead use $L_y=80$ and
$\bar t\in[118.5,150]$; this region is shaded in the first panel.
All other panels use $L_y=80$ and $\bar t\in[118.5,150]$ for both sizes.
Both circumferences cover every $r=0,0.1,\ldots,5$ at all eight rates.

At weak monitoring, the $L_x=10$ curves show more pronounced local
structure at small $r$ than the $L_x=32$ curves. In the strong-monitoring
regime, the row-0 entropy decreases with increasing measurement rate
for both circumferences.

A possible origin of the small-$r$ structure is the discrete set of
boundary momenta $k_j=2\pi j/L_x$. The clean bulk dispersion at fixed
$k_j$ becomes independent of the transverse momentum when
$r=\cos k_j$. Close to this condition, the transverse bandwidth is
small and excitations spread slowly away from the monitored boundary.
For $L_x=10$, the values $\cos(2\pi/5)\simeq0.3090$ and
$\cos(\pi/5)\simeq0.8090$ lie near the features at $r=0.3$ and $0.8$.
At $r=0.3$, the positive-band transverse width of the nearest such
channel is $0.0131t_0$ for $L_x=10$, compared with $0.1214t_0$ for
$L_x=32$. The former is smaller than the lowest plotted monitoring
rate, $\Gamma_m=0.025t_0$. These nearly flat channels can therefore
enhance the sensitivity to finite monitoring rates and observation
times, with their locations and weights depending on the circumference.

\clearpage

\clearpage
\putbib[\jobname Notes,Refsv2,SM/MCI--SM-saddle]

%% file: main-v3.bbl
\begin{thebibliography}{60}%
\makeatletter
\providecommand \@ifxundefined [1]{%
 \@ifx{#1\undefined}
}%
\providecommand \@ifnum [1]{%
 \ifnum #1\expandafter \@firstoftwo
 \else \expandafter \@secondoftwo
 \fi
}%
\providecommand \@ifx [1]{%
 \ifx #1\expandafter \@firstoftwo
 \else \expandafter \@secondoftwo
 \fi
}%
\providecommand \natexlab [1]{#1}%
\providecommand \enquote  [1]{``#1''}%
\providecommand \bibnamefont  [1]{#1}%
\providecommand \bibfnamefont [1]{#1}%
\providecommand \citenamefont [1]{#1}%
\providecommand \href@noop [0]{\@secondoftwo}%
\providecommand \href [0]{\begingroup \@sanitize@url \@href}%
\providecommand \@href[1]{\@@startlink{#1}\@@href}%
\providecommand \@@href[1]{\endgroup#1\@@endlink}%
\providecommand \@sanitize@url [0]{\catcode `\\12\catcode `\$12\catcode `\&12\catcode `\#12\catcode `\^12\catcode `\_12\catcode `\%12\relax}%
\providecommand \@@startlink[1]{}%
\providecommand \@@endlink[0]{}%
\providecommand \url  [0]{\begingroup\@sanitize@url \@url }%
\providecommand \@url [1]{\endgroup\@href {#1}{\urlprefix }}%
\providecommand \urlprefix  [0]{URL }%
\providecommand \Eprint [0]{\href }%
\providecommand \doibase [0]{https://doi.org/}%
\providecommand \selectlanguage [0]{\@gobble}%
\providecommand \bibinfo  [0]{\@secondoftwo}%
\providecommand \bibfield  [0]{\@secondoftwo}%
\providecommand \translation [1]{[#1]}%
\providecommand \BibitemOpen [0]{}%
\providecommand \bibitemStop [0]{}%
\providecommand \bibitemNoStop [0]{.\EOS\space}%
\providecommand \EOS [0]{\spacefactor3000\relax}%
\providecommand \BibitemShut  [1]{\csname bibitem#1\endcsname}%
\let\auto@bib@innerbib\@empty
\bibitem [{\citenamefont {Li}\ \emph {et~al.}(2018)\citenamefont {Li}, \citenamefont {Chen},\ and\ \citenamefont {Fisher}}]{li2018quantum}%
  \BibitemOpen
  \bibfield  {author} {\bibinfo {author} {\bibfnamefont {Y.}~\bibnamefont {Li}}, \bibinfo {author} {\bibfnamefont {X.}~\bibnamefont {Chen}},\ and\ \bibinfo {author} {\bibfnamefont {M.~P.}\ \bibnamefont {Fisher}},\ }\bibfield  {title} {\bibinfo {title} {{Quantum Zeno effect and the many-body entanglement transition}},\ }\href {https://doi.org/10.1103/PhysRevB.98.205136} {\bibfield  {journal} {\bibinfo  {journal} {Phys. Rev. B}\ }\textbf {\bibinfo {volume} {98}},\ \bibinfo {pages} {205136} (\bibinfo {year} {2018})}\BibitemShut {NoStop}%
\bibitem [{\citenamefont {Skinner}\ \emph {et~al.}(2019)\citenamefont {Skinner}, \citenamefont {Ruhman},\ and\ \citenamefont {Nahum}}]{skinner2019measurement}%
  \BibitemOpen
  \bibfield  {author} {\bibinfo {author} {\bibfnamefont {B.}~\bibnamefont {Skinner}}, \bibinfo {author} {\bibfnamefont {J.}~\bibnamefont {Ruhman}},\ and\ \bibinfo {author} {\bibfnamefont {A.}~\bibnamefont {Nahum}},\ }\bibfield  {title} {\bibinfo {title} {{Measurement-Induced Phase Transitions in the Dynamics of Entanglement}},\ }\href {https://doi.org/10.1103/PhysRevX.9.031009} {\bibfield  {journal} {\bibinfo  {journal} {Phys. Rev. X}\ }\textbf {\bibinfo {volume} {9}},\ \bibinfo {pages} {031009} (\bibinfo {year} {2019})}\BibitemShut {NoStop}%
\bibitem [{\citenamefont {Li}\ \emph {et~al.}(2019)\citenamefont {Li}, \citenamefont {Chen},\ and\ \citenamefont {Fisher}}]{li2019measurement}%
  \BibitemOpen
  \bibfield  {author} {\bibinfo {author} {\bibfnamefont {Y.}~\bibnamefont {Li}}, \bibinfo {author} {\bibfnamefont {X.}~\bibnamefont {Chen}},\ and\ \bibinfo {author} {\bibfnamefont {M.~P.}\ \bibnamefont {Fisher}},\ }\bibfield  {title} {\bibinfo {title} {{Measurement-driven entanglement transition in hybrid quantum circuits}},\ }\href {https://doi.org/10.1103/PhysRevB.100.134306} {\bibfield  {journal} {\bibinfo  {journal} {Phys. Rev. B}\ }\textbf {\bibinfo {volume} {100}},\ \bibinfo {pages} {134306} (\bibinfo {year} {2019})}\BibitemShut {NoStop}%
\bibitem [{\citenamefont {Chan}\ \emph {et~al.}(2019)\citenamefont {Chan}, \citenamefont {Nandkishore}, \citenamefont {Pretko},\ and\ \citenamefont {Smith}}]{chan2019unitary}%
  \BibitemOpen
  \bibfield  {author} {\bibinfo {author} {\bibfnamefont {A.}~\bibnamefont {Chan}}, \bibinfo {author} {\bibfnamefont {R.~M.}\ \bibnamefont {Nandkishore}}, \bibinfo {author} {\bibfnamefont {M.}~\bibnamefont {Pretko}},\ and\ \bibinfo {author} {\bibfnamefont {G.}~\bibnamefont {Smith}},\ }\bibfield  {title} {\bibinfo {title} {{Unitary-projective entanglement dynamics}},\ }\href {https://doi.org/10.1103/PhysRevB.99.224307} {\bibfield  {journal} {\bibinfo  {journal} {Phys. Rev. B}\ }\textbf {\bibinfo {volume} {99}},\ \bibinfo {pages} {224307} (\bibinfo {year} {2019})}\BibitemShut {NoStop}%
\bibitem [{\citenamefont {Potter}\ and\ \citenamefont {Vasseur}(2022)}]{PotterVasseurReview2021}%
  \BibitemOpen
  \bibfield  {author} {\bibinfo {author} {\bibfnamefont {A.~C.}\ \bibnamefont {Potter}}\ and\ \bibinfo {author} {\bibfnamefont {R.}~\bibnamefont {Vasseur}},\ }\bibfield  {title} {\bibinfo {title} {{Entanglement Dynamics in Hybrid Quantum Circuits}},\ }in\ \href {https://doi.org/10.1007/978-3-031-03998-0_9} {\emph {\bibinfo {booktitle} {Entanglement in Spin Chains: From Theory to Quantum Technology Applications}}},\ \bibinfo {editor} {edited by\ \bibinfo {editor} {\bibfnamefont {A.}~\bibnamefont {Bayat}}, \bibinfo {editor} {\bibfnamefont {S.}~\bibnamefont {Bose}},\ and\ \bibinfo {editor} {\bibfnamefont {H.}~\bibnamefont {Johannesson}}}\ (\bibinfo  {publisher} {Springer International Publishing},\ \bibinfo {address} {Cham},\ \bibinfo {year} {2022})\ pp.\ \bibinfo {pages} {211--249}\BibitemShut {NoStop}%
\bibitem [{\citenamefont {Fisher}\ \emph {et~al.}(2023)\citenamefont {Fisher}, \citenamefont {Khemani}, \citenamefont {Nahum},\ and\ \citenamefont {Vijay}}]{fisher2023random}%
  \BibitemOpen
  \bibfield  {author} {\bibinfo {author} {\bibfnamefont {M.~P.~A.}\ \bibnamefont {Fisher}}, \bibinfo {author} {\bibfnamefont {V.}~\bibnamefont {Khemani}}, \bibinfo {author} {\bibfnamefont {A.}~\bibnamefont {Nahum}},\ and\ \bibinfo {author} {\bibfnamefont {S.}~\bibnamefont {Vijay}},\ }\bibfield  {title} {\bibinfo {title} {{Random quantum circuits}},\ }\href {https://doi.org/10.1146/annurev-conmatphys-031720-030658} {\bibfield  {journal} {\bibinfo  {journal} {Ann. Rev. Cond. Mat. Phys.}\ }\textbf {\bibinfo {volume} {14}},\ \bibinfo {pages} {335} (\bibinfo {year} {2023})}\BibitemShut {NoStop}%
\bibitem [{\citenamefont {Jian}\ \emph {et~al.}(2020)\citenamefont {Jian}, \citenamefont {You}, \citenamefont {Vasseur},\ and\ \citenamefont {Ludwig}}]{Jian20}%
  \BibitemOpen
  \bibfield  {author} {\bibinfo {author} {\bibfnamefont {C.-M.}\ \bibnamefont {Jian}}, \bibinfo {author} {\bibfnamefont {Y.-Z.}\ \bibnamefont {You}}, \bibinfo {author} {\bibfnamefont {R.}~\bibnamefont {Vasseur}},\ and\ \bibinfo {author} {\bibfnamefont {A.~W.~W.}\ \bibnamefont {Ludwig}},\ }\bibfield  {title} {\bibinfo {title} {{Measurement-induced criticality in random quantum circuits}},\ }\href {https://doi.org/10.1103/PhysRevB.101.104302} {\bibfield  {journal} {\bibinfo  {journal} {Phys. Rev. B}\ }\textbf {\bibinfo {volume} {101}},\ \bibinfo {pages} {104302} (\bibinfo {year} {2020})}\BibitemShut {NoStop}%
\bibitem [{\citenamefont {{Bao}}\ \emph {et~al.}(2020)\citenamefont {{Bao}}, \citenamefont {{Choi}},\ and\ \citenamefont {{Altman}}}]{Bao20}%
  \BibitemOpen
  \bibfield  {author} {\bibinfo {author} {\bibfnamefont {Y.}~\bibnamefont {{Bao}}}, \bibinfo {author} {\bibfnamefont {S.}~\bibnamefont {{Choi}}},\ and\ \bibinfo {author} {\bibfnamefont {E.}~\bibnamefont {{Altman}}},\ }\bibfield  {title} {\bibinfo {title} {{Theory of the phase transition in random unitary circuits with measurements}},\ }\href {https://doi.org/10.1103/PhysRevB.101.104301} {\bibfield  {journal} {\bibinfo  {journal} {\prb}\ }\textbf {\bibinfo {volume} {101}},\ \bibinfo {eid} {104301} (\bibinfo {year} {2020})},\ \Eprint {https://arxiv.org/abs/1908.04305} {arXiv:1908.04305 [cond-mat.stat-mech]} \BibitemShut {NoStop}%
\bibitem [{\citenamefont {Bao}\ \emph {et~al.}(2021)\citenamefont {Bao}, \citenamefont {Choi},\ and\ \citenamefont {Altman}}]{BaoChoiAltmanSymmetry2021}%
  \BibitemOpen
  \bibfield  {author} {\bibinfo {author} {\bibfnamefont {Y.}~\bibnamefont {Bao}}, \bibinfo {author} {\bibfnamefont {S.}~\bibnamefont {Choi}},\ and\ \bibinfo {author} {\bibfnamefont {E.}~\bibnamefont {Altman}},\ }\bibfield  {title} {\bibinfo {title} {{Symmetry enriched phases of quantum circuits}},\ }\href {https://doi.org/10.1016/j.aop.2021.168618} {\bibfield  {journal} {\bibinfo  {journal} {Ann. Phys.}\ }\textbf {\bibinfo {volume} {435}},\ \bibinfo {pages} {168618} (\bibinfo {year} {2021})}\BibitemShut {NoStop}%
\bibitem [{\citenamefont {Lavasani}\ \emph {et~al.}(2021{\natexlab{a}})\citenamefont {Lavasani}, \citenamefont {Alavirad},\ and\ \citenamefont {Barkeshli}}]{lavasani2021measurement}%
  \BibitemOpen
  \bibfield  {author} {\bibinfo {author} {\bibfnamefont {A.}~\bibnamefont {Lavasani}}, \bibinfo {author} {\bibfnamefont {Y.}~\bibnamefont {Alavirad}},\ and\ \bibinfo {author} {\bibfnamefont {M.}~\bibnamefont {Barkeshli}},\ }\bibfield  {title} {\bibinfo {title} {{Measurement-induced topological entanglement transitions in symmetric random quantum circuits}},\ }\href {https://doi.org/10.1038/s41567-020-01112-z} {\bibfield  {journal} {\bibinfo  {journal} {Nat. Phys.}\ }\textbf {\bibinfo {volume} {17}},\ \bibinfo {pages} {342} (\bibinfo {year} {2021}{\natexlab{a}})}\BibitemShut {NoStop}%
\bibitem [{\citenamefont {Lavasani}\ \emph {et~al.}(2021{\natexlab{b}})\citenamefont {Lavasani}, \citenamefont {Alavirad},\ and\ \citenamefont {Barkeshli}}]{LavasaniAlaviradBarkeshli2021TopoOrder}%
  \BibitemOpen
  \bibfield  {author} {\bibinfo {author} {\bibfnamefont {A.}~\bibnamefont {Lavasani}}, \bibinfo {author} {\bibfnamefont {Y.}~\bibnamefont {Alavirad}},\ and\ \bibinfo {author} {\bibfnamefont {M.}~\bibnamefont {Barkeshli}},\ }\bibfield  {title} {\bibinfo {title} {{Topological Order and Criticality in $(2+1)\mathrm{D}$ Monitored Random Quantum Circuits}},\ }\href {https://doi.org/10.1103/PhysRevLett.127.235701} {\bibfield  {journal} {\bibinfo  {journal} {Phys. Rev. Lett.}\ }\textbf {\bibinfo {volume} {127}},\ \bibinfo {pages} {235701} (\bibinfo {year} {2021}{\natexlab{b}})}\BibitemShut {NoStop}%
\bibitem [{\citenamefont {Kells}\ \emph {et~al.}(2023)\citenamefont {Kells}, \citenamefont {Meidan},\ and\ \citenamefont {Romito}}]{KellsMeidanRomito2023}%
  \BibitemOpen
  \bibfield  {author} {\bibinfo {author} {\bibfnamefont {G.}~\bibnamefont {Kells}}, \bibinfo {author} {\bibfnamefont {D.}~\bibnamefont {Meidan}},\ and\ \bibinfo {author} {\bibfnamefont {A.}~\bibnamefont {Romito}},\ }\bibfield  {title} {\bibinfo {title} {{Topological transitions in weakly monitored free fermions}},\ }\href {https://doi.org/10.21468/SciPostPhys.14.3.031} {\bibfield  {journal} {\bibinfo  {journal} {SciPost Phys.}\ }\textbf {\bibinfo {volume} {14}},\ \bibinfo {pages} {031} (\bibinfo {year} {2023})}\BibitemShut {NoStop}%
\bibitem [{\citenamefont {Pan}\ \emph {et~al.}(2025)\citenamefont {Pan}, \citenamefont {Shapourian},\ and\ \citenamefont {Jian}}]{PanShapourianJian2025}%
  \BibitemOpen
  \bibfield  {author} {\bibinfo {author} {\bibfnamefont {H.}~\bibnamefont {Pan}}, \bibinfo {author} {\bibfnamefont {H.}~\bibnamefont {Shapourian}},\ and\ \bibinfo {author} {\bibfnamefont {C.-M.}\ \bibnamefont {Jian}},\ }\bibfield  {title} {\bibinfo {title} {{Topological modes in monitored quantum dynamics}},\ }\href {https://doi.org/10.1103/r8mr-zbx1} {\bibfield  {journal} {\bibinfo  {journal} {Phys. Rev. B}\ }\textbf {\bibinfo {volume} {112}},\ \bibinfo {pages} {144301} (\bibinfo {year} {2025})}\BibitemShut {NoStop}%
\bibitem [{\citenamefont {Lavasani}\ \emph {et~al.}(2023)\citenamefont {Lavasani}, \citenamefont {Luo},\ and\ \citenamefont {Vijay}}]{LavasaniLuoVijay2023}%
  \BibitemOpen
  \bibfield  {author} {\bibinfo {author} {\bibfnamefont {A.}~\bibnamefont {Lavasani}}, \bibinfo {author} {\bibfnamefont {Z.-X.}\ \bibnamefont {Luo}},\ and\ \bibinfo {author} {\bibfnamefont {S.}~\bibnamefont {Vijay}},\ }\bibfield  {title} {\bibinfo {title} {{Monitored quantum dynamics and the Kitaev spin liquid}},\ }\href {https://doi.org/10.1103/PhysRevB.108.115135} {\bibfield  {journal} {\bibinfo  {journal} {Phys. Rev. B}\ }\textbf {\bibinfo {volume} {108}},\ \bibinfo {pages} {115135} (\bibinfo {year} {2023})}\BibitemShut {NoStop}%
\bibitem [{\citenamefont {Sriram}\ \emph {et~al.}(2023)\citenamefont {Sriram}, \citenamefont {Rakovszky}, \citenamefont {Khemani},\ and\ \citenamefont {Ippoliti}}]{SriramRakovszkyKhemaniIppoliti2023}%
  \BibitemOpen
  \bibfield  {author} {\bibinfo {author} {\bibfnamefont {A.}~\bibnamefont {Sriram}}, \bibinfo {author} {\bibfnamefont {T.}~\bibnamefont {Rakovszky}}, \bibinfo {author} {\bibfnamefont {V.}~\bibnamefont {Khemani}},\ and\ \bibinfo {author} {\bibfnamefont {M.}~\bibnamefont {Ippoliti}},\ }\bibfield  {title} {\bibinfo {title} {{Topology, criticality, and dynamically generated qubits in a stochastic measurement-only Kitaev model}},\ }\href {https://doi.org/10.1103/PhysRevB.108.094304} {\bibfield  {journal} {\bibinfo  {journal} {Phys. Rev. B}\ }\textbf {\bibinfo {volume} {108}},\ \bibinfo {pages} {094304} (\bibinfo {year} {2023})}\BibitemShut {NoStop}%
\bibitem [{\citenamefont {Iqbal}\ \emph {et~al.}(2024)\citenamefont {Iqbal}, \citenamefont {Tantivasadakarn}, \citenamefont {Gatterman}, \citenamefont {Gerber}, \citenamefont {Gilmore}, \citenamefont {Gresh}, \citenamefont {Hankin}, \citenamefont {Hewitt}, \citenamefont {Horst}, \citenamefont {Matheny}, \citenamefont {Mengle}, \citenamefont {Neyenhuis}, \citenamefont {Vishwanath}, \citenamefont {Foss-Feig}, \citenamefont {Verresen},\ and\ \citenamefont {Dreyer}}]{IqbalEtAl2024Feedforward}%
  \BibitemOpen
  \bibfield  {author} {\bibinfo {author} {\bibfnamefont {M.}~\bibnamefont {Iqbal}}, \bibinfo {author} {\bibfnamefont {N.}~\bibnamefont {Tantivasadakarn}}, \bibinfo {author} {\bibfnamefont {T.~M.}\ \bibnamefont {Gatterman}}, \bibinfo {author} {\bibfnamefont {J.~A.}\ \bibnamefont {Gerber}}, \bibinfo {author} {\bibfnamefont {K.}~\bibnamefont {Gilmore}}, \bibinfo {author} {\bibfnamefont {D.}~\bibnamefont {Gresh}}, \bibinfo {author} {\bibfnamefont {A.}~\bibnamefont {Hankin}}, \bibinfo {author} {\bibfnamefont {N.}~\bibnamefont {Hewitt}}, \bibinfo {author} {\bibfnamefont {C.~V.}\ \bibnamefont {Horst}}, \bibinfo {author} {\bibfnamefont {M.}~\bibnamefont {Matheny}}, \bibinfo {author} {\bibfnamefont {T.}~\bibnamefont {Mengle}}, \bibinfo {author} {\bibfnamefont {B.}~\bibnamefont {Neyenhuis}}, \bibinfo {author} {\bibfnamefont {A.}~\bibnamefont {Vishwanath}}, \bibinfo {author} {\bibfnamefont {M.}~\bibnamefont {Foss-Feig}}, \bibinfo {author} {\bibfnamefont {R.}~\bibnamefont {Verresen}},\ and\ \bibinfo {author}
  {\bibfnamefont {H.}~\bibnamefont {Dreyer}},\ }\bibfield  {title} {\bibinfo {title} {{Topological order from measurements and feed-forward on a trapped ion quantum computer}},\ }\href {https://doi.org/10.1038/s42005-024-01698-3} {\bibfield  {journal} {\bibinfo  {journal} {Commun. Phys.}\ }\textbf {\bibinfo {volume} {7}},\ \bibinfo {pages} {205} (\bibinfo {year} {2024})}\BibitemShut {NoStop}%
\bibitem [{\citenamefont {Bhuiyan}\ \emph {et~al.}(2026)\citenamefont {Bhuiyan}, \citenamefont {Pan},\ and\ \citenamefont {Jian}}]{Jian25}%
  \BibitemOpen
  \bibfield  {author} {\bibinfo {author} {\bibfnamefont {A.}~\bibnamefont {Bhuiyan}}, \bibinfo {author} {\bibfnamefont {H.}~\bibnamefont {Pan}},\ and\ \bibinfo {author} {\bibfnamefont {C.-M.}\ \bibnamefont {Jian}},\ }\bibfield  {title} {\bibinfo {title} {{Free-fermion dynamics with measurements: Topological classification and adaptive preparation of topological states}},\ }\href {https://doi.org/10.1103/nk38-ygyq} {\bibfield  {journal} {\bibinfo  {journal} {Phys. Rev. Research}\ }\textbf {\bibinfo {volume} {8}},\ \bibinfo {pages} {023147} (\bibinfo {year} {2026})}\BibitemShut {NoStop}%
\bibitem [{\citenamefont {Smith}\ \emph {et~al.}(2024)\citenamefont {Smith}, \citenamefont {Khan}, \citenamefont {Clark}, \citenamefont {Girvin},\ and\ \citenamefont {Wei}}]{SmithEtAl2024Adaptive}%
  \BibitemOpen
  \bibfield  {author} {\bibinfo {author} {\bibfnamefont {K.~C.}\ \bibnamefont {Smith}}, \bibinfo {author} {\bibfnamefont {A.}~\bibnamefont {Khan}}, \bibinfo {author} {\bibfnamefont {B.~K.}\ \bibnamefont {Clark}}, \bibinfo {author} {\bibfnamefont {S.~M.}\ \bibnamefont {Girvin}},\ and\ \bibinfo {author} {\bibfnamefont {T.-C.}\ \bibnamefont {Wei}},\ }\bibfield  {title} {\bibinfo {title} {{Constant-Depth Preparation of Matrix Product States with Adaptive Quantum Circuits}},\ }\href {https://doi.org/10.1103/PRXQuantum.5.030344} {\bibfield  {journal} {\bibinfo  {journal} {PRX Quantum}\ }\textbf {\bibinfo {volume} {5}},\ \bibinfo {pages} {030344} (\bibinfo {year} {2024})}\BibitemShut {NoStop}%
\bibitem [{\citenamefont {Tantivasadakarn}\ \emph {et~al.}(2023)\citenamefont {Tantivasadakarn}, \citenamefont {Vishwanath},\ and\ \citenamefont {Verresen}}]{TantivasadakarnVishwanathVerresen2023}%
  \BibitemOpen
  \bibfield  {author} {\bibinfo {author} {\bibfnamefont {N.}~\bibnamefont {Tantivasadakarn}}, \bibinfo {author} {\bibfnamefont {A.}~\bibnamefont {Vishwanath}},\ and\ \bibinfo {author} {\bibfnamefont {R.}~\bibnamefont {Verresen}},\ }\bibfield  {title} {\bibinfo {title} {{Hierarchy of Topological Order From Finite-Depth Unitaries, Measurement, and Feedforward}},\ }\href {https://doi.org/10.1103/PRXQuantum.4.020339} {\bibfield  {journal} {\bibinfo  {journal} {PRX Quantum}\ }\textbf {\bibinfo {volume} {4}},\ \bibinfo {pages} {020339} (\bibinfo {year} {2023})}\BibitemShut {NoStop}%
\bibitem [{\citenamefont {Xiao}\ and\ \citenamefont {Kawabata}(2026)}]{XiaoKawabata2026}%
  \BibitemOpen
  \bibfield  {author} {\bibinfo {author} {\bibfnamefont {Z.}~\bibnamefont {Xiao}}\ and\ \bibinfo {author} {\bibfnamefont {K.}~\bibnamefont {Kawabata}},\ }\bibfield  {title} {\bibinfo {title} {{Symmetry and topology of monitored quantum dynamics}},\ }\href {https://doi.org/10.1103/1q83-jcbw} {\bibfield  {journal} {\bibinfo  {journal} {Phys. Rev. B}\ }\textbf {\bibinfo {volume} {113}},\ \bibinfo {pages} {134307} (\bibinfo {year} {2026})}\BibitemShut {NoStop}%
\bibitem [{\citenamefont {Cao}\ \emph {et~al.}(2019)\citenamefont {Cao}, \citenamefont {Tilloy},\ and\ \citenamefont {De~Luca}}]{cao2019entanglement}%
  \BibitemOpen
  \bibfield  {author} {\bibinfo {author} {\bibfnamefont {X.}~\bibnamefont {Cao}}, \bibinfo {author} {\bibfnamefont {A.}~\bibnamefont {Tilloy}},\ and\ \bibinfo {author} {\bibfnamefont {A.}~\bibnamefont {De~Luca}},\ }\bibfield  {title} {\bibinfo {title} {{Entanglement in a fermion chain under continuous monitoring}},\ }\href {https://doi.org/10.21468/SciPostPhys.7.2.024} {\bibfield  {journal} {\bibinfo  {journal} {SciPost Physics}\ }\textbf {\bibinfo {volume} {7}},\ \bibinfo {pages} {024} (\bibinfo {year} {2019})}\BibitemShut {NoStop}%
\bibitem [{\citenamefont {Alberton}\ \emph {et~al.}(2021)\citenamefont {Alberton}, \citenamefont {Buchhold},\ and\ \citenamefont {Diehl}}]{AlbertonBuchholdDiehlFermionPRL2021}%
  \BibitemOpen
  \bibfield  {author} {\bibinfo {author} {\bibfnamefont {O.}~\bibnamefont {Alberton}}, \bibinfo {author} {\bibfnamefont {M.}~\bibnamefont {Buchhold}},\ and\ \bibinfo {author} {\bibfnamefont {S.}~\bibnamefont {Diehl}},\ }\bibfield  {title} {\bibinfo {title} {{Entanglement Transition in a Monitored Free-Fermion Chain: From Extended Criticality to Area Law}},\ }\href {https://doi.org/10.1103/PhysRevLett.126.170602} {\bibfield  {journal} {\bibinfo  {journal} {Phys. Rev. Lett.}\ }\textbf {\bibinfo {volume} {126}},\ \bibinfo {pages} {170602} (\bibinfo {year} {2021})}\BibitemShut {NoStop}%
\bibitem [{\citenamefont {Fava}\ \emph {et~al.}(2023)\citenamefont {Fava}, \citenamefont {Piroli}, \citenamefont {Swann}, \citenamefont {Bernard},\ and\ \citenamefont {Nahum}}]{MFava2023}%
  \BibitemOpen
  \bibfield  {author} {\bibinfo {author} {\bibfnamefont {M.}~\bibnamefont {Fava}}, \bibinfo {author} {\bibfnamefont {L.}~\bibnamefont {Piroli}}, \bibinfo {author} {\bibfnamefont {T.}~\bibnamefont {Swann}}, \bibinfo {author} {\bibfnamefont {D.}~\bibnamefont {Bernard}},\ and\ \bibinfo {author} {\bibfnamefont {A.}~\bibnamefont {Nahum}},\ }\bibfield  {title} {\bibinfo {title} {{Nonlinear Sigma Models for Monitored Dynamics of Free Fermions}},\ }\href {https://doi.org/10.1103/PhysRevX.13.041045} {\bibfield  {journal} {\bibinfo  {journal} {Phys. Rev. X}\ }\textbf {\bibinfo {volume} {13}},\ \bibinfo {pages} {041045} (\bibinfo {year} {2023})}\BibitemShut {NoStop}%
\bibitem [{\citenamefont {Jian}\ \emph {et~al.}(2022)\citenamefont {Jian}, \citenamefont {Bauer}, \citenamefont {Keselman},\ and\ \citenamefont {Ludwig}}]{CMJian2022}%
  \BibitemOpen
  \bibfield  {author} {\bibinfo {author} {\bibfnamefont {C.-M.}\ \bibnamefont {Jian}}, \bibinfo {author} {\bibfnamefont {B.}~\bibnamefont {Bauer}}, \bibinfo {author} {\bibfnamefont {A.}~\bibnamefont {Keselman}},\ and\ \bibinfo {author} {\bibfnamefont {A.~W.~W.}\ \bibnamefont {Ludwig}},\ }\bibfield  {title} {\bibinfo {title} {{Criticality and Entanglement in Nonunitary Quantum Circuits and Tensor Networks of Noninteracting Fermions}},\ }\href {https://doi.org/10.1103/PhysRevB.106.134206} {\bibfield  {journal} {\bibinfo  {journal} {Phys. Rev. B}\ }\textbf {\bibinfo {volume} {106}},\ \bibinfo {pages} {134206} (\bibinfo {year} {2022})}\BibitemShut {NoStop}%
\bibitem [{\citenamefont {Jian}\ \emph {et~al.}(2021)\citenamefont {Jian}, \citenamefont {Liu}, \citenamefont {Chen}, \citenamefont {Swingle},\ and\ \citenamefont {Zhang}}]{SKJian2021}%
  \BibitemOpen
  \bibfield  {author} {\bibinfo {author} {\bibfnamefont {S.-K.}\ \bibnamefont {Jian}}, \bibinfo {author} {\bibfnamefont {C.}~\bibnamefont {Liu}}, \bibinfo {author} {\bibfnamefont {X.}~\bibnamefont {Chen}}, \bibinfo {author} {\bibfnamefont {B.}~\bibnamefont {Swingle}},\ and\ \bibinfo {author} {\bibfnamefont {P.}~\bibnamefont {Zhang}},\ }\bibfield  {title} {\bibinfo {title} {{Measurement-{{Induced Phase Transition}} in the {{Monitored Sachdev-Ye-Kitaev Model}}}},\ }\href {https://doi.org/10.1103/PhysRevLett.127.140601} {\bibfield  {journal} {\bibinfo  {journal} {Phys. Rev. Lett.}\ }\textbf {\bibinfo {volume} {127}},\ \bibinfo {pages} {140601} (\bibinfo {year} {2021})}\BibitemShut {NoStop}%
\bibitem [{\citenamefont {Guo}\ \emph {et~al.}(2025)\citenamefont {Guo}, \citenamefont {Foster}, \citenamefont {Jian},\ and\ \citenamefont {Ludwig}}]{Guo24}%
  \BibitemOpen
  \bibfield  {author} {\bibinfo {author} {\bibfnamefont {H.}~\bibnamefont {Guo}}, \bibinfo {author} {\bibfnamefont {M.~S.}\ \bibnamefont {Foster}}, \bibinfo {author} {\bibfnamefont {C.-M.}\ \bibnamefont {Jian}},\ and\ \bibinfo {author} {\bibfnamefont {A.~W.~W.}\ \bibnamefont {Ludwig}},\ }\bibfield  {title} {\bibinfo {title} {{Field theory of monitored interacting fermion dynamics with charge conservation}},\ }\href {https://doi.org/10.1103/gdxd-pw8v} {\bibfield  {journal} {\bibinfo  {journal} {Phys. Rev. B}\ }\textbf {\bibinfo {volume} {112}},\ \bibinfo {pages} {064304} (\bibinfo {year} {2025})}\BibitemShut {NoStop}%
\bibitem [{\citenamefont {Poboiko}\ \emph {et~al.}(2025)\citenamefont {Poboiko}, \citenamefont {P{\"o}pperl}, \citenamefont {Gornyi},\ and\ \citenamefont {Mirlin}}]{Poboiko24}%
  \BibitemOpen
  \bibfield  {author} {\bibinfo {author} {\bibfnamefont {I.}~\bibnamefont {Poboiko}}, \bibinfo {author} {\bibfnamefont {P.}~\bibnamefont {P{\"o}pperl}}, \bibinfo {author} {\bibfnamefont {I.~V.}\ \bibnamefont {Gornyi}},\ and\ \bibinfo {author} {\bibfnamefont {A.~D.}\ \bibnamefont {Mirlin}},\ }\bibfield  {title} {\bibinfo {title} {{Measurement-Induced Transitions for Interacting Fermions}},\ }\href {https://doi.org/10.1103/PhysRevB.111.024204} {\bibfield  {journal} {\bibinfo  {journal} {Phys. Rev. B}\ }\textbf {\bibinfo {volume} {111}},\ \bibinfo {pages} {024204} (\bibinfo {year} {2025})},\ \Eprint {https://arxiv.org/abs/2410.07334} {arXiv:2410.07334 [quant-ph]} \BibitemShut {NoStop}%
\bibitem [{\citenamefont {Tiutiakina}\ \emph {et~al.}(2025)\citenamefont {Tiutiakina}, \citenamefont {L{\'o}io}, \citenamefont {Giachetti}, \citenamefont {De~Nardis},\ and\ \citenamefont {De~Luca}}]{Tiutiakina24}%
  \BibitemOpen
  \bibfield  {author} {\bibinfo {author} {\bibfnamefont {A.}~\bibnamefont {Tiutiakina}}, \bibinfo {author} {\bibfnamefont {H.}~\bibnamefont {L{\'o}io}}, \bibinfo {author} {\bibfnamefont {G.}~\bibnamefont {Giachetti}}, \bibinfo {author} {\bibfnamefont {J.}~\bibnamefont {De~Nardis}},\ and\ \bibinfo {author} {\bibfnamefont {A.}~\bibnamefont {De~Luca}},\ }\bibfield  {title} {\bibinfo {title} {{Field theory for monitored Brownian SYK clusters}},\ }\href {https://doi.org/10.22331/q-2025-07-14-1794} {\bibfield  {journal} {\bibinfo  {journal} {Quantum}\ }\textbf {\bibinfo {volume} {9}},\ \bibinfo {pages} {1794} (\bibinfo {year} {2025})}\BibitemShut {NoStop}%
\bibitem [{\citenamefont {Foster}\ \emph {et~al.}(2026)\citenamefont {Foster}, \citenamefont {Guo}, \citenamefont {Jian},\ and\ \citenamefont {Ludwig}}]{FosterGuoJianLudwig2026}%
  \BibitemOpen
  \bibfield  {author} {\bibinfo {author} {\bibfnamefont {M.~S.}\ \bibnamefont {Foster}}, \bibinfo {author} {\bibfnamefont {H.}~\bibnamefont {Guo}}, \bibinfo {author} {\bibfnamefont {C.-M.}\ \bibnamefont {Jian}},\ and\ \bibinfo {author} {\bibfnamefont {A.~W.~W.}\ \bibnamefont {Ludwig}},\ }\bibfield  {title} {\bibinfo {title} {{Free-fermion measurement-induced volume- to area-law entanglement transition in the presence of fermion interactions}},\ }\href {https://doi.org/10.1103/874y-tk4t} {\bibfield  {journal} {\bibinfo  {journal} {Phys. Rev. B}\ }\textbf {\bibinfo {volume} {114}},\ \bibinfo {pages} {024306} (\bibinfo {year} {2026})}\BibitemShut {NoStop}%
\bibitem [{\citenamefont {Halperin}(1982)}]{Halperin82}%
  \BibitemOpen
  \bibfield  {author} {\bibinfo {author} {\bibfnamefont {B.~I.}\ \bibnamefont {Halperin}},\ }\bibfield  {title} {\bibinfo {title} {{Quantized Hall conductance, current-carrying edge states, and the existence of extended states in a two-dimensional disordered potential}},\ }\href {https://doi.org/10.1103/PhysRevB.25.2185} {\bibfield  {journal} {\bibinfo  {journal} {Phys. Rev. B}\ }\textbf {\bibinfo {volume} {25}},\ \bibinfo {pages} {2185} (\bibinfo {year} {1982})}\BibitemShut {NoStop}%
\bibitem [{\citenamefont {Hatsugai}(1993)}]{Hatsugai1993}%
  \BibitemOpen
  \bibfield  {author} {\bibinfo {author} {\bibfnamefont {Y.}~\bibnamefont {Hatsugai}},\ }\bibfield  {title} {\bibinfo {title} {{Chern number and edge states in the integer quantum Hall effect}},\ }\href {https://doi.org/10.1103/PhysRevLett.71.3697} {\bibfield  {journal} {\bibinfo  {journal} {Phys. Rev. Lett.}\ }\textbf {\bibinfo {volume} {71}},\ \bibinfo {pages} {3697} (\bibinfo {year} {1993})}\BibitemShut {NoStop}%
\bibitem [{\citenamefont {Oshima}\ \emph {et~al.}(2025)\citenamefont {Oshima}, \citenamefont {Mochizuki}, \citenamefont {Hamazaki},\ and\ \citenamefont {Fuji}}]{OshimaMochizukiHamazakiFuji2025}%
  \BibitemOpen
  \bibfield  {author} {\bibinfo {author} {\bibfnamefont {H.}~\bibnamefont {Oshima}}, \bibinfo {author} {\bibfnamefont {K.}~\bibnamefont {Mochizuki}}, \bibinfo {author} {\bibfnamefont {R.}~\bibnamefont {Hamazaki}},\ and\ \bibinfo {author} {\bibfnamefont {Y.}~\bibnamefont {Fuji}},\ }\bibfield  {title} {\bibinfo {title} {{Topology and Spectrum in Measurement-Induced Phase Transitions}},\ }\href {https://doi.org/10.1103/PhysRevLett.134.240401} {\bibfield  {journal} {\bibinfo  {journal} {Phys. Rev. Lett.}\ }\textbf {\bibinfo {volume} {134}},\ \bibinfo {pages} {240401} (\bibinfo {year} {2025})}\BibitemShut {NoStop}%
\bibitem [{\citenamefont {Beenakker}\ and\ \citenamefont {Chen}(2025)}]{BeenakkerChen2025}%
  \BibitemOpen
  \bibfield  {author} {\bibinfo {author} {\bibfnamefont {C.~W.~J.}\ \bibnamefont {Beenakker}}\ and\ \bibinfo {author} {\bibfnamefont {J.-F.}\ \bibnamefont {Chen}},\ }\bibfield  {title} {\bibinfo {title} {{Monitored quantum transport: full counting statistics of a quantum Hall interferometer}},\ }\href {https://doi.org/10.22331/q-2025-10-02-1874} {\bibfield  {journal} {\bibinfo  {journal} {Quantum}\ }\textbf {\bibinfo {volume} {9}},\ \bibinfo {pages} {1874} (\bibinfo {year} {2025})}\BibitemShut {NoStop}%
\bibitem [{\citenamefont {Di~Fresco}\ \emph {et~al.}(2026)\citenamefont {Di~Fresco}, \citenamefont {Le~Gal}, \citenamefont {Valenti}, \citenamefont {Schir{\'o}},\ and\ \citenamefont {Carollo}}]{DiFrescoEtAl2026}%
  \BibitemOpen
  \bibfield  {author} {\bibinfo {author} {\bibfnamefont {G.}~\bibnamefont {Di~Fresco}}, \bibinfo {author} {\bibfnamefont {Y.}~\bibnamefont {Le~Gal}}, \bibinfo {author} {\bibfnamefont {D.}~\bibnamefont {Valenti}}, \bibinfo {author} {\bibfnamefont {M.}~\bibnamefont {Schir{\'o}}},\ and\ \bibinfo {author} {\bibfnamefont {A.}~\bibnamefont {Carollo}},\ }\bibfield  {title} {\bibinfo {title} {{Entanglement growth in the dark intervals of a locally monitored free-fermion chain}},\ }\href {https://doi.org/10.22331/q-2026-08-03-2183} {\bibfield  {journal} {\bibinfo  {journal} {Quantum}\ }\textbf {\bibinfo {volume} {10}},\ \bibinfo {pages} {2183} (\bibinfo {year} {2026})}\BibitemShut {NoStop}%
\bibitem [{\citenamefont {Misra}\ and\ \citenamefont {Sudarshan}(1977)}]{MisraSudarshan1977}%
  \BibitemOpen
  \bibfield  {author} {\bibinfo {author} {\bibfnamefont {B.}~\bibnamefont {Misra}}\ and\ \bibinfo {author} {\bibfnamefont {E.~C.~G.}\ \bibnamefont {Sudarshan}},\ }\bibfield  {title} {\bibinfo {title} {{The Zeno's paradox in quantum theory}},\ }\href {https://doi.org/10.1063/1.523304} {\bibfield  {journal} {\bibinfo  {journal} {J. Math. Phys.}\ }\textbf {\bibinfo {volume} {18}},\ \bibinfo {pages} {756} (\bibinfo {year} {1977})}\BibitemShut {NoStop}%
\bibitem [{\citenamefont {Facchi}\ and\ \citenamefont {Pascazio}(2002)}]{FacchiPascazio2002}%
  \BibitemOpen
  \bibfield  {author} {\bibinfo {author} {\bibfnamefont {P.}~\bibnamefont {Facchi}}\ and\ \bibinfo {author} {\bibfnamefont {S.}~\bibnamefont {Pascazio}},\ }\bibfield  {title} {\bibinfo {title} {{Quantum Zeno Subspaces}},\ }\href {https://doi.org/10.1103/PhysRevLett.89.080401} {\bibfield  {journal} {\bibinfo  {journal} {Phys. Rev. Lett.}\ }\textbf {\bibinfo {volume} {89}},\ \bibinfo {pages} {080401} (\bibinfo {year} {2002})}\BibitemShut {NoStop}%
\bibitem [{\citenamefont {Bernard}\ \emph {et~al.}(2018)\citenamefont {Bernard}, \citenamefont {Jin},\ and\ \citenamefont {Shpielberg}}]{BernardJinShpielberg2018}%
  \BibitemOpen
  \bibfield  {author} {\bibinfo {author} {\bibfnamefont {D.}~\bibnamefont {Bernard}}, \bibinfo {author} {\bibfnamefont {T.}~\bibnamefont {Jin}},\ and\ \bibinfo {author} {\bibfnamefont {O.}~\bibnamefont {Shpielberg}},\ }\bibfield  {title} {\bibinfo {title} {{Transport in quantum chains under strong monitoring}},\ }\href {https://doi.org/10.1209/0295-5075/121/60006} {\bibfield  {journal} {\bibinfo  {journal} {EPL}\ }\textbf {\bibinfo {volume} {121}},\ \bibinfo {pages} {60006} (\bibinfo {year} {2018})}\BibitemShut {NoStop}%
\bibitem [{\citenamefont {Callan}\ and\ \citenamefont {Harvey}(1985)}]{CallanHarvey1985}%
  \BibitemOpen
  \bibfield  {author} {\bibinfo {author} {\bibfnamefont {C.~G.}\ \bibnamefont {Callan}}\ and\ \bibinfo {author} {\bibfnamefont {J.~A.}\ \bibnamefont {Harvey}},\ }\bibfield  {title} {\bibinfo {title} {{Anomalies and fermion zero modes on strings and domain walls}},\ }\href {https://doi.org/10.1016/0550-3213(85)90489-4} {\bibfield  {journal} {\bibinfo  {journal} {Nucl. Phys. B}\ }\textbf {\bibinfo {volume} {250}},\ \bibinfo {pages} {427} (\bibinfo {year} {1985})}\BibitemShut {NoStop}%
\bibitem [{\citenamefont {Laughlin}(1981)}]{Laughlin81}%
  \BibitemOpen
  \bibfield  {author} {\bibinfo {author} {\bibfnamefont {R.~B.}\ \bibnamefont {Laughlin}},\ }\bibfield  {title} {\bibinfo {title} {{Quantized Hall conductivity in two dimensions}},\ }\href {https://doi.org/10.1103/PhysRevB.23.5632} {\bibfield  {journal} {\bibinfo  {journal} {Phys. Rev. B}\ }\textbf {\bibinfo {volume} {23}},\ \bibinfo {pages} {5632} (\bibinfo {year} {1981})}\BibitemShut {NoStop}%
\bibitem [{\citenamefont {Qi}\ \emph {et~al.}(2006)\citenamefont {Qi}, \citenamefont {Wu},\ and\ \citenamefont {Zhang}}]{QiWuZhang06}%
  \BibitemOpen
  \bibfield  {author} {\bibinfo {author} {\bibfnamefont {X.-L.}\ \bibnamefont {Qi}}, \bibinfo {author} {\bibfnamefont {Y.-S.}\ \bibnamefont {Wu}},\ and\ \bibinfo {author} {\bibfnamefont {S.-C.}\ \bibnamefont {Zhang}},\ }\bibfield  {title} {\bibinfo {title} {{Topological quantization of the spin {Hall} effect in two-dimensional paramagnetic semiconductors}},\ }\href {https://doi.org/10.1103/PhysRevB.74.085308} {\bibfield  {journal} {\bibinfo  {journal} {Phys. Rev. B}\ }\textbf {\bibinfo {volume} {74}},\ \bibinfo {pages} {085308} (\bibinfo {year} {2006})}\BibitemShut {NoStop}%
\bibitem [{sup()}]{supp}%
  \BibitemOpen
  \href@noop {} {}\bibinfo {note} {See the {SM} for more information.}\BibitemShut {Stop}%
\bibitem [{\citenamefont {Altland}\ \emph {et~al.}(2024)\citenamefont {Altland}, \citenamefont {Brouwer}, \citenamefont {Dieplinger}, \citenamefont {Foster}, \citenamefont {Moreno-Gonzalez},\ and\ \citenamefont {Trifunovic}}]{UFO24}%
  \BibitemOpen
  \bibfield  {author} {\bibinfo {author} {\bibfnamefont {A.}~\bibnamefont {Altland}}, \bibinfo {author} {\bibfnamefont {P.~W.}\ \bibnamefont {Brouwer}}, \bibinfo {author} {\bibfnamefont {J.}~\bibnamefont {Dieplinger}}, \bibinfo {author} {\bibfnamefont {M.~S.}\ \bibnamefont {Foster}}, \bibinfo {author} {\bibfnamefont {M.}~\bibnamefont {Moreno-Gonzalez}},\ and\ \bibinfo {author} {\bibfnamefont {L.}~\bibnamefont {Trifunovic}},\ }\bibfield  {title} {\bibinfo {title} {{Fragility of Surface States in Non-Wigner-Dyson Topological Insulators}},\ }\href {https://doi.org/10.1103/PhysRevX.14.011057} {\bibfield  {journal} {\bibinfo  {journal} {Phys. Rev. X}\ }\textbf {\bibinfo {volume} {14}},\ \bibinfo {pages} {011057} (\bibinfo {year} {2024})}\BibitemShut {NoStop}%
\bibitem [{\citenamefont {Peschel}(2003)}]{Peschel2003}%
  \BibitemOpen
  \bibfield  {author} {\bibinfo {author} {\bibfnamefont {I.}~\bibnamefont {Peschel}},\ }\bibfield  {title} {\bibinfo {title} {{Calculation of reduced density matrices from correlation functions}},\ }\href {https://doi.org/10.1088/0305-4470/36/14/101} {\bibfield  {journal} {\bibinfo  {journal} {J. Phys. A: Math. Gen.}\ }\textbf {\bibinfo {volume} {36}},\ \bibinfo {pages} {L205} (\bibinfo {year} {2003})}\BibitemShut {NoStop}%
\bibitem [{\citenamefont {Peschel}\ and\ \citenamefont {Eisler}(2009)}]{PeschelEisler2009}%
  \BibitemOpen
  \bibfield  {author} {\bibinfo {author} {\bibfnamefont {I.}~\bibnamefont {Peschel}}\ and\ \bibinfo {author} {\bibfnamefont {V.}~\bibnamefont {Eisler}},\ }\bibfield  {title} {\bibinfo {title} {{Reduced density matrices and entanglement entropy in free lattice models}},\ }\href {https://doi.org/10.1088/1751-8113/42/50/504003} {\bibfield  {journal} {\bibinfo  {journal} {J. Phys. A: Math. Theor.}\ }\textbf {\bibinfo {volume} {42}},\ \bibinfo {pages} {504003} (\bibinfo {year} {2009})}\BibitemShut {NoStop}%
\bibitem [{\citenamefont {Klich}(2006)}]{Klich2006}%
  \BibitemOpen
  \bibfield  {author} {\bibinfo {author} {\bibfnamefont {I.}~\bibnamefont {Klich}},\ }\bibfield  {title} {\bibinfo {title} {{Lower entropy bounds and particle number fluctuations in a Fermi sea}},\ }\href {https://doi.org/10.1088/0305-4470/39/4/L02} {\bibfield  {journal} {\bibinfo  {journal} {J. Phys. A: Math. Gen.}\ }\textbf {\bibinfo {volume} {39}},\ \bibinfo {pages} {L85} (\bibinfo {year} {2006})}\BibitemShut {NoStop}%
\bibitem [{\citenamefont {Poboiko}\ \emph {et~al.}(2023)\citenamefont {Poboiko}, \citenamefont {P\"opperl}, \citenamefont {Gornyi},\ and\ \citenamefont {Mirlin}}]{Poboiko23}%
  \BibitemOpen
  \bibfield  {author} {\bibinfo {author} {\bibfnamefont {I.}~\bibnamefont {Poboiko}}, \bibinfo {author} {\bibfnamefont {P.}~\bibnamefont {P\"opperl}}, \bibinfo {author} {\bibfnamefont {I.~V.}\ \bibnamefont {Gornyi}},\ and\ \bibinfo {author} {\bibfnamefont {A.~D.}\ \bibnamefont {Mirlin}},\ }\bibfield  {title} {\bibinfo {title} {{Theory of Free Fermions under Random Projective Measurements}},\ }\href {https://doi.org/10.1103/PhysRevX.13.041046} {\bibfield  {journal} {\bibinfo  {journal} {Phys. Rev. X}\ }\textbf {\bibinfo {volume} {13}},\ \bibinfo {pages} {041046} (\bibinfo {year} {2023})}\BibitemShut {NoStop}%
\bibitem [{Note1()}]{Note1}%
  \BibitemOpen
  \bibinfo {note} {In the strip geometry used for the numerics, there are two edge states that hybridize (with exponentially small overlap) to give energy eigenstates. We fill the negative-energy states localized to $y = 0$, although these are not strictly speaking eigenstates.}\BibitemShut {Stop}%
\bibitem [{\citenamefont {{Jian}}\ \emph {et~al.}(2023)\citenamefont {{Jian}}, \citenamefont {{Shapourian}}, \citenamefont {{Bauer}},\ and\ \citenamefont {{Ludwig}}}]{Jian23}%
  \BibitemOpen
  \bibfield  {author} {\bibinfo {author} {\bibfnamefont {C.-M.}\ \bibnamefont {{Jian}}}, \bibinfo {author} {\bibfnamefont {H.}~\bibnamefont {{Shapourian}}}, \bibinfo {author} {\bibfnamefont {B.}~\bibnamefont {{Bauer}}},\ and\ \bibinfo {author} {\bibfnamefont {A.~W.~W.}\ \bibnamefont {{Ludwig}}},\ }\bibfield  {title} {\bibinfo {title} {{Measurement-induced entanglement transitions in quantum circuits of non-interacting fermions: Born-rule versus forced measurements}},\ }\href {https://doi.org/10.48550/arXiv.2302.09094} {\bibfield  {journal} {\bibinfo  {journal} {arXiv e-prints}\ ,\ \bibinfo {eid} {arXiv:2302.09094}} (\bibinfo {year} {2023})},\ \Eprint {https://arxiv.org/abs/2302.09094} {arXiv:2302.09094 [cond-mat.stat-mech]} \BibitemShut {NoStop}%
\bibitem [{\citenamefont {Fava}\ \emph {et~al.}(2024)\citenamefont {Fava}, \citenamefont {Piroli}, \citenamefont {Bernard},\ and\ \citenamefont {Nahum}}]{Fava24}%
  \BibitemOpen
  \bibfield  {author} {\bibinfo {author} {\bibfnamefont {M.}~\bibnamefont {Fava}}, \bibinfo {author} {\bibfnamefont {L.}~\bibnamefont {Piroli}}, \bibinfo {author} {\bibfnamefont {D.}~\bibnamefont {Bernard}},\ and\ \bibinfo {author} {\bibfnamefont {A.}~\bibnamefont {Nahum}},\ }\bibfield  {title} {\bibinfo {title} {{Monitored fermions with conserved $\mathrm{U}(1)$ charge}},\ }\href {https://doi.org/10.1103/PhysRevResearch.6.043246} {\bibfield  {journal} {\bibinfo  {journal} {Phys. Rev. Research}\ }\textbf {\bibinfo {volume} {6}},\ \bibinfo {pages} {043246} (\bibinfo {year} {2024})},\ \Eprint {https://arxiv.org/abs/2407.08045} {arXiv:2407.08045} \BibitemShut {NoStop}%
\bibitem [{\citenamefont {Evers}\ and\ \citenamefont {Mirlin}(2008)}]{Evers08}%
  \BibitemOpen
  \bibfield  {author} {\bibinfo {author} {\bibfnamefont {F.}~\bibnamefont {Evers}}\ and\ \bibinfo {author} {\bibfnamefont {A.~D.}\ \bibnamefont {Mirlin}},\ }\bibfield  {title} {\bibinfo {title} {{Anderson {Transitions}}},\ }\href {https://doi.org/10.1103/RevModPhys.80.1355} {\bibfield  {journal} {\bibinfo  {journal} {Rev. Mod. Phys.}\ }\textbf {\bibinfo {volume} {80}},\ \bibinfo {pages} {1355} (\bibinfo {year} {2008})}\BibitemShut {NoStop}%
\bibitem [{\citenamefont {{Kamenev}}(2023)}]{Kamenev23}%
  \BibitemOpen
  \bibfield  {author} {\bibinfo {author} {\bibfnamefont {A.}~\bibnamefont {{Kamenev}}},\ }\href@noop {} {\emph {\bibinfo {title} {{Field Theory of Non-Equilibrium Systems}}}},\ \bibinfo {edition} {2nd}\ ed.\ (\bibinfo  {publisher} {Cambridge University Press},\ \bibinfo {address} {Cambridge, England},\ \bibinfo {year} {2023})\BibitemShut {NoStop}%
\bibitem [{\citenamefont {Wu}\ \emph {et~al.}(2013)\citenamefont {Wu}, \citenamefont {Du},\ and\ \citenamefont {Sacksteder}}]{WuDuSacksteder2013}%
  \BibitemOpen
  \bibfield  {author} {\bibinfo {author} {\bibfnamefont {Q.}~\bibnamefont {Wu}}, \bibinfo {author} {\bibfnamefont {L.}~\bibnamefont {Du}},\ and\ \bibinfo {author} {\bibfnamefont {I.}~\bibnamefont {Sacksteder}, \bibfnamefont {Vincent~E.}},\ }\bibfield  {title} {\bibinfo {title} {Robust topological insulator conduction under strong boundary disorder},\ }\href {https://doi.org/10.1103/PhysRevB.88.045429} {\bibfield  {journal} {\bibinfo  {journal} {Phys. Rev. B}\ }\textbf {\bibinfo {volume} {88}},\ \bibinfo {pages} {045429} (\bibinfo {year} {2013})}\BibitemShut {NoStop}%
\bibitem [{\citenamefont {Schubert}\ \emph {et~al.}(2012)\citenamefont {Schubert}, \citenamefont {Fehske}, \citenamefont {Fritz},\ and\ \citenamefont {Vojta}}]{Schubert2012}%
  \BibitemOpen
  \bibfield  {author} {\bibinfo {author} {\bibfnamefont {G.}~\bibnamefont {Schubert}}, \bibinfo {author} {\bibfnamefont {H.}~\bibnamefont {Fehske}}, \bibinfo {author} {\bibfnamefont {L.}~\bibnamefont {Fritz}},\ and\ \bibinfo {author} {\bibfnamefont {M.}~\bibnamefont {Vojta}},\ }\bibfield  {title} {\bibinfo {title} {The fate of topological-insulator surface states under strong disorder},\ }\href {https://doi.org/10.1103/PhysRevB.85.201105} {\bibfield  {journal} {\bibinfo  {journal} {Phys. Rev. B}\ }\textbf {\bibinfo {volume} {85}},\ \bibinfo {pages} {201105(R)} (\bibinfo {year} {2012})}\BibitemShut {NoStop}%
\bibitem [{\citenamefont {Ringel}\ \emph {et~al.}(2012)\citenamefont {Ringel}, \citenamefont {Kraus},\ and\ \citenamefont {Stern}}]{Ringel2012}%
  \BibitemOpen
  \bibfield  {author} {\bibinfo {author} {\bibfnamefont {Z.}~\bibnamefont {Ringel}}, \bibinfo {author} {\bibfnamefont {Y.~E.}\ \bibnamefont {Kraus}},\ and\ \bibinfo {author} {\bibfnamefont {A.}~\bibnamefont {Stern}},\ }\bibfield  {title} {\bibinfo {title} {Strong side of weak topological insulators},\ }\href {https://doi.org/10.1103/PhysRevB.86.045102} {\bibfield  {journal} {\bibinfo  {journal} {Phys. Rev. B}\ }\textbf {\bibinfo {volume} {86}},\ \bibinfo {pages} {045102} (\bibinfo {year} {2012})}\BibitemShut {NoStop}%
\bibitem [{\citenamefont {Altland}\ and\ \citenamefont {Simons}(2023)}]{AltlandBook}%
  \BibitemOpen
  \bibfield  {author} {\bibinfo {author} {\bibfnamefont {A.}~\bibnamefont {Altland}}\ and\ \bibinfo {author} {\bibfnamefont {B.~D.}\ \bibnamefont {Simons}},\ }\href@noop {} {\emph {\bibinfo {title} {{Condensed Matter Field Theory}}}},\ \bibinfo {edition} {3rd}\ ed.\ (\bibinfo  {publisher} {Cambridge University Press},\ \bibinfo {address} {Cambridge, England},\ \bibinfo {year} {2023})\BibitemShut {NoStop}%
\bibitem [{\citenamefont {Kirsten}\ and\ \citenamefont {McKane}(2003)}]{KKirstenFunctionalAoP2003}%
  \BibitemOpen
  \bibfield  {author} {\bibinfo {author} {\bibfnamefont {K.}~\bibnamefont {Kirsten}}\ and\ \bibinfo {author} {\bibfnamefont {A.}~\bibnamefont {McKane}},\ }\bibfield  {title} {\bibinfo {title} {Functional determinants by contour integration methods},\ }\href {https://doi.org/10.1016/S0003-4916(03)00149-0} {\bibfield  {journal} {\bibinfo  {journal} {Ann. Phys.}\ }\textbf {\bibinfo {volume} {308}},\ \bibinfo {pages} {502} (\bibinfo {year} {2003})},\ \Eprint {https://arxiv.org/abs/math-ph/0305010} {arXiv:math-ph/0305010} \BibitemShut {NoStop}%
\bibitem [{\citenamefont {Dowker}(2012)}]{SMDowker12}%
  \BibitemOpen
  \bibfield  {author} {\bibinfo {author} {\bibfnamefont {J.~S.}\ \bibnamefont {Dowker}},\ }\bibfield  {title} {\bibinfo {title} {Discrete determinants and the {Gel'fand--Yaglom} formula},\ }\href {https://doi.org/10.1088/1751-8113/45/21/215203} {\bibfield  {journal} {\bibinfo  {journal} {J. Phys. A: Math. Theor.}\ }\textbf {\bibinfo {volume} {45}},\ \bibinfo {pages} {215203} (\bibinfo {year} {2012})},\ \Eprint {https://arxiv.org/abs/1111.5565} {arXiv:1111.5565 [math-ph]} \BibitemShut {NoStop}%
\bibitem [{\citenamefont {Sieberer}\ \emph {et~al.}(2016)\citenamefont {Sieberer}, \citenamefont {Buchhold},\ and\ \citenamefont {Diehl}}]{Sieberer16}%
  \BibitemOpen
  \bibfield  {author} {\bibinfo {author} {\bibfnamefont {L.~M.}\ \bibnamefont {Sieberer}}, \bibinfo {author} {\bibfnamefont {M.}~\bibnamefont {Buchhold}},\ and\ \bibinfo {author} {\bibfnamefont {S.}~\bibnamefont {Diehl}},\ }\bibfield  {title} {\bibinfo {title} {{Keldysh field theory for driven open quantum systems}},\ }\href {https://doi.org/10.1088/0034-4885/79/9/096001} {\bibfield  {journal} {\bibinfo  {journal} {Rep. Prog. Phys.}\ }\textbf {\bibinfo {volume} {79}},\ \bibinfo {pages} {096001} (\bibinfo {year} {2016})}\BibitemShut {NoStop}%
\bibitem [{\citenamefont {Thompson}\ and\ \citenamefont {Kamenev}(2023)}]{SMThompsonKamenev23}%
  \BibitemOpen
  \bibfield  {author} {\bibinfo {author} {\bibfnamefont {F.}~\bibnamefont {Thompson}}\ and\ \bibinfo {author} {\bibfnamefont {A.}~\bibnamefont {Kamenev}},\ }\bibfield  {title} {\bibinfo {title} {Field theory of many-body {Lindbladian} dynamics},\ }\href {https://doi.org/10.1016/j.aop.2023.169385} {\bibfield  {journal} {\bibinfo  {journal} {Ann. Phys.}\ }\textbf {\bibinfo {volume} {455}},\ \bibinfo {pages} {169385} (\bibinfo {year} {2023})},\ \Eprint {https://arxiv.org/abs/2301.02953} {arXiv:2301.02953} \BibitemShut {NoStop}%
\bibitem [{\citenamefont {Klich}(2003)}]{SMKlich03}%
  \BibitemOpen
  \bibfield  {author} {\bibinfo {author} {\bibfnamefont {I.}~\bibnamefont {Klich}},\ }\bibfield  {title} {\bibinfo {title} {An elementary derivation of {Levitov's} formula},\ }in\ \href {https://doi.org/10.1007/978-94-010-0089-5_19} {\emph {\bibinfo {booktitle} {Quantum Noise in Mesoscopic Physics}}},\ \bibinfo {series} {NATO Science Series II}, Vol.~\bibinfo {volume} {97},\ \bibinfo {editor} {edited by\ \bibinfo {editor} {\bibfnamefont {Y.~V.}\ \bibnamefont {Nazarov}}}\ (\bibinfo  {publisher} {Kluwer Academic Publishers},\ \bibinfo {address} {Dordrecht},\ \bibinfo {year} {2003})\ pp.\ \bibinfo {pages} {397--402}\BibitemShut {NoStop}%
\end{thebibliography}%


\begin{thebibliography}{12}%
\makeatletter
\providecommand \@ifxundefined [1]{%
 \@ifx{#1\undefined}
}%
\providecommand \@ifnum [1]{%
 \ifnum #1\expandafter \@firstoftwo
 \else \expandafter \@secondoftwo
 \fi
}%
\providecommand \@ifx [1]{%
 \ifx #1\expandafter \@firstoftwo
 \else \expandafter \@secondoftwo
 \fi
}%
\providecommand \natexlab [1]{#1}%
\providecommand \enquote  [1]{``#1''}%
\providecommand \bibnamefont  [1]{#1}%
\providecommand \bibfnamefont [1]{#1}%
\providecommand \citenamefont [1]{#1}%
\providecommand \href@noop [0]{\@secondoftwo}%
\providecommand \href [0]{\begingroup \@sanitize@url \@href}%
\providecommand \@href[1]{\@@startlink{#1}\@@href}%
\providecommand \@@href[1]{\endgroup#1\@@endlink}%
\providecommand \@sanitize@url [0]{\catcode `\\12\catcode `\$12\catcode `\&12\catcode `\#12\catcode `\^12\catcode `\_12\catcode `\%12\relax}%
\providecommand \@@startlink[1]{}%
\providecommand \@@endlink[0]{}%
\providecommand \url  [0]{\begingroup\@sanitize@url \@url }%
\providecommand \@url [1]{\endgroup\@href {#1}{\urlprefix }}%
\providecommand \urlprefix  [0]{URL }%
\providecommand \Eprint [0]{\href }%
\providecommand \doibase [0]{https://doi.org/}%
\providecommand \selectlanguage [0]{\@gobble}%
\providecommand \bibinfo  [0]{\@secondoftwo}%
\providecommand \bibfield  [0]{\@secondoftwo}%
\providecommand \translation [1]{[#1]}%
\providecommand \BibitemOpen [0]{}%
\providecommand \bibitemStop [0]{}%
\providecommand \bibitemNoStop [0]{.\EOS\space}%
\providecommand \EOS [0]{\spacefactor3000\relax}%
\providecommand \BibitemShut  [1]{\csname bibitem#1\endcsname}%
\let\auto@bib@innerbib\@empty
\bibitem [{\citenamefont {Guo}\ \emph {et~al.}(2025)\citenamefont {Guo}, \citenamefont {Foster}, \citenamefont {Jian},\ and\ \citenamefont {Ludwig}}]{Guo24}%
  \BibitemOpen
  \bibfield  {author} {\bibinfo {author} {\bibfnamefont {H.}~\bibnamefont {Guo}}, \bibinfo {author} {\bibfnamefont {M.~S.}\ \bibnamefont {Foster}}, \bibinfo {author} {\bibfnamefont {C.-M.}\ \bibnamefont {Jian}},\ and\ \bibinfo {author} {\bibfnamefont {A.~W.~W.}\ \bibnamefont {Ludwig}},\ }\bibfield  {title} {\bibinfo {title} {{Field theory of monitored interacting fermion dynamics with charge conservation}},\ }\href {https://doi.org/10.1103/gdxd-pw8v} {\bibfield  {journal} {\bibinfo  {journal} {Phys. Rev. B}\ }\textbf {\bibinfo {volume} {112}},\ \bibinfo {pages} {064304} (\bibinfo {year} {2025})}\BibitemShut {NoStop}%
\bibitem [{\citenamefont {Poboiko}\ \emph {et~al.}(2025)\citenamefont {Poboiko}, \citenamefont {P{\"o}pperl}, \citenamefont {Gornyi},\ and\ \citenamefont {Mirlin}}]{Poboiko24}%
  \BibitemOpen
  \bibfield  {author} {\bibinfo {author} {\bibfnamefont {I.}~\bibnamefont {Poboiko}}, \bibinfo {author} {\bibfnamefont {P.}~\bibnamefont {P{\"o}pperl}}, \bibinfo {author} {\bibfnamefont {I.~V.}\ \bibnamefont {Gornyi}},\ and\ \bibinfo {author} {\bibfnamefont {A.~D.}\ \bibnamefont {Mirlin}},\ }\bibfield  {title} {\bibinfo {title} {{Measurement-Induced Transitions for Interacting Fermions}},\ }\href {https://doi.org/10.1103/PhysRevB.111.024204} {\bibfield  {journal} {\bibinfo  {journal} {Phys. Rev. B}\ }\textbf {\bibinfo {volume} {111}},\ \bibinfo {pages} {024204} (\bibinfo {year} {2025})},\ \Eprint {https://arxiv.org/abs/2410.07334} {arXiv:2410.07334 [quant-ph]} \BibitemShut {NoStop}%
\bibitem [{\citenamefont {Kirsten}\ and\ \citenamefont {McKane}(2003)}]{KKirstenFunctionalAoP2003}%
  \BibitemOpen
  \bibfield  {author} {\bibinfo {author} {\bibfnamefont {K.}~\bibnamefont {Kirsten}}\ and\ \bibinfo {author} {\bibfnamefont {A.}~\bibnamefont {McKane}},\ }\bibfield  {title} {\bibinfo {title} {Functional determinants by contour integration methods},\ }\href {https://doi.org/10.1016/S0003-4916(03)00149-0} {\bibfield  {journal} {\bibinfo  {journal} {Ann. Phys.}\ }\textbf {\bibinfo {volume} {308}},\ \bibinfo {pages} {502} (\bibinfo {year} {2003})},\ \Eprint {https://arxiv.org/abs/math-ph/0305010} {arXiv:math-ph/0305010} \BibitemShut {NoStop}%
\bibitem [{\citenamefont {Dowker}(2012)}]{SMDowker12}%
  \BibitemOpen
  \bibfield  {author} {\bibinfo {author} {\bibfnamefont {J.~S.}\ \bibnamefont {Dowker}},\ }\bibfield  {title} {\bibinfo {title} {Discrete determinants and the {Gel'fand--Yaglom} formula},\ }\href {https://doi.org/10.1088/1751-8113/45/21/215203} {\bibfield  {journal} {\bibinfo  {journal} {J. Phys. A: Math. Theor.}\ }\textbf {\bibinfo {volume} {45}},\ \bibinfo {pages} {215203} (\bibinfo {year} {2012})},\ \Eprint {https://arxiv.org/abs/1111.5565} {arXiv:1111.5565 [math-ph]} \BibitemShut {NoStop}%
\bibitem [{\citenamefont {Driscoll}\ and\ \citenamefont {Braun}(2017)}]{SMDriscollBraun17}%
  \BibitemOpen
  \bibfield  {author} {\bibinfo {author} {\bibfnamefont {T.~A.}\ \bibnamefont {Driscoll}}\ and\ \bibinfo {author} {\bibfnamefont {R.~J.}\ \bibnamefont {Braun}},\ }\href {https://doi.org/10.1137/1.9781611975086} {\emph {\bibinfo {title} {Fundamentals of Numerical Computation}}}\ (\bibinfo  {publisher} {Society for Industrial and Applied Mathematics},\ \bibinfo {address} {Philadelphia},\ \bibinfo {year} {2017})\ \bibinfo {note} {sec.~10.2}\BibitemShut {NoStop}%
\bibitem [{\citenamefont {Levit}\ and\ \citenamefont {Smilansky}(1977)}]{SMLevitSmilansky77}%
  \BibitemOpen
  \bibfield  {author} {\bibinfo {author} {\bibfnamefont {S.}~\bibnamefont {Levit}}\ and\ \bibinfo {author} {\bibfnamefont {U.}~\bibnamefont {Smilansky}},\ }\bibfield  {title} {\bibinfo {title} {A theorem on infinite products of eigenvalues of {Sturm--Liouville} type operators},\ }\href {https://doi.org/10.1090/S0002-9939-1977-0457836-8} {\bibfield  {journal} {\bibinfo  {journal} {Proc. Amer. Math. Soc.}\ }\textbf {\bibinfo {volume} {65}},\ \bibinfo {pages} {299} (\bibinfo {year} {1977})}\BibitemShut {NoStop}%
\bibitem [{\citenamefont {Kirsten}\ and\ \citenamefont {McKane}(2004)}]{SMKirstenMcKane04}%
  \BibitemOpen
  \bibfield  {author} {\bibinfo {author} {\bibfnamefont {K.}~\bibnamefont {Kirsten}}\ and\ \bibinfo {author} {\bibfnamefont {A.~J.}\ \bibnamefont {McKane}},\ }\bibfield  {title} {\bibinfo {title} {Functional determinants for general {Sturm--Liouville} problems},\ }\href {https://doi.org/10.1088/0305-4470/37/16/014} {\bibfield  {journal} {\bibinfo  {journal} {J. Phys. A: Math. Gen.}\ }\textbf {\bibinfo {volume} {37}},\ \bibinfo {pages} {4649} (\bibinfo {year} {2004})},\ \Eprint {https://arxiv.org/abs/math-ph/0403050} {arXiv:math-ph/0403050} \BibitemShut {NoStop}%
\bibitem [{\citenamefont {Kamenev}\ and\ \citenamefont {Levchenko}(2009)}]{AKamenev2009}%
  \BibitemOpen
  \bibfield  {author} {\bibinfo {author} {\bibfnamefont {A.}~\bibnamefont {Kamenev}}\ and\ \bibinfo {author} {\bibfnamefont {A.}~\bibnamefont {Levchenko}},\ }\bibfield  {title} {\bibinfo {title} {{Keldysh Technique and Non-Linear Sigma-Model: Basic Principles and Applications}},\ }\href {https://doi.org/10.1080/00018730902850504} {\bibfield  {journal} {\bibinfo  {journal} {Advances in Physics}\ }\textbf {\bibinfo {volume} {58}},\ \bibinfo {pages} {197} (\bibinfo {year} {2009})},\ \Eprint {https://arxiv.org/abs/0901.3586} {arXiv:0901.3586 [cond-mat]} \BibitemShut {NoStop}%
\bibitem [{\citenamefont {Thompson}\ and\ \citenamefont {Kamenev}(2023)}]{SMThompsonKamenev23}%
  \BibitemOpen
  \bibfield  {author} {\bibinfo {author} {\bibfnamefont {F.}~\bibnamefont {Thompson}}\ and\ \bibinfo {author} {\bibfnamefont {A.}~\bibnamefont {Kamenev}},\ }\bibfield  {title} {\bibinfo {title} {Field theory of many-body {Lindbladian} dynamics},\ }\href {https://doi.org/10.1016/j.aop.2023.169385} {\bibfield  {journal} {\bibinfo  {journal} {Ann. Phys.}\ }\textbf {\bibinfo {volume} {455}},\ \bibinfo {pages} {169385} (\bibinfo {year} {2023})},\ \Eprint {https://arxiv.org/abs/2301.02953} {arXiv:2301.02953} \BibitemShut {NoStop}%
\bibitem [{\citenamefont {Klich}(2003)}]{SMKlich03}%
  \BibitemOpen
  \bibfield  {author} {\bibinfo {author} {\bibfnamefont {I.}~\bibnamefont {Klich}},\ }\bibfield  {title} {\bibinfo {title} {An elementary derivation of {Levitov's} formula},\ }in\ \href {https://doi.org/10.1007/978-94-010-0089-5_19} {\emph {\bibinfo {booktitle} {Quantum Noise in Mesoscopic Physics}}},\ \bibinfo {series} {NATO Science Series II}, Vol.~\bibinfo {volume} {97},\ \bibinfo {editor} {edited by\ \bibinfo {editor} {\bibfnamefont {Y.~V.}\ \bibnamefont {Nazarov}}}\ (\bibinfo  {publisher} {Kluwer Academic Publishers},\ \bibinfo {address} {Dordrecht},\ \bibinfo {year} {2003})\ pp.\ \bibinfo {pages} {397--402}\BibitemShut {NoStop}%
\bibitem [{\citenamefont {Peschel}(2003)}]{Peschel2003}%
  \BibitemOpen
  \bibfield  {author} {\bibinfo {author} {\bibfnamefont {I.}~\bibnamefont {Peschel}},\ }\bibfield  {title} {\bibinfo {title} {{Calculation of reduced density matrices from correlation functions}},\ }\href {https://doi.org/10.1088/0305-4470/36/14/101} {\bibfield  {journal} {\bibinfo  {journal} {J. Phys. A: Math. Gen.}\ }\textbf {\bibinfo {volume} {36}},\ \bibinfo {pages} {L205} (\bibinfo {year} {2003})}\BibitemShut {NoStop}%
\bibitem [{\citenamefont {Byrd}\ \emph {et~al.}(1995)\citenamefont {Byrd}, \citenamefont {Lu}, \citenamefont {Nocedal},\ and\ \citenamefont {Zhu}}]{SMByrd95}%
  \BibitemOpen
  \bibfield  {author} {\bibinfo {author} {\bibfnamefont {R.~H.}\ \bibnamefont {Byrd}}, \bibinfo {author} {\bibfnamefont {P.}~\bibnamefont {Lu}}, \bibinfo {author} {\bibfnamefont {J.}~\bibnamefont {Nocedal}},\ and\ \bibinfo {author} {\bibfnamefont {C.}~\bibnamefont {Zhu}},\ }\bibfield  {title} {\bibinfo {title} {A limited memory algorithm for bound constrained optimization},\ }\href {https://doi.org/10.1137/0916069} {\bibfield  {journal} {\bibinfo  {journal} {SIAM J. Sci. Comput.}\ }\textbf {\bibinfo {volume} {16}},\ \bibinfo {pages} {1190} (\bibinfo {year} {1995})}\BibitemShut {NoStop}%
\end{thebibliography}%
